\documentclass{mnras}
\usepackage{amsmath}

\usepackage{graphicx}
\usepackage{subfigure}
\usepackage{txfonts}
\usepackage[dvipsnames]{xcolor} % For more colours
\let\bibhang\relax
\usepackage{natbib}
\bibpunct{(}{)}{;}{a}{}{,}

\title{Stardust: small dust grain dynamics in debris discs}
\author[S. Hengst et al.]{
S. Hengst$^{1}$\thanks{Contact e-mail: \href{mailto:shane.hengst@unisq.edu.au}{shane.hengst@unisq.edu.au}},
T. D. Pearce$^{2,3}$,
J. P. Marshall$^{4}$,
J. Horner$^{1}$ and
S. C. Marsden$^{1}$
\\
$^{1}$Centre for Astrophysics, University of Southern Queensland, Toowoomba, QLD 4350, Australia\\
$^{2}$School of Physics, Trinity College Dublin, The University of Dublin, College Green, Dublin 2, Ireland\\
$^{3}$Department of Physics, University of Warwick, Gibbet Hill Road, Coventry CV4 7AL, UK\\
$^{4}$Private astronomer\\
}
\date{\today}

\begin{document}

\maketitle

\begin{abstract}
    \\
Debris discs are belts of planetesimals (asteroids and/or comets) undergoing collisional cascades that grind down into dust grains. Stellar radiation heats these grains, producing detectable thermal infrared emission. Radiation pressure pushes grains away from their production region, while the Poynting--Robertson effect drives inward migration. Here we present a 1-D dynamical and radiative transfer model, \textsc{Stardust}, that incorporates size and composition, comparing the Poynting--Robertson timescale against the collisional grain lifetime to predict spatial distributions and then determine the thermal emission. \textsc{Stardust} explicitly models collisional grooming, grain blow-out, and the competing effects of radiation pressure and Poynting--Robertson drag across distinct stellar types. We ran \textsc{Stardust} across different archetypal debris discs around A-, F-, and M-type stars. In these systems, the size-distribution exponent $q$ emerges as the most sensitive parameter, governing both the spectral energy distribution (SED) shape and the inferred collisional and dynamical state of the disc.  We benchmark and validate \textsc{Stardust} against the \textit{JWST}/MIRI observations of the Fomalhaut system. Coupled with Markov chain Monte Carlo (MCMC) methods, \textsc{Stardust} can efficiently constrain key disc parameters, including the minimum grain size, the size-distribution power-law exponent, and the dust mass, from observed spectral energy distributions.  \textsc{Stardust} represents a significant step toward physically self-consistent modelling of debris disc structure, grain dynamics, collisional evolution, and observable thermal emission. It provides a powerful new tool for the study of resolved debris disc systems now accessible to ALMA and \textit{JWST}, with the SED generated in under a second once the grain dynamics have been computed.\\

%and benchmark against the JWST/MIRI observations of the Fomalhaut system.

\end{abstract}


\section{Introduction}

Debris discs are the optically thin, dusty remnants of planet formation \citep[e.g.,][]{1993Lissauer,2011WilliamsCieza}, expected to be commonplace around stars of all spectral types \citep{2015WinnFab,2018AHughes}. Our Solar system's Asteroid belt and Edgeworth--Kuiper belt (EKB) serve as analogues for such structures observed around other stars \citep[e.g.,][]{2025Matra,2026Marino}, though currently detectable systems are typically more massive than our own \citep{2012Vitense,2021Krivov}. Far-infrared surveys detect cool excess emission around 17--30 per cent of nearby stars \citep[e.g.,][]{2013Eiroa,2014Thureau,2018Sibthorpe}, rising to $\sim$75 per cent among younger systems \citep{2015Bell,2021Pawellek}.

The dust in debris discs is produced by ongoing collisional cascades between planetesimals, thought to be initiated and sustained through gravitational stirring \citep[e.g.,][]{1969Dohnanyi,2007TA,2008Kenyon,2018Krivov,2002Wyatt,2021Nguyen,2024Costa,2026Marshall}. The orbital dynamics of the resulting grains are governed by the ratio of radiation pressure to stellar gravity, $\beta$ \citep[e.g.,][]{1979BurnsLamySoter,2006AB}. The radiation pressure places freshly produced grains onto eccentric orbits, ejecting those with $\beta \geq 0.5$ entirely, while bound grains migrate inward under Poynting--Robertson (P-R) and stellar wind drag \citep[e.g.,][]{1903Poynting,1937Robertson,2005Wyatt,2010Krivov,2011Wyatt}. These processes are strongly dependent on grain size and stellar luminosity. Radiation-pressure halos of small grains produce extended cold emission beyond the parent belt, while P-R drag migration can generate warm emission interior to it without invoking a distinct inner planetesimal population \citep[e.g.,][]{2006Strubbe,2014Thebault,2005Wyatt,2023Gaspar,2025Wolf,2025Sommer}. As these mechanisms act concurrently and with comparable efficiency across much of a disc's radial extent, disentangling their individual contributions to the observed structure requires simultaneous, self-consistent modelling rather than treating them in isolation. As a result, the observed SED encodes not only grain composition and size, but also the dynamical history of the disc \citep[e.g.,][]{2019Pawellek,2024KimWolf}.

There exists a degeneracy between the physical properties and sizes of grains that prevents a single solution to the data because it is impossible to uniquely constrain the location of planetesimals and subsequent grains produced from collisional cascades when modelling only the spectral energy distribution \citep[SEDs, e.g.,][]{1993Backman,2008Wyatt} of the system. The answer to this problem can be found by combining multi-wavelength photometry with the analysis of spatially resolved imaging, which removes the degeneracy between the radial extent and temperature of the grains \citep[e.g.,][]{2011Marshall,2017Hengst,2020Hengst}.

Dust grains are typically assumed to be compact spheres whose absorption and emission follow Mie theory \citep{1998Bohren}, characterised by complex refractive indices known as `optical constants' \citep[e.g.,][]{2008Pitman}. A common simplifying assumption is that all grains are pure astronomical silicate \citep[MgSiO$_4$; e.g.,][]{1984Draine,1993LaorDraine,2001WeingartnerDraine,2003Jager}, though more realistic models consider mixtures of a silicate core and an ice mantle \citep[e.g.,][]{2020Niet}, silicate/water-ice blends \citep[e.g.,][]{2018Potapov,2019Kim}, or amorphous carbon mixtures \citep[e.g.,][]{1993Preibisch}. While optical constants remain a valuable diagnostic of grain emission properties \citep[see][for a review]{2010Henning}, their applicability to sub-micron grains across a range of compositions requires care \citep[e.g.,][]{2010Juhasz,2019Arnold}.

In this paper, we introduce a new Python-based computational modelling code, \textsc{Stardust}, to address some of these challenges and demonstrate how it can be applied to real examples. By simultaneously modelling radiation pressure, P-R drag, and collisional processing, \textsc{Stardust} is well positioned to interpret the growing sample of spatially resolved debris discs from surveys such as REASONS \citep{2025Matra} and ARKS \citep{2026Marino}. We model the temperature of grains of different sizes perturbed from the planetesimal belt where they are produced under the influence of stellar forces. In Section~\ref{s:sgm}, we describe our grain model's features of orbital dynamics, collisional grooming, and radiative transfer techniques. In Section~\ref{s:results} we analyse the model using different scenarios where we vary the minimum grain size, belt models, and composition around A-, F-, and M-star systems, before benchmarking \textsc{Stardust} against the Fomalhaut system. In Sections~\ref{s:discussion} and \ref{s:futurework} we discuss the limitations of the model and future work, respectively, before presenting our conclusions in Section~\ref{s:conclusion}.

\section{Modelling}\label{s:sgm}
 
\textsc{Stardust} is a 1-dimensional dynamical and radiative transfer code that predicts the radial location of the dust grains that have been redistributed from their point of production by stellar forces. The thermal emission of the dust grains is determined from their location, size, and composition. The grains in \textsc{Stardust} are assumed to be spherical objects that absorb and emit radiation according to Mie theory \citep{1998BohrenHuffman}. We introduced a precursor to \textsc{Stardust} in \cite{2025Marshall}; we have greatly extended its capabilities in this paper.

\subsection{Orbital motion}

Grains in \textsc{Stardust} are assumed to be produced from a parent planetesimal belt that lies on an axisymmetric orbit centred about a massive, luminous central body (e.g., main sequence star) with a specified number density distribution.  The radial distribution of the planetesimals is user defined; the default is Gaussian but other profiles (e.g., power-law, custom) can be read in directly.

% Note, the radial profile of the planetesimal distribution can be user-defined. Other distributions can include but not limited by a power law, double power law, or simply taken directly from the surface density radial profile observations at mm wavelengths (e.g. taken from ALMA). Regardless of the distribution models they would need to be normalised to unity to give the fraction of total planetesimals at a given stellar distance. 

Dust grains generated by planetesimal collisions within the belt are modelled as spherical particles of size, $s$, and density, $\rho$, orbiting a star with mass $M_\star$ and luminosity $L_\star$ at a semi-major axis of $r$.  The gravitational force experienced by each grain is expressed as follows: 
\begin{equation}\label{eq:grav}
    F_{\mathrm{grav}}= \frac{4\pi s^3 \rho \mu}{3r^2},
\end{equation}
\noindent where $\mu = GM_\star$ is the standard gravitational parameter.  The outward radial force experienced by each grain due to stellar radiation pressure is:

\begin{equation}\label{eq:radpres}
    F_{\mathrm{rad}}= \frac{L_\star s^2Q_{\mathrm{pr}}}{4r^2c},
\end{equation}

\noindent where $G$ and $c$ are the gravitational constant and the speed of light respectively. The radiation pressure efficiency term `$Q_{\mathrm{pr}}$' is dependent on the dust optical constants which in turn infers the dust composition.

The ratio between these two forces, known as the radiation pressure parameter ($\beta$), is useful in exploring grain orbital dynamics \citep[e.g.,][]{1979BurnsLamySoter}:

\begin{equation}\label{eq:beta}
    \beta = \frac{F_{rad}}{F_{grav}},
\end{equation}

\noindent As $\beta$ increases, the force from radiation pressure becomes significant. Grains released from circular orbits will remain bound if $\beta < 0.5$.  In this case the grain's motion becomes eccentric and follows the path of an ellipse (i.e., Kepler's First Law):
\begin{equation}\label{eq:heliodist}
    r = \frac{a(1-e^{2})}{1 + e \cos f},
\end{equation}

\noindent where the eccentricity $e$ of the orbit can be derived from $\beta$ \citep{2006AB}:

\begin{equation}\label{eq:e-beta}
    e = \frac{\beta}{1-\beta}.
\end{equation}

\noindent The semi-major distance $a$ of the elliptical path can be calculated using:

\begin{equation}\label{eq:a-e}
    a = \frac{r_p}{1-e}.
\end{equation}

Finally, $f$ is the true anomaly, the angle between pericentre and the grain's current position, measured from the star.

\textsc{Stardust} constructs a radial distribution by calculating the time a grain spends within each radial bin (grid spacing of {1~au}) along its osculating orbit; since a grain moves faster near pericentre and slower near apocentre, this time directly determines the probability of finding the grain at a given radial location. This is derived starting from Kepler's second law, in the form:
\begin{equation} \label{eq:K2law}
    r^2~df = mab~dt,
\end{equation}

\noindent where $m = 2\pi/P$ is the mean motion, and $P$ is the orbital period in years for a given semi-major axis in au ($P \propto  a^{3/2}M_\star^{-1/2}$).  The semi-major axis $a$ and the semi-minor axis $b$ are in units of au, and the period $P$ is in years, which are referred to as Solar units.  Equation \ref{eq:K2law} cannot be solved analytically, thus, we have adopted the following iterative case:
\begin{equation}\label{eq:anglestep}
    df = \Delta f=f_{n+1} - f_{n},
\end{equation} 

\noindent and the time-step defined by:

\begin{equation}\label{eq:timestep}
    dt = \Delta t~(= t_{n+1} - t_{n}).
\end{equation}

So, substituting Equations \ref{eq:anglestep} and \ref{eq:timestep} into Equation \ref{eq:K2law}, yields the following relationship:

\begin{equation}\label{eq:angdisttime}
    f_{n+1} = f_{n} + \frac{abm}{r^{2}_{n}}\Delta t,
\end{equation}

\noindent where Equation \ref{eq:angdisttime} allows an iterative solution to the stellar distance of the grain as a function of both true anomaly and time.

Each grain will also be subjected to the Poynting-Robertson (P-R) effect in this model. The P-R effect is the interaction of incident electromagnetic radiation on a moving non-rotating spherical particle \citep{1903Poynting,1937Robertson,2014Klacka}.  One consequence of this effect is the loss of energy of an orbiting particle that then slowly spirals in towards the host star, circularising the orbit as it goes.  The standard P-R equations derived by \cite{1950WAW}, which show the semi-major axis and eccentricity decrease with time, can be modified to include the radiation pressure parameter, $\beta$ \cite[e.g.,][]{2023Somer}.  From these, we then derive an expression describing how the orbital eccentricity evolves with time that is independent of an evolving semi-major axis:
\begin{equation}\label{eq:PR_dedt}
    \frac{de}{dt} = -\frac{5\beta \mu}{2c} \cdot \frac{(1-e^2)^{3/2}}{C^2 \cdot e^{3/5}},
\end{equation}

\noindent where the quantity C remains constant for a given grain evolving under the P-R effect:

\begin{equation}\label{eq:PR_constant}
    C = ae^{-4/5}(1-e^2) = \text{constant}.
\end{equation}
 
For a grain's initial eccentricity and semi-major axis, calculated from Equations \ref{eq:e-beta} and \ref{eq:a-e} respectively, we then can calculate the fixed constant C using Equation \ref{eq:PR_constant} and utilise Equations \ref{eq:PR_dedt} to calculate a and e at all future times.

The above is only valid for bound grains, however, at $\beta = 0.5$ it would yield an eccentricity of unity (according to Equation \ref{eq:e-beta}), which no longer conforms to an elliptical path but snaps onto a parabolic trajectory, with the grain effectively leaving the system. The corresponding grain size for this scenario is called the `blowout' size, which is the minimum grain size to be blown out of the system.  Thus, when $\beta \geq 0.5$, then the grain is expelled from the system and it is considered to be unbound. At $\beta_{pr}$ = 1 the inward and outward forces are balanced for the grain resulting in a zero net force, therefore, moving in the direction of the initial tangential velocity of the Keplerian orbit.  And for completeness, if $\beta > 1.0$, then the grain follows a hyperbolic trajectory.  Equations \ref{eq:heliodist}, \ref{eq:e-beta}, and \ref{eq:a-e} are only valid for $0 \leq \beta_{pr} < 0.5 $. 

To determine the trajectory of unbound grains ($\beta \ge 0.5$), we start with the specific energy of the grain after release \citep[constant along its trajectory,][]{1979BurnsLamySoter}:
\begin{equation}\label{eq:nrg-burns}
    \epsilon = \frac{v^2}{2} - \frac{\mu(1-\beta)}{r}, 
\end{equation}
where $v$ is the velocity at a given radial distance $r$. At the release point $r = r_p$, the grain's speed is assumed to be the parent planetesimal belt's speed ($v_0 = \sqrt{\mu/r_p}$), so the initial specific energy is:
\begin{equation}\label{eq:nrg-wyatt}
    \epsilon_0 = \frac{\mu}{r_p} (\beta - 1/2). 
\end{equation}

By conservation of energy, we equate Equations~\ref{eq:nrg-burns} and~\ref{eq:nrg-wyatt} to determine the velocity of the grain as it is being ejected from the system as a function of radial distance ($r$) to be:
\begin{equation}
    v(r) = \sqrt{\frac{\mu}{r_p}}\cdot\sqrt{2(\beta - \frac{1}{2}) + 2(1-\beta)\frac{r_p}{r}}.
\end{equation}

We use the following expression for the relative density distribution of the unbound grains:
\begin{equation}
    n(r)  =
\begin{cases}
0, & \text{if } r < r_p \\
1/r^2v(r), & \text{if } r \ge r_p\\
\end{cases}
\label{eq:blowout}
\end{equation}

To estimate the fraction of unbound grains in the disc, we compute the approximate radial distance a grain reaches over a given time (e.g., the age of the star) under the influence of radiation pressure:

\begin{equation}
r_t = \sqrt{\frac{\mu \, (2\beta - 1)}{r_p}} \, t,
\end{equation}
where $r_p$ is the initial release distance from the parent belt, and $t$ is the elapsed time. This approximation is valid only when other physical effects, such as gas drag, or time-variable radiation pressure are neglected.  

The relative fraction of unbound grains is incorporated into the radial distribution by scaling the local number density (Equation \ref{eq:blowout}) as
\begin{equation}
n_\mathrm{scaled}(r) = n(r) \frac{r_\mathrm{max}}{r_t},
\end{equation}
where $r_\mathrm{max}$ is the maximum outer radius considered in the model. This ensures that grains reaching beyond $r_\mathrm{max}$ contribute proportionally less to the local density, effectively capturing the decreasing fraction of unbound grains in the disc.

\subsection{Size distribution}

In our model, we place grains in the parent belt, assuming they were produced by collisions among the parent bodies, but we do not simulate this production. The injected grains are assumed to follow a power-law size distribution between minimum and maximum sizes $s_\mathrm{min}$ and $s_\mathrm{max}$, sampled on a logarithmically size grid:

\begin{equation}
\frac{dN}{d\ln s} \propto s^{1-q},
\end{equation}
where $N$ is the number of grains of size $s$ and $q$ is the size distribution exponent for our use.

Our fiducial value is $q=3.5$. In this work, we use this as the injection (``crushing-law'') slope for newly produced grains, i.e., $dN \propto s^{-q}\,ds$. This choice is also consistent with the classical Dohnanyi steady-state collisional-cascade result for self-similar collisions and size-independent strength \citep{1969Dohnanyi}. In more realistic cascades, size-dependent material strength \citep{2003ObrienGreenberg} and/or size-dependent velocity dispersions \citep{2012PanSchlicht} can shift the effective slope away from $3.5$, in some cases toward $q \sim 4$. We do not model these effects explicitly, but we test sensitivity to $q$ in Section~\ref{ssec:q}; elsewhere we adopt $q=3.5$. Spatially resolved debris discs show a median observed exponent of $q = 3.49^{+0.38}_{-0.33}$, consistent with this fiducial value \citep{2026bMarshall}.

This power law describes the size distribution \emph{at the point of injection} only. Where collisional grooming is included (see Section~\ref{sec:collisional_grooming}), grains are subsequently subject to size- and location-dependent destruction, which reshapes the surviving population away from the injected $q=3.5$ profile. The effective size distribution at any given radius and epoch is therefore an outcome of the model rather than an assumed input.

\subsection{Collisional grooming}\label{sec:collisional_grooming}

To accurately model the steady-state distribution of dust grains in the debris disc, we employ a collisional grooming approach that iteratively solves for the grain population subject to collisional destruction. At each timestep, a mass $m_\mathrm{inj}$ is injected into the parent belt following a power-law grain size distribution with exponent $q$, representing the continual liberation of dust from planetesimal collisions.

The collisional timescale for a grain at a given location is given by
\begin{equation}
    t_{\mathrm{coll}} = \frac{P}{4\pi \, \tau},
\end{equation}
where $\tau$ is the local vertical optical depth and $P$ is an effective orbital timescale. For bound grains ($\beta < 0.5$), $P$ is taken as the Keplerian orbital period, whilst for unbound grains ($\beta \geq 0.5$), 
$P$ is replaced by the crossing timescale, reflecting the finite time available for a collision before the grain escapes the system. This expression is standard in debris disc theory \citep[e.g.,][]{1999Wyatt,2008Wyatt,2010Krivov} and accounts for the geometry of a vertically thin, axisymmetric disc.

The survival probability of a grain of age $a$ is then
\begin{equation}
    f_{\mathrm{survive}}(a) = \exp\left(-\frac{a}{t_{\mathrm{coll}}}\right),
\end{equation}
where the cumulative hazard is integrated over the grain's lifetime as it migrates through the disc. Since the optical depth $\tau$ itself depends on the evolving grain population, we find the steady-state solution using a fixed-point iteration.  At each step, the grain distribution is updated using the current estimate of $\tau$, and we iterate until convergence. This treats the collisional depletion self-consistently, so the converged solution represents a balance between grain injection, collisional destruction, and dynamical evolution. Our approach is similar to that of \citet{2009StarkKuchner,2012Thebault, 2022Olofsson}; however, unlike those 2D/3D codes, our model is one-dimensional that omits an explicit perturber (e.g., a planet), making it fast enough to handle many grain sizes.  

\subsection{Radiative transfer}\label{s:radtrans}

We have described how the model defines grain location, size, and composition including belt structure.  We can now estimate the temperature and determine the direct thermal emission of the grains. 

If thermal equilibrium is assumed, i.e. the energy that the grains absorbs is equal to its emission, then the grain temperature ($T_g$) at a specific stellar distance ($r$) is derived from the following expression \citep{2003Wolf}:

\begin{equation} \label{eq:GraintTemp}
    r = \frac{R_\star}{2} \left[\frac{\int^{\infty}_0 Q_\lambda^{abs}(s)B_\lambda(T_\star) d\lambda}{\int^{\infty}_0 Q_\lambda^{abs}(s)B_\lambda(T_g) d\lambda}\right]^{1/2},
\end{equation}
where $R_\star$ and $T_\star$ are star's radius and effective temperature respectively. $B_\lambda(T)$ is the blackbody function for a given temperature, either grain ($T_g$) or star ($T_\star)$, and $Q_\lambda^{abs}(s)$ is the absorption efficiency calculated for a grain size ($s$) as a function of wavelength.

Following \cite{2008Krivov} and \citet{2010Muller}, the thermal 
emission from the grains in the debris disc is calculated by 
integrating the Planck function weighted by grain properties and 
spatial distribution:
\begin{equation}
F_\lambda = \frac{\pi s^2}{D^2} \int \int 
B_\lambda(T_g(r,s)) Q_{\text{abs}}^\lambda(s) \Sigma(r,s) \, 
2\pi r \, dr \, ds \,,
\label{eq:flam_integral}
\end{equation}
which in discrete form becomes
\begin{equation}
F_\lambda = \frac{\pi s^2}{D^2} \sum_r B_\lambda(T_g) Q_{\text{abs}} 
dN(r,s) \cdot 2\pi r \,,
\label{eq:fluxgrain}
\end{equation}
where $D$ is the distance to the star, $dN(r,s)$ is the grain column density from collision model simulations, and the $2\pi r$ factor accounts for the annular geometry of the debris disc.

\section{Archetypal Models of Debris Discs}\label{s:results}

\begin{table*} 
 \caption{Sample star type properties of surface temperature, radius, mass, luminosity and grain blow out ranges are presented.  The grain size blowout range values correspond to grain composition with assumed bulk density for astronomical silicate (AS), and mixtures of 50:50 with Amorphous Carbon, and Crystalline Water Ice of 3.3, 2.6, and 2.7 g/cm$^3$ respectively. \label{Tab:StarTypes} }
 \centering 
 \begin{tabular}{cccccccc}
  \hline
  & & & & & AS & AS:Carbon (50:50) & AS:Crystalline Water Ice (50:50)\\
  Spectral & Surface  & Radius$^*$  & Mass$^*$  & Luminosity$^*$  & Blowout range  & Blowout range  & Blowout range \\
 Type & Temp. (K) & (R$_{\sun}$) & (M$_{\sun}$) & (L$_{\sun}$) & (${\micron}$) & (${\micron}$) & (${\micron}$) \\
  \hline\hline
  A1V & 9300 & 2.14 & 2.05 & 30.9 & s $<$ 5.42 & s $<$ 6.95 & s $<$ 6.44 \\
  F3V & 6750 & 1.58 & 1.44 & 4.68 &  s $<$ 1.27 & s $<$ 1.76 & 0.02 $<$ s $<$ 1.38  \\
  M0V & 3900 & 0.59 & 0.57 & 0.07 & - & - & - \\
  \hline
 \end{tabular}
 \newline
  $^*$Radius, Mass and Luminosity values taken from the online table: http://www.pas.rochester.edu/~emamajek/EEM\_dwarf\_UBVIJHK\_colors\_Teff.txt \\ \citep{2013PaM}.
\end{table*}

Our model can estimate the flux density for a distribution of grain sizes at various distances around a star, given simple grain properties (e.g., radius, density, and composition determined from optical constants). The following outlines the capability of our model tested with the following scenarios around different star types: different forces; varying minimum grain size; and different belt structures.

To demonstrate the versatility of \textsc{Stardust} we evaluate the model using representative A-, F-, and M-star archetypes.  NextGen stellar atmosphere models \citep[AGSS2009,][]{2012Allard} were selected as the photospheric contribution to radiation forces acting on grains for each star type respectively. Sample stars and their corresponding properties such as surface temperature, radius, mass, luminosity and the blowout size of a grain in such disc systems are presented in Table \ref{Tab:StarTypes}.  For each stellar class, we investigate the following key system parameters:

\begin{itemize}
    \item different stellar forces acting on grains,
    \item minimum grain size,
    \item the grain-size power-law exponent $q$,
    \item the mass injection rate $m_{\rm inj}$
    \item the mean location of the parent debris belt,
    \item the belt's fractional symmetric width, 
    \item the belt's fractional asymmetric width, and
    \item the grain composition.\\
\end{itemize}

These tests are performed relative to a fiducial debris disc configuration  that serves as our baseline unless otherwise specified. In this configuration, we have a grain size distribution between 0.01 and 3000\,$\micron$, corresponding to a collisional cascade power law exponent of $q = 3.5$, and the dust composition is assumed to be astronomical silicate \citep{2003Draine}. The radial distribution of planetesimals ($r$) is modelled as a simple Gaussian profile between an inner ($r_{in}$) and outer edge ($r_{out}$):

\begin{equation}
D_s(r)  =
\begin{cases}
0, & \text{if } r < r_{in}, r > r_{out} \\
\text{exp}\left[-\frac{1}{2}\left(\frac{r-r_m}{r_w}\right)^2\right], & \text{if } r_{min} \le r \le  r_{max}\\
\end{cases}
\label{eq:pdd}
\end{equation}
where $r_m$ and $r_w$ are the mean distance and (Gaussian) width of the belt respectively. we adopt $r_m = 100$~au, $r_w = 0.1\,r_m$, $r_{in} = 1$~au, and $r_{out} = 350$~au.

The mass injection per timestep, $m_\mathrm{inj}$, represents the mass liberated from planetesimal collisions at each timestep. The adopted values of $m_\mathrm{inj} = 10^{-2}\,M_\oplus~\mathrm{timestep}^{-1}$ for A- and F-type stars and $m_\mathrm{inj} = 10^{-6}\,M_\oplus   ~\mathrm{timestep}^{-1}$ for the M-star case were chosen such that the thermal emission of the dust disc remains detectable above the stellar photosphere across the modelled wavelength range, rather than to reproduce an observed mass loss rate. We note that the choice of $m_\mathrm{inj}$ is not merely a normalisation. Unbound grains are removed by radiative ejection on a dynamical time-scale that is independent of the dust density, whereas bound grains are removed predominantly through collisions at a rate that scales with the optical depth. The relative contribution of the two populations to the emergent SED, and the degree of collisional grooming of the bound population, therefore depend on $m_\mathrm{inj}$. Whilst grains are injected following a power-law size distribution with exponent $q$, the steady-state grain population need not preserve this initial distribution. Collisional attenuation preferentially removes smaller grains, which have shorter collisional lifetimes, whilst larger grains accumulate over successive injection events. The emergent size distribution and the observed SED reflects the combined effects of the injected power law, collisional grooming, and grain dynamics, rather than the injection distribution alone.

\begin{figure*} 
   \centering
   \includegraphics[width=\textwidth, trim = 0.0cm 0.0cm 0.0cm 0.0cm]{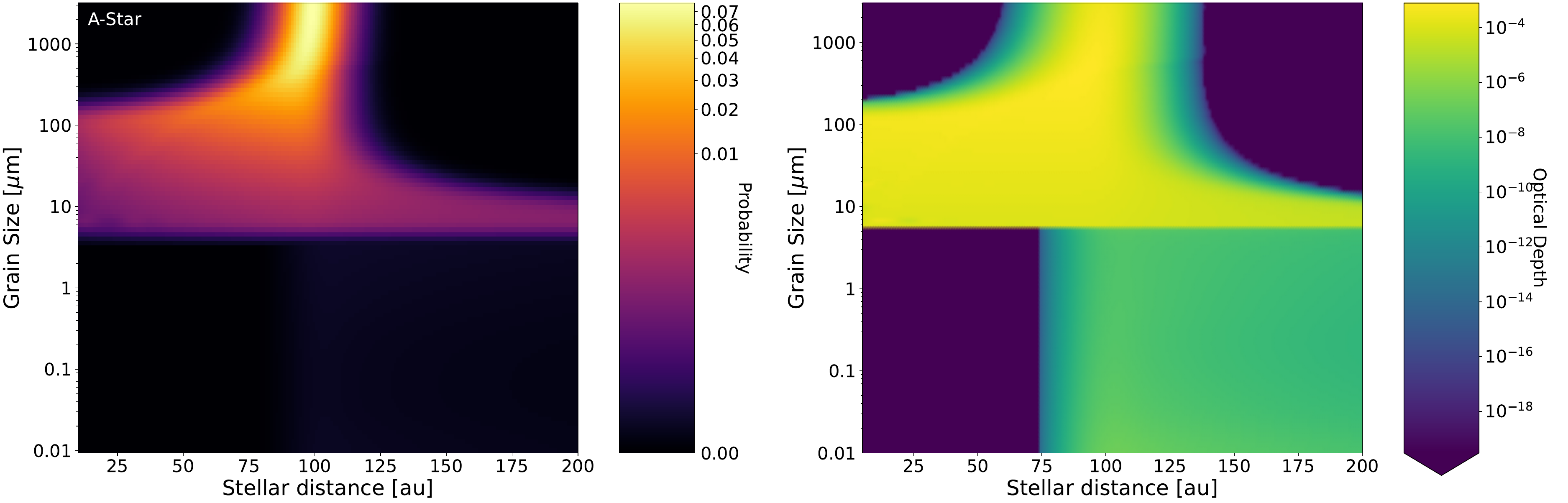}
    \includegraphics[width=\textwidth, trim = 0.0cm 0.0cm 0.0cm 0.0cm]{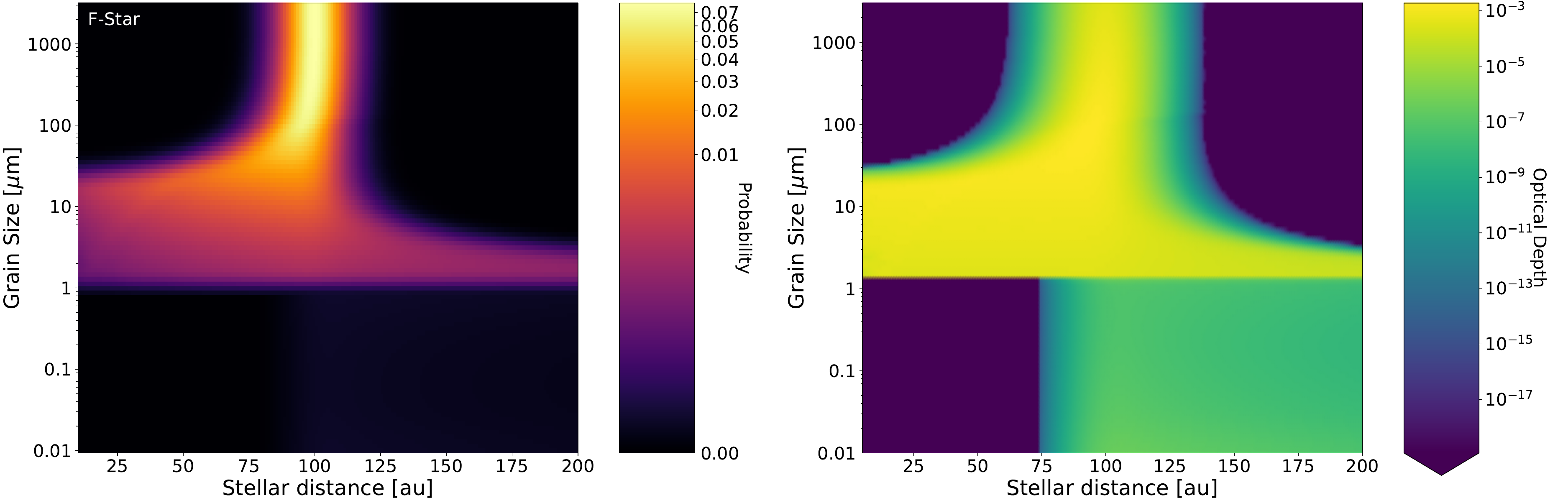}   
    \includegraphics[width=\textwidth, trim = 0.0cm 0.0cm 0.0cm 0.0cm]{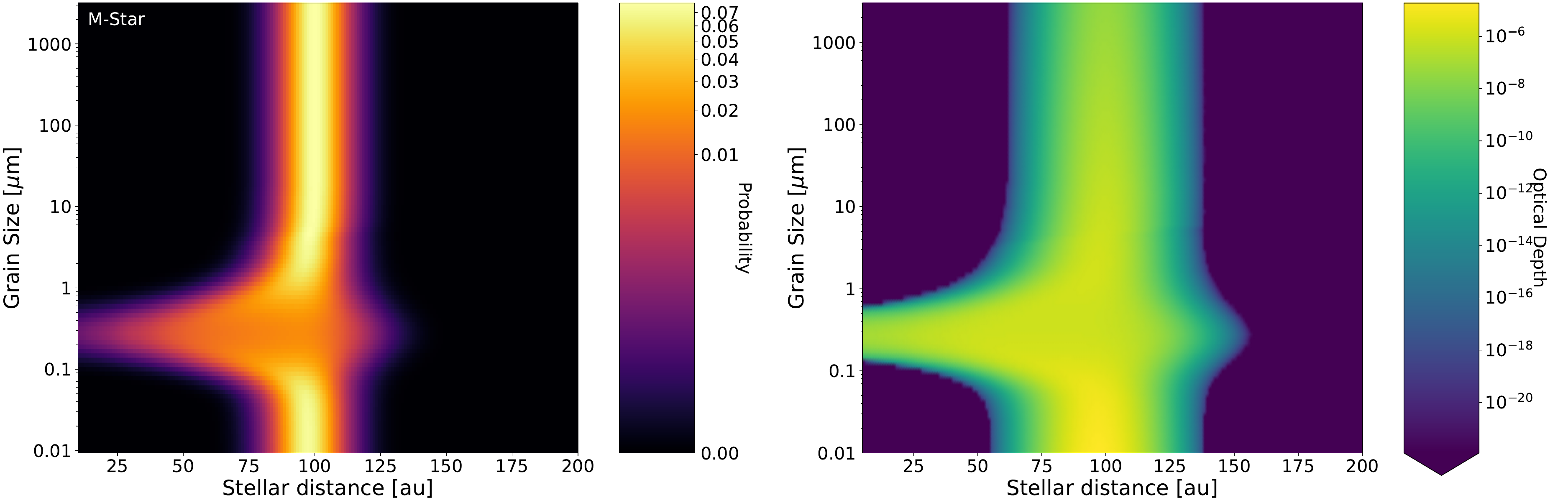}   
   \caption{Probability density (left panels) and optical depth (right panels) distributions grain size as a function of stellar radial distance from the host star for A-, F-, and M-type stars at 100 Myr (top, middle, bottom rows respectively). The probability distributions show the fraction of orbital time grains spend at each radius, while optical depth reflects the column density weighted by grain cross-sections with a power law exponent of $q$ = 3.5 without collisional grooming. The probability density plots reveal the increasing importance of small grains in outer regions for hot stars (A and F).}
   \label{fig:prob+optdepth}
\end{figure*}

To have a direct comparison between stellar types and parameter variations, all systems are placed at a distance of 10\,pc and are assumed to have an age of 100\,Myr. Figure~\ref{fig:prob+optdepth} presents the probability density distributions and corresponding optical depth profiles as functions of grain size and stellar distance for each archetype using the fiducial debris disc configuration, without collisional grooming, in order to isolate the underlying orbital dynamics from collisional attenuation effects. See the bottom row of plots in Figure~\ref{fig:forces} for the corresponding SEDs of these collision-less scenarios, in which all forces are applied to the grains.

\subsection{Dependence on stellar forces}

\begin{figure*}
    \centering
    \includegraphics[width=0.33\textwidth, trim = 0.0cm 2.0cm 0.0cm 0.0cm]{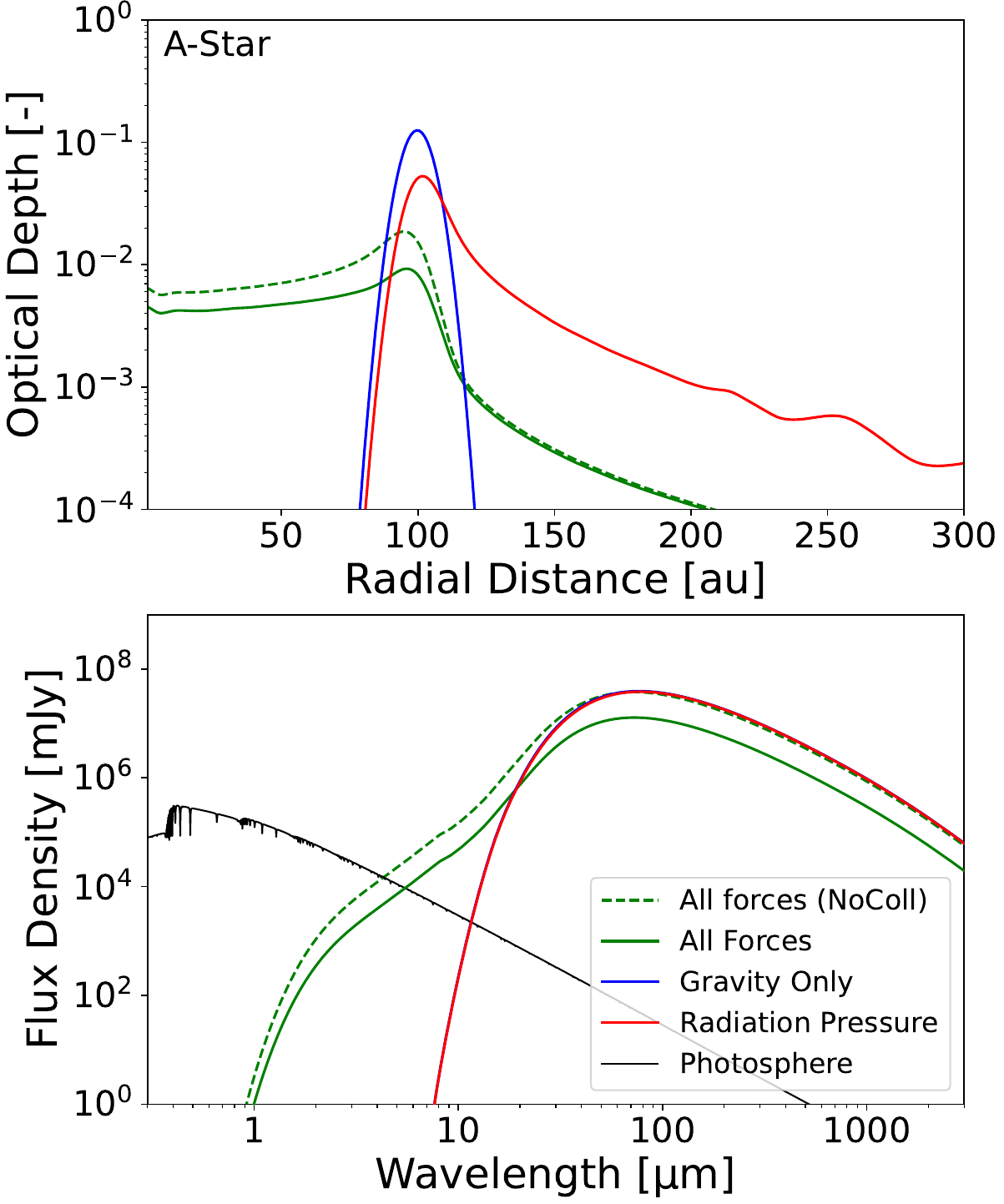}
    \includegraphics[width=0.33\textwidth, trim = 0.0cm 2.0cm 0.0cm 0.0cm]{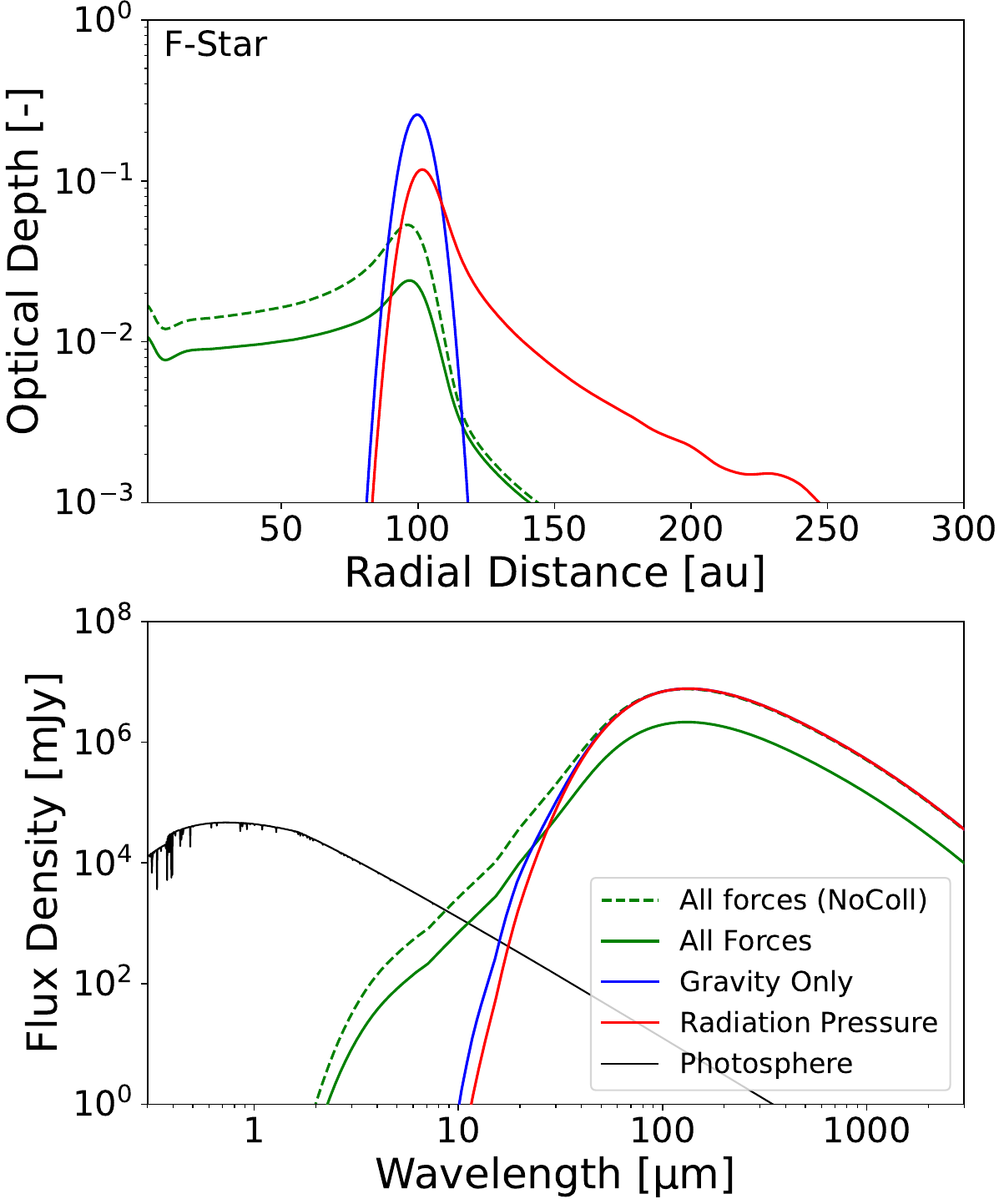}   
    \includegraphics[width=0.33\textwidth, trim = 0.0cm 2.0cm 0.0cm 0.0cm]{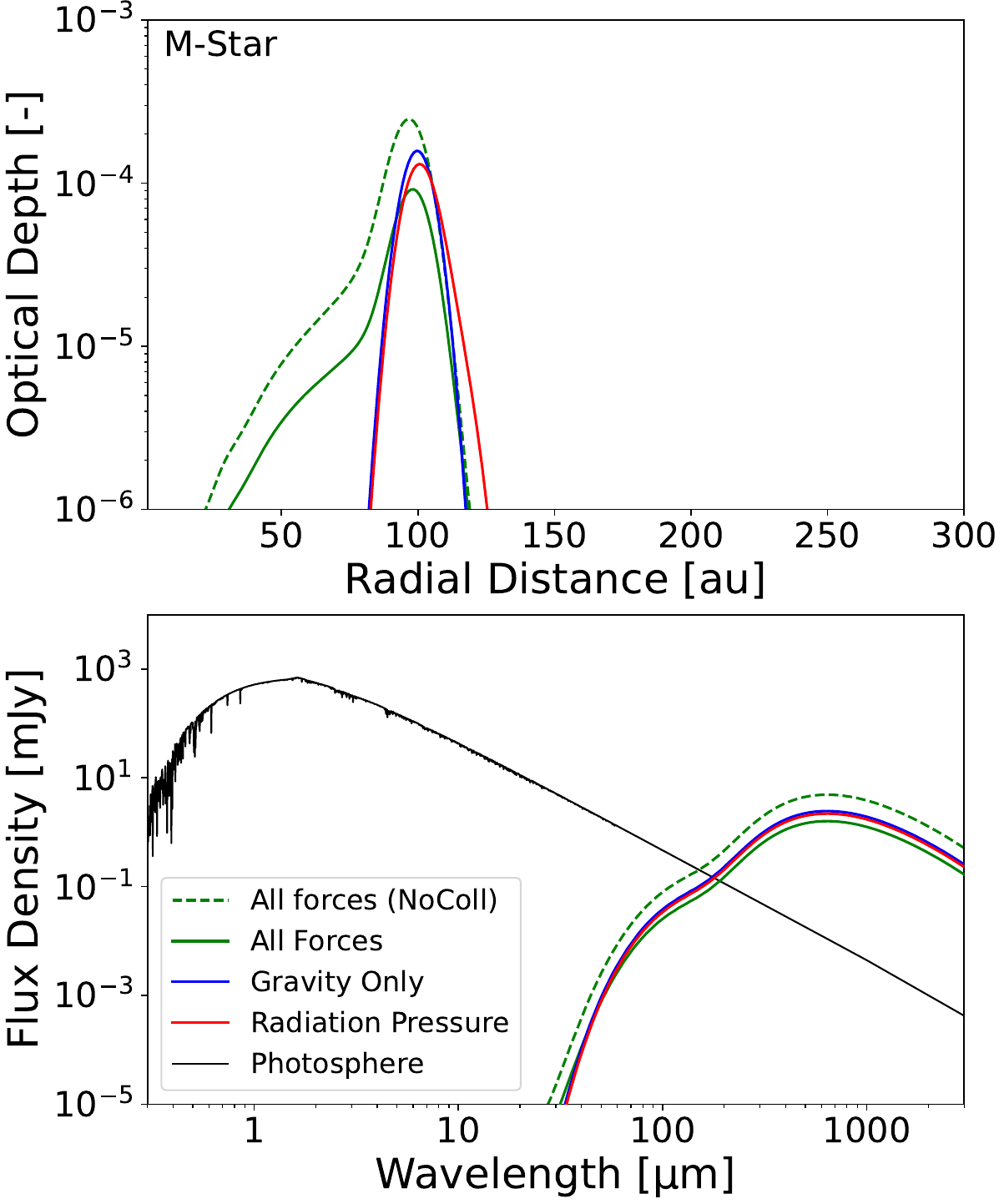}   
    \caption{Effect of different dynamical regimes on disc structure and thermal emission. Each column presents results for A-, F-, and M-type stars respectively. Top panels show optical depth profiles; bottom panels show the resulting SEDs. Three force scenarios are compared: gravity only (circular orbits, blue solid lines); gravity plus radiation pressure (steady-state eccentric orbits, red solid lines); and the complete model including Poynting--Robertson drag and with collisional grooming (solid green lines). The complete model but without collisional grooming (dashed green lines) corresponding to the scenarios presented in Figure \ref{fig:prob+optdepth}.  The dramatic short-wavelength SED enhancement for hot stars reflects the inward migration of small grains due to P-R drag, while the far-infrared remains dominated by large grains at the parent belt location. For M-dwarfs, non-gravitational forces produce minimal perturbations to the disc structure.}
    \label{fig:forces}
\end{figure*}

We investigate the sensitivity of debris disc observables to three distinct force regimes: (i) gravity alone, yielding circular orbits with no grain migration; (ii) gravity and radiation pressure, producing steady-state elliptical orbits; and (iii) the combined effects of gravity, radiation pressure, and P-R drag, which drives long-term orbital decay and inward grain migration. Collisional grooming is applied in all three cases. Figure \ref{fig:forces} presents SEDs for these scenarios, with optical depth profiles shown for reference.

For A-type stars, where radiation pressure forces are substantial (high $\beta$-ratios for small grains), the differences between force scenarios are pronounced and wavelength-dependent. Gravity-only models show narrow optical depth profiles concentrated near the parent belt location. Introduction of radiation pressure significantly extends the outer disc component, particularly for grains with $\beta > 0.1$, while the far-infrared portion of the SED ($\lambda > 100~\mu\mathrm{m}$) remains essentially unchanged, indicating that the majority of thermal emission originates from large, gravitationally-bound grains residing near the birth location. The inclusion of P-R drag produces two changes. At short wavelengths ($\lambda \lesssim 15~\mu\mathrm{m}$) we observe substantially enhanced flux due to the accumulation of warm, inward-spiraling small grains near the star, directly analogous to the inner warm and hot dust components observed in systems like Vega \citep[e.g.,][]{2024Su} and Fomalhaut \citep[e.g.,][]{2023Gaspar}. At the same time, the increased grain density in the inner disc makes collisional removal far more effective, so that the SED is lowered by a factor of ${\sim}3$ at all longer wavelengths without a change in shape.

For F-type stars, the intermediate radiation environment yields qualitatively similar behavior to A-stars. Radiation pressure extends the outer disc to a comparable degree, and P-R drag again produces an inner disc component together with a collisional reduction of the far-infrared and sub-millimetre flux. The P-R drag signature in the short-wavelength SED is, however, much weaker in absolute terms due to the lower stellar luminosity, and is largely hidden beneath the photosphere.

M-type stars present a qualitatively different regime, in which the relative importance of the forces is reversed with respect to the A- and F-star cases. Owing to the much weaker radiation pressure from low-luminosity M dwarfs, even the most strongly affected sub-micron grains reach only $\beta \approx 0.1$, so there is no blow-out population and radiation pressure imparts only modest eccentricities to the smallest bound grains. P--R drag is nevertheless efficient enough at 100~au for grains with $s \lesssim 1~\mu$m to be carried well interior to the belt within the 100~Myr age of the system (Figure~\ref{fig:prob+optdepth}). Consequently, whereas around the A- and F-Stars most of the injected cross-section is removed dynamically within a few orbits, around the M-Star removal proceeds through P--R drag and collisions, and the disc structure is set by gravity, P--R drag and collisional grooming. This does not imply weak collisional processing, since collisions lower the peak optical depth of the belt by a factor of ${\sim}3$. The resulting peak geometric optical depth of the groomed disc, $\tau \sim 10^{-4}$, is comparable to that of bright, but not exceptional, debris discs; this reflects the injection rate adopted to keep the disc detectable above the M-dwarf photosphere rather than a prediction for typical M-dwarf systems.

The radiation-pressure-affected grains that do exist are spread modestly outward from the parent belt, but this changes the peak flux density by only ${\sim}5$ per cent relative to the gravity-only case. P--R drag instead builds an interior component (${\sim}4\times10^{-6}$--$10^{-5}$ between ${\sim}50$ and 75~au) that raises the flux at ${\sim}30$--200~$\mu$m by a factor of ${\sim}3$ in the collisionless model, and collisions partly remove it, leaving the groomed SED only a factor of ${\sim}1.4$ below the gravity-only case at the peak. Under the assumptions of this model, M-dwarf debris discs are therefore dominated by gravity at the parent belt, with P--R drag adding an interior component and radiation pressure making only secondary modifications. We note, however, that the M dwarf AU~Mic hosts a substantial halo that is likely driven by stellar wind forces \citep[e.g.,][]{2017ChiangFung}, which are not currently included in \textsc{Stardust}.

\subsection{Sensitivity to minimum grain size}

\begin{figure*} 
   \centering
   \includegraphics[width=0.33\textwidth, trim = 0.0cm 2.0cm 0.0cm 0.0cm]{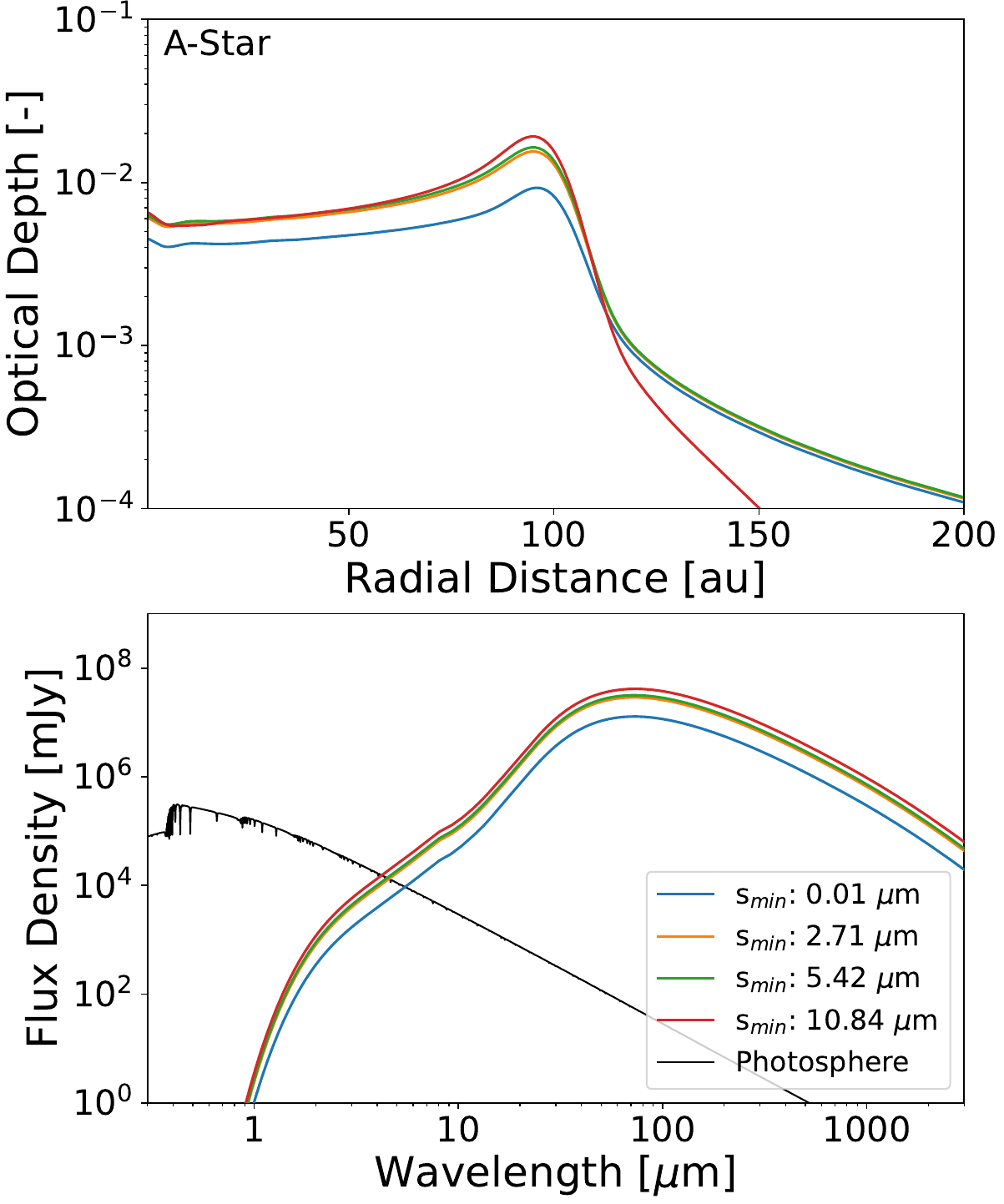}
    \includegraphics[width=0.33\textwidth, trim = 0.0cm 2.0cm 0.0cm 0.0cm]{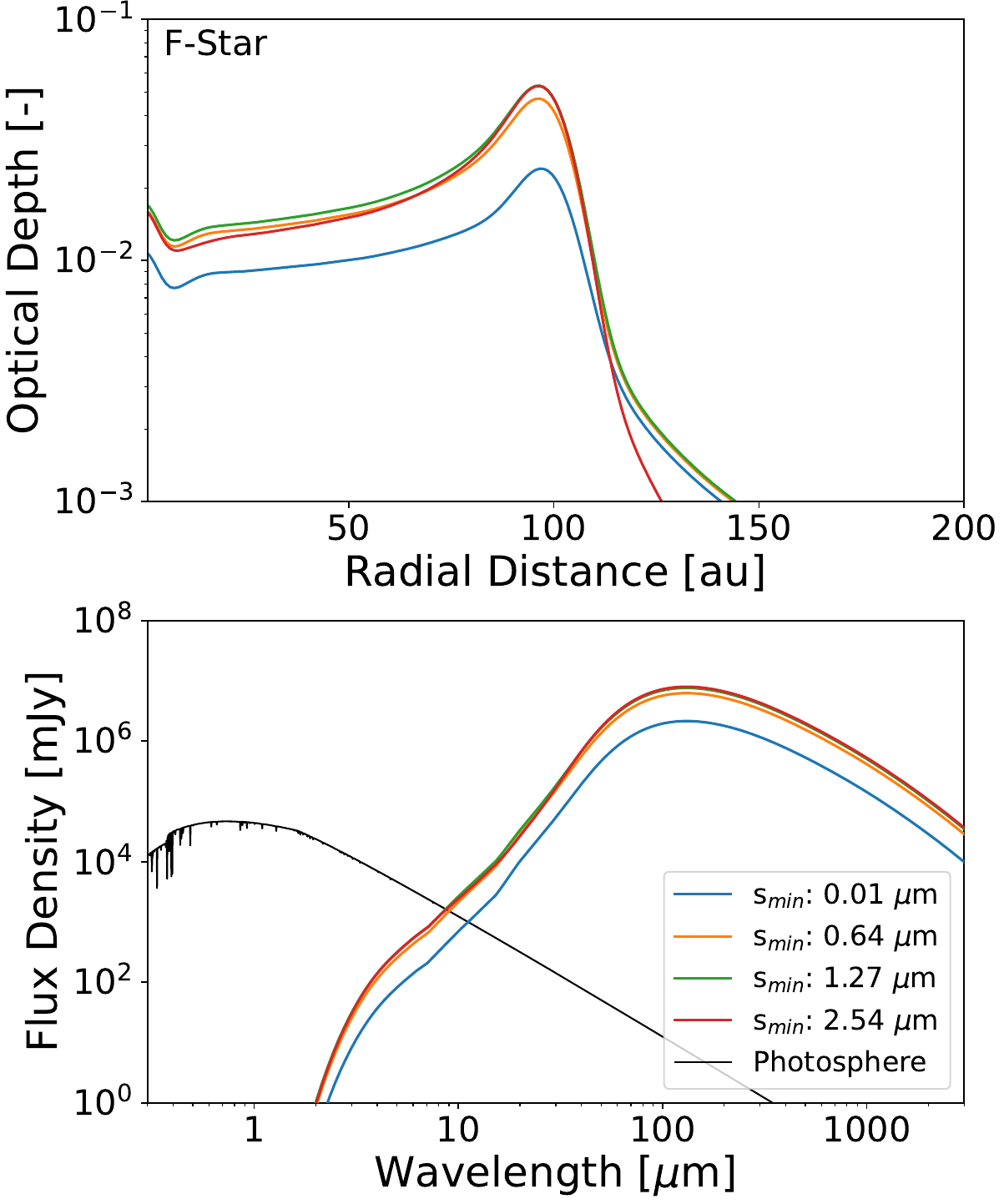}   
    \includegraphics[width=0.33\textwidth, trim = 0.0cm 2.0cm 0.0cm 0.0cm]{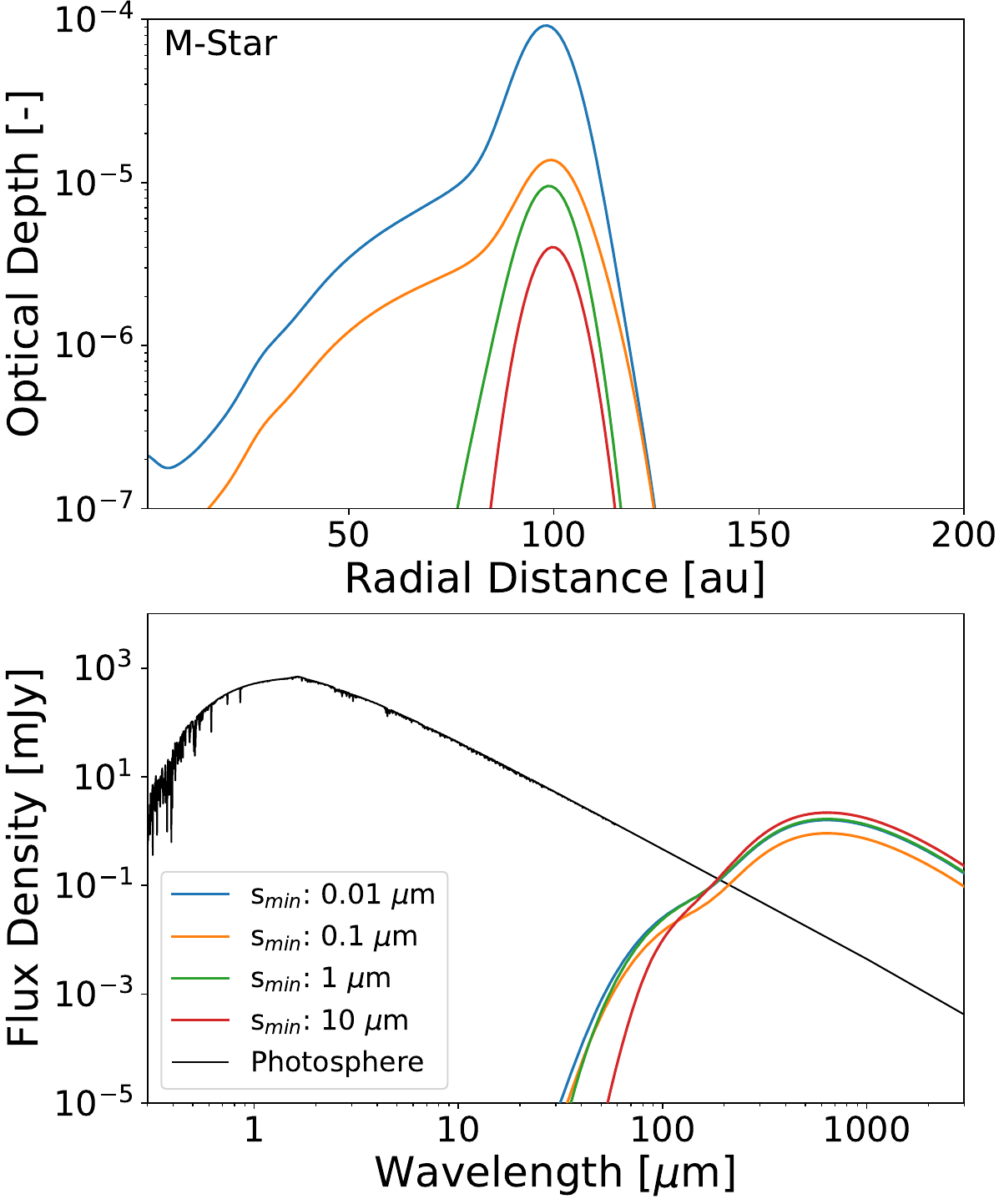}   
   \caption{Impact of minimum grain size on disc properties and thermal emission. Top row displays the geometric optical depth as a function of grain size for each $s_{\min}$ scenario; bottom row shows the corresponding SEDs. For the A- and F-type stars, $s_{\min}$ is varied between $0.01~\mu$m and $2\,s_{\rm blow}$ (legend values of 0.5, 1 and 2\,$s_{\rm blow}$). Raising $s_{\min}$ towards $s_{\rm blow}$ raises the SED by a factor of $\sim$3--4 at the peak without shifting the peak wavelength, and the outer halo is removed only for $s_{\min}=2\,s_{\rm blow}$. For the M-type star, $s_{\min}$ is varied between 0.01 and $10~\mu$m. Raising $s_{\min}$ lowers the belt optical depth by a factor of $\sim$20 but changes the submillimetre peak flux density by only a factor of $\sim$1.4 and suppresses the interior component and the far-infrared shoulder. The injected mass and $q_{\rm inj}=3.5$ are the same in all cases.}
   \label{fig:mingrainsize}
\end{figure*}

The minimum grain size $s_{\min}$ in our model is the lower cut-off of the power-law size distribution imposed at injection, i.e.\ the smallest fragment assumed to be produced by the catastrophic break-up of a parent body. It is therefore a free parameter that encodes the (uncertain) fragmentation physics of the colliding bodies, and is in principle independent of the blow-out size $s_{\rm blow}$, which is set by the stellar radiation field. There is consequently no inconsistency in adopting a reference value
($s_{\min} = 0.01~\mu$m) far below $s_{\rm blow}$: grains injected with $s_{\min} < s < s_{\rm blow}$ are simply placed on unbound trajectories and removed on a dynamical time-scale. A physical lower bound on $s_{\min}$ may be provided by the maximum-surface-energy criterion of \citet{2014KrijtKama}, who showed that the fragment distribution cannot extend below the size at which the surface energy of the fragments exceeds the kinetic energy available in the impact.

Observationally, $s_{\min}$ remains difficult to constrain directly owing to instrumental sensitivity limits \citep[e.g.,][]{2006Krivov,2014Pawellek,2026bMarshall}. To explore its influence we performed parametric variations with $s_{\min} \in \{0.01, 0.5\,s_{\rm blow}, s_{\rm blow}, 2.0\,s_{\rm blow}\}$ for
the A- and F-type stars and $s_{\min} \in \{0.01, 0.1, 1, 10\}~\mu$m for the M-type star. The A/F grid is expressed relative to $s_{\rm blow}$ purely for convenience, as it brackets the transition between models that do and do not inject unbound grains; it is not intended to imply a physical link between the two quantities. The resulting optical depth profiles and SEDs are shown in Figure~\ref{fig:mingrainsize}.

For both the A- and F-type stars, increasing $s_{\min}$ from $0.01~\mu$m towards $s_{\rm blow}$ raises the SED at all wavelengths, by a factor of $\sim$3--4 at the emission peak (Figure~\ref{fig:mingrainsize}). This is not a mass-budget effect, since for $q_{\rm inj}=3.5$ grains below $s_{\rm blow}$ carry only $\sim$2--4 per cent of the injected mass. Instead, it reflects collisional grooming. These grains carry $\sim$90--95 per cent of the injected geometric cross-section and so set much of the collision rate in our model. With them removed, bound grains are destroyed less efficiently and the belt optical depth rises by a factor of $\sim$2, so that the SED for $s_{\min}\gtrsim s_{\rm blow}$ approaches the collisionless SED (Figure~\ref{fig:forces}). The response saturates close to $s_{\rm blow}$, and the peak wavelength is almost independent of $s_{\min}$ ($\approx 70$--$75~\mu$m for the A star and $\approx 130~\mu$m for the F star). The only notable change in the radial structure is in the outer halo, where for $s_{\min}=2\,s_{\rm blow}$ the optical depth falls steeply beyond $\sim 125$~au because the grains with $\beta$ just below 0.5 are removed. The infrared excess produced by a given collisional mass input therefore depends moderately on where $s_{\min}$ lies relative to $s_{\rm blow}$, consistent with observational inferences that systems with efficient production of grains near the blow-out limit show enhanced mid-infrared excess \citep[e.g.,][]{2005Rieke,2006Moor,2014KennedyW}.

For the M-type star, the response to $s_{\min}$ differs from that of the A- and F-type stars (Figure~\ref{fig:mingrainsize}). Because $\beta \propto L_{\star}/M_{\star}$ is small (e.g., $L_{\star} = 0.07\,L_{\odot}$ and $M_{\star} = 0.57\,M_{\odot}$) reaches a maximum below 0.5 and then decreases toward smaller sizes.  Thus, no grains are unbound in our model, so blow-out does not set a lower limit on the grain size. Stellar wind forces, which can matter for M dwarfs, are not included. Raising $s_{\min}$ from $0.01~\mu$m to $10~\mu$m lowers the belt optical depth by a factor of $\sim$20, because the smallest grains dominate the geometric cross-section, but changes the submillimetre peak flux density by only a factor of $\sim$1.4, since these grains emit inefficiently at long wavelengths. The SED peak stays near 600--700~$\mu$m for all $s_{\min}$, and the dust emission remains below the photosphere shortward of $\sim$200~$\mu$m. The interior component visible in the optical depth profile inside $\sim 75$~au is present only for $s_{\min}\lesssim 0.1~\mu$m, and a far-infrared shoulder at $\sim 30$--200~$\mu$m is present for $s_{\min}\le 1~\mu$m and largely suppressed at $s_{\min} = 10~\mu$m. The shape of the far-infrared to submillimetre SED, and not its absolute level, is therefore the more robust indicator of $s_{\min}$ for M-type hosts, since the level also depends on the injected mass.

\subsection{Collisional cascade and power-law exponent}\label{ssec:q}

\begin{figure} 
   \centering
   \includegraphics[width=0.4\textwidth, trim = 2.0cm 0.0cm 2.0cm 0.0cm]{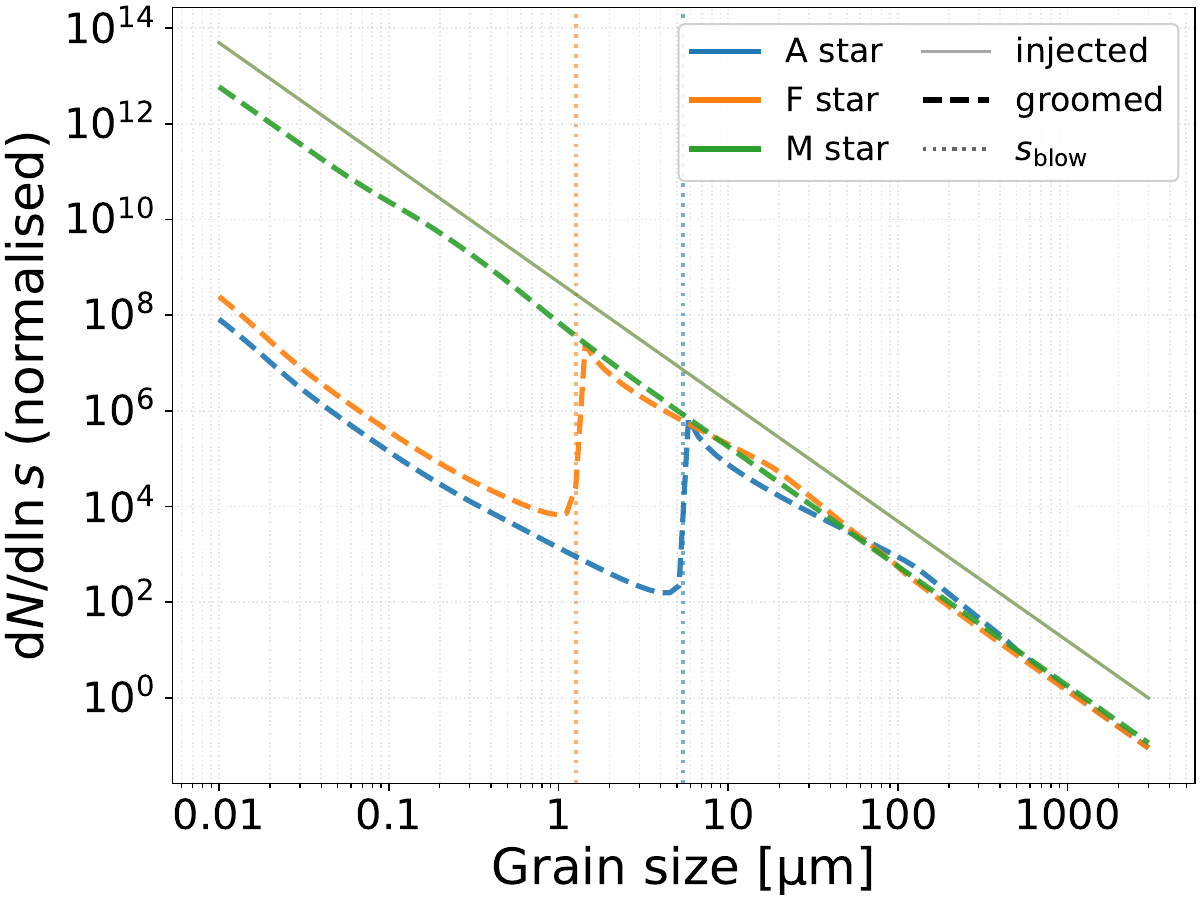}
    \caption{Grain size distributions for the fiducial injected exponent $q_{\rm inj} = 3.5$ for the A-type (blue), F-type (orange) and M-type (green) stars. Thin solid line shows the injected distribution for reference and thick dashed lines show the final collisionally groomed distribution, each integrated over the whole disc and normalised to the injected number of grains in the largest size bin. Vertical dotted lines mark the blow-out size $s_{\rm blow}$ for the A- and F-type stars (5.4 and 1.3~$\mu$m respectively); no grains are unbound around the M-type star. The best-fitting exponents by disc region and grain regime are given in
Table~\ref{tab:q_location}.}
   \label{fig:q_evolution}
\end{figure}

\begin{table}
\centering
\small
\setlength{\tabcolsep}{4pt}
\caption{Power-law exponent $q$ ($\mathrm{d}N/\mathrm{d}s \propto s^{-q}$) of the collisionally groomed size distribution in different regions of the disc for the fiducial injection exponent $q_{\rm inj}=3.5$. Each row (``population'') is a subset of grains defined by host star and dynamical state: ``all grains'' includes every grain size, ``bound'' only grains with $\beta < 0.5$, and ``unbound'' only grains with $\beta \ge 0.5$; the blow-out bin is excluded from all fits. The columns give the fit over the whole disc (``All'') and over three radial regions: the belt, $|r - r_{\rm m}| \le 1.5\,\mathrm{HWHM}$, and the regions interior (``Inner'') and exterior (``Outer'') to it. No grains are unbound for the M star, so its all-grains and bound values coincide and a single row is given for each age.}
\label{tab:q_location}
\begin{tabular}{lcccc}
\hline\hline
Population & All & Inner & Belt & Outer \\
\hline
A, all grains        & $2.16 \pm 0.07$ & $1.73 \pm 0.10$ & $2.05 \pm 0.07$ & $2.51 \pm 0.06$ \\
A, bound             & $3.41 \pm 0.03$ & $3.67 \pm 0.07$ & $3.03 \pm 0.02$ & $3.76 \pm 0.06$ \\
A, unbound           & $3.17 \pm 0.04$ & $3.37 \pm 0.01$ & $3.32 \pm 0.02$ & $3.14 \pm 0.04$ \\
F, all grains        & $2.35 \pm 0.07$ & $1.98 \pm 0.12$ & $2.15 \pm 0.07$ & $2.66 \pm 0.06$ \\
F, bound             & $3.51 \pm 0.02$ & $3.85 \pm 0.04$ & $3.21 \pm 0.02$ & $3.66 \pm 0.04$ \\
F, unbound           & $3.29 \pm 0.05$ & $3.40 \pm 0.02$ & $3.38 \pm 0.03$ & $3.28 \pm 0.05$ \\
M, all grains        & $3.52 \pm 0.01$ & $3.68 \pm 0.03$ & $3.48 \pm 0.01$ & $3.49 \pm 0.01$ \\
\hline
\end{tabular}
\end{table}

\begin{figure*} 
   \centering
   \includegraphics[width=0.33\textwidth, trim = 0.0cm 2.0cm 0.0cm 0.0cm]{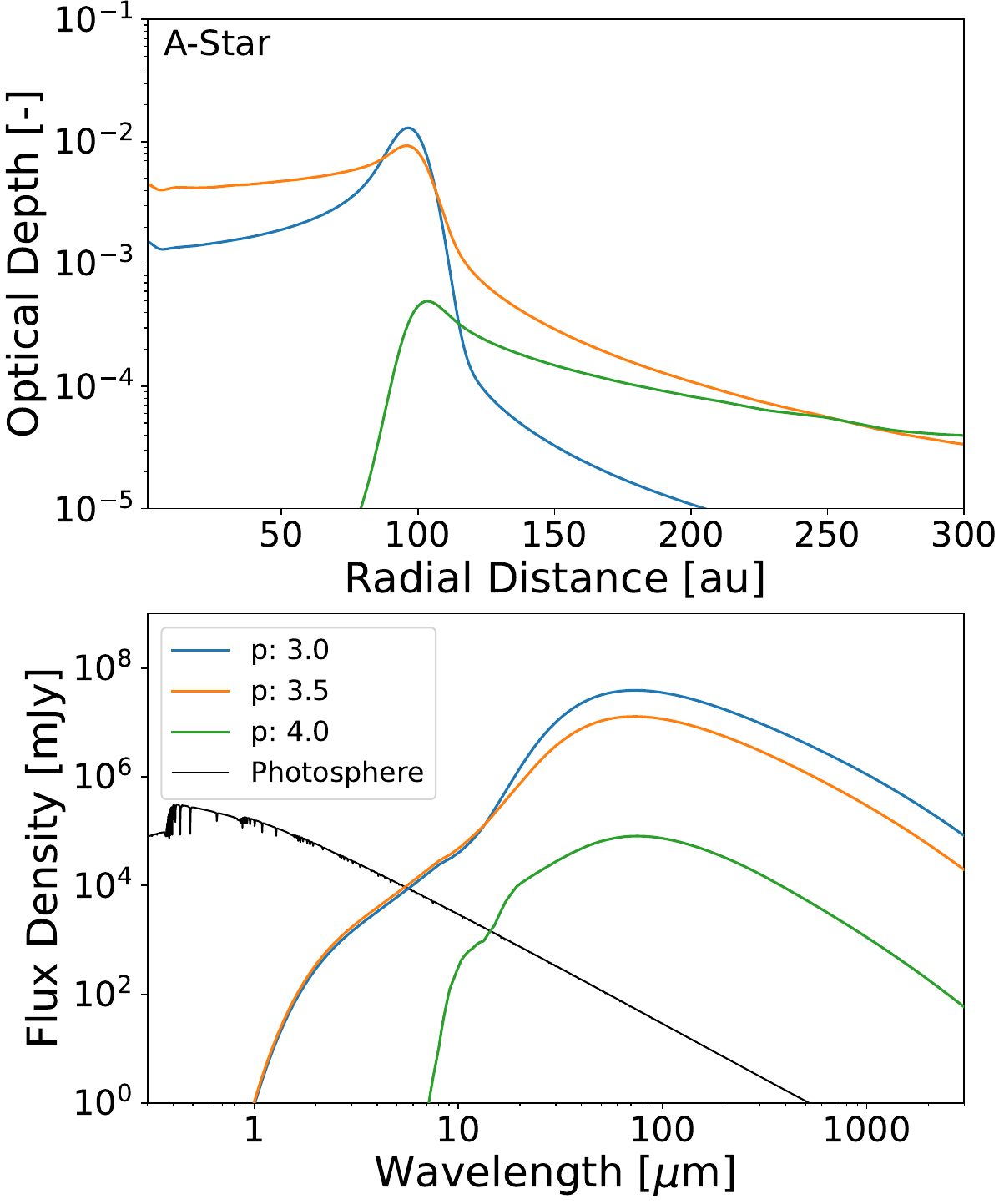}
    \includegraphics[width=0.33\textwidth, trim = 0.0cm 2.0cm 0.0cm 0.0cm]{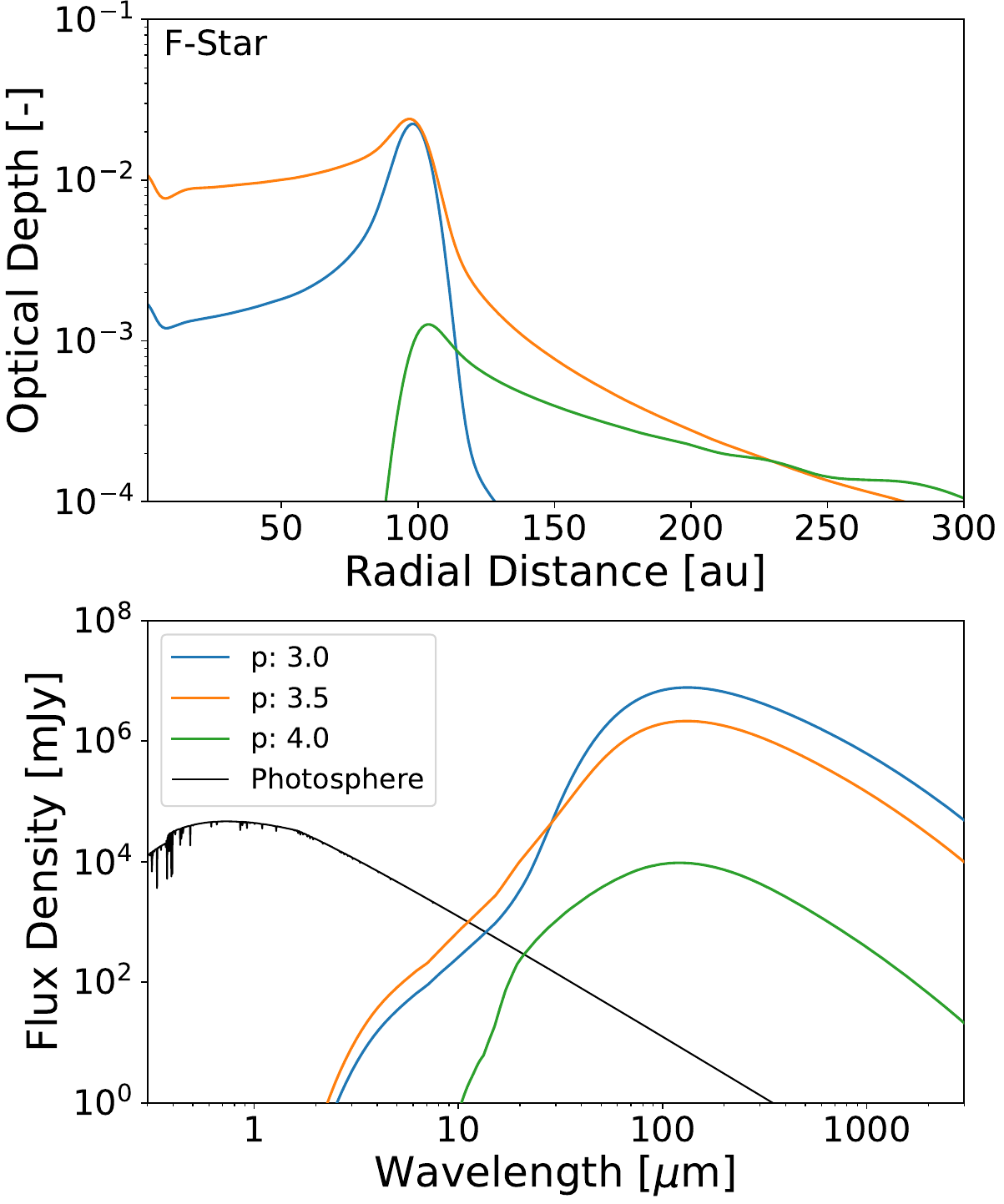}   
    \includegraphics[width=0.33\textwidth, trim = 0.0cm 2.0cm 0.0cm 0.0cm]{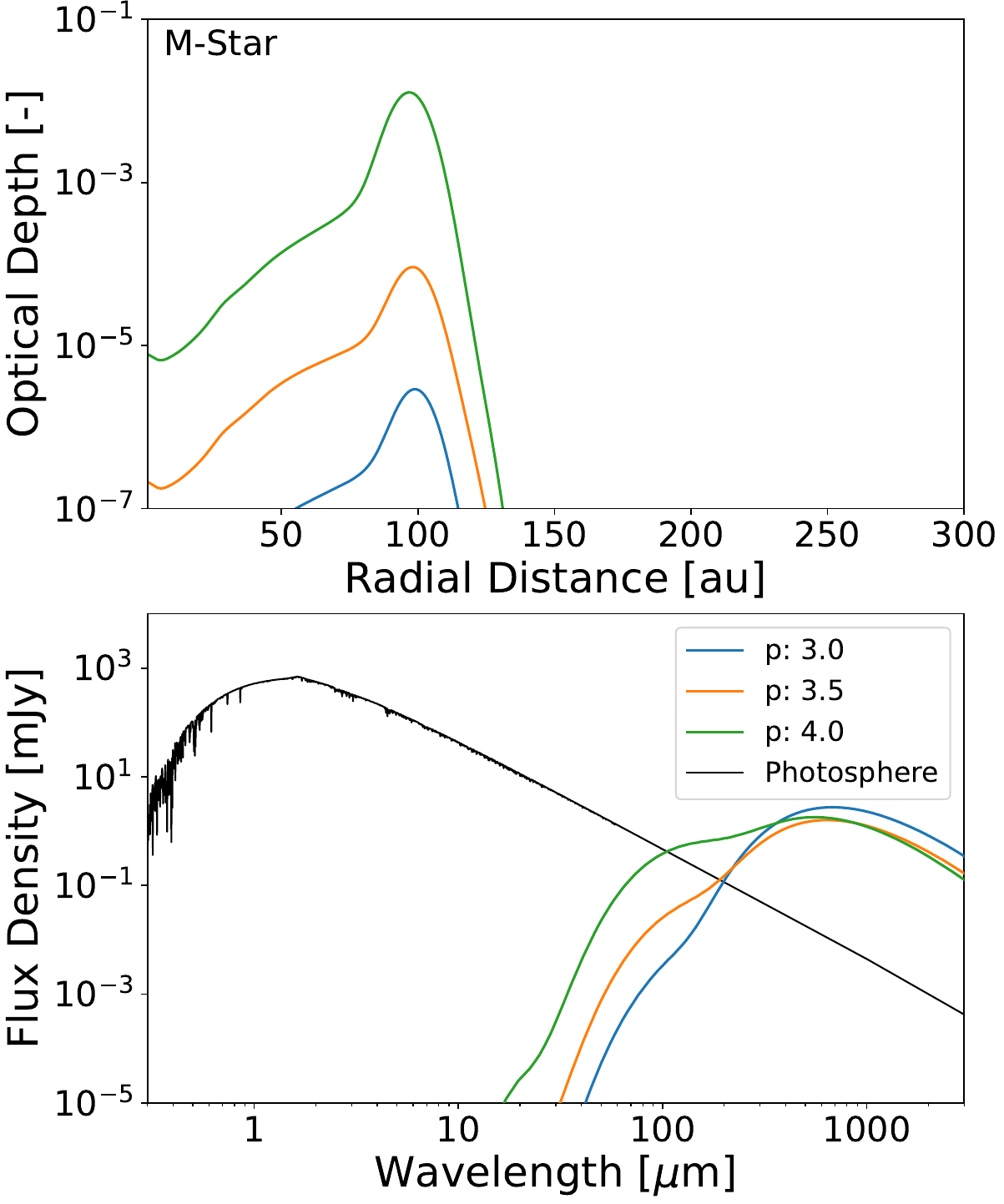}   
   \caption{Impact of the injected grain size-distribution exponent $q_{\rm inj}$ (with $\mathrm{d}N \propto s^{-q}\,\mathrm{d}s$ at injection) on thermal emission for the A-, F- and M-type stars (columns). Top panels show the geometric optical depth for $q_{\rm inj}=3.0$ (blue), 3.5 (orange) and 4.0 (green), and bottom panels show the resulting SEDs. For the A- and F-type stars, increasing $q_{\rm inj}$ lowers the SED at all wavelengths, by two to three orders of magnitude at the peak between $q_{\rm inj}=3.0$ and 4.0. The mid-infrared excess from the interior population is present at $q_{\rm inj}=3.0$ and 3.5 and absent at 4.0, and the belt optical depth falls by about an order of magnitude between $q_{\rm inj}=3.5$ and 4.0. For the M-type star, the belt optical depth increases with $q_{\rm inj}$ by about three and a half orders of magnitude and the far-infrared excess grows, whereas the peak flux density is highest at $q_{\rm inj}=3.0$ and lower by a factor of $\sim$1.7 at 3.5 and 4.0. The injected mass is the same in all cases.}
    \label{fig:r_q}
\end{figure*}
 
To assess the sensitivity of debris disc observables of the size exponent ($q$) that is initially produced in the planetesimal belt, we conducted a systematic exploration with $q \in \{3.0, 3.5, 4.0\}$ while maintaining all other fiducial parameters constant. These values bracket the observed median exponent \citep{2026bMarshall}, with $q_{\rm inj}=3.5$ the Dohnanyi slope adopted as our fiducial value, while $q_{\rm inj}=3.0$ and 4.0 correspond to relatively more large grains and more small grains, respectively.

Before examining the observational consequences, we first establish which size distributions are actually realised, since the injected exponent need not survive the action of stellar forces and collisions. Figure~\ref{fig:q_evolution} compares the final collisionally groomed distributions for the fiducial $q_{\rm inj} = 3.5$ for each stellar type, and Table~\ref{tab:q_location} lists the best-fitting exponent of the groomed distribution over all radii and  separately interior to, within ($|r - r_{\rm m}| \le 1.5\,\mathrm{HWHM}$) and exterior to the belt, for the bound ($\beta < 0.5$) and unbound ($\beta \ge 0.5$) populations; the bin at the blow-out transition is excluded from all fits.

We now quantify the departure from the injected exponent as $\Delta q \equiv q_{\rm groomed} - q_{\rm inj}$.  Compared with the injected exponent, the groomed distributions show four main differences. First, the bound population measured over the whole disc remains close to the injected value ($\Delta q = -0.09$ and $+0.01$ for the A- and F-type stars), so the injection-dominated regime preserves the overall slope of the grains that stay in the system. Second, this agreement hides a strong dependence on location. Within the belt, the bound population is flatter than injected ($\Delta q = -0.47$ and $-0.29$ for the A and F stars), whereas interior to the belt and in the outer halo it is steeper ($\Delta q = +0.17$ to $+0.35$ and $+0.16$ to $+0.26$, respectively); the whole-disc agreement is therefore a net effect of regions that deviate in opposite directions.

The outer steepening is consistent with the bound grains that reach the halo being preferentially those with $\beta$ just below 0.5, whose eccentric orbits carry them well beyond the belt. Third, the unbound population is systematically flatter than injected in every region ($\Delta q \approx -0.1$ to $-0.4$), with weak radial variation. Finally, for the A- and F-type stars, a single power law fitted across the blow-out discontinuity is far flatter than injected ($\Delta q \approx -0.8$ to $-1.8$), reflecting the depletion of unbound grains and not the slope of the underlying distribution.

The M-type star, which has no unbound grains, shows a different pattern. The groomed exponent over the whole disc is close to the injected value ($\Delta q = +0.02$), but it varies with location, where it is steeper than injected interior to the belt ($\Delta q = +0.18$) and close to injected within and beyond it ($\Delta q = -0.02$ and $-0.01$). We now examine how the injected exponent affects the resulting optical depth and thermal emission.

The injected exponent $q_{\rm inj}$ has one of the largest effects on the thermal emission among the parameters investigated, but the response differs between stellar types (Figure~\ref{fig:r_q}); in all cases the injected mass is held fixed.

For the A- and F-type stars, increasing $q_{\rm inj}$ from 3.0 to 4.0 lowers the SED at all wavelengths, with the peak flux density falling by roughly two to three orders of magnitude and the millimetre flux by roughly three. The peak wavelength changes little ($\approx 75~\mu$m for the A star and $\approx 120$--130~$\mu$m for the F star). The SED narrows mainly on the short-wavelength side: the mid-infrared excess present at $q_{\rm inj} = 3.0$ and 3.5, which arises from the interior population in the optical depth profile, is absent at $q_{\rm inj} = 4.0$. The belt optical depth falls by about an order of magnitude between $q_{\rm inj}=3.5$ and 4.0, while the extended halo at $r \gtrsim 150$~au is weak at $q_{\rm inj} = 3.0$ and stronger at 3.5 and 4.0. A plausible reason is that a steeper distribution places a larger share of the injected mass in grains near or below the blow-out size, which are lost or ground down, leaving fewer large grains to carry the emission.

The M-type star behaves differently, because no grains are unbound and small grains are retained. Its belt optical depth increases with $q_{\rm inj}$ by about three and a half orders of magnitude, and the SED develops a growing far-infrared excess that at $q_{\rm inj} = 4.0$ exceeds the photosphere from $\sim$100~$\mu$m. The long-wavelength flux does not follow the optical depth. The peak flux density is highest at $q_{\rm inj}=3.0$ and lower by a factor of $\sim$1.7 at $q_{\rm inj}=3.5$ and 4.0, which have nearly identical peaks.

Because the injected mass is fixed here, absolute flux levels should not be over-interpreted; when the mass is a free parameter, the constraint on $q$ comes from the SED shape (the short-wavelength cut-off or excess and the submillimetre slope) more than from its amplitude. This numerically-derived sensitivity of the SED to $q$ is consistent with the analytical treatment of \citet{2020Lohne}, where they show that $q$ is more sensitive to the observed millimetre power-law slope than the widely-used linear approximation of \citet{2006Draine} predicts. The true relation instead depends on grain composition through the size, relative to the observing wavelength, at which grains transition from absorbing throughout their volume (when small) to absorbing only at their surface (when large and opaque).

\subsection{Mass injection rate dependence}

\begin{figure*} 
   \centering
   \includegraphics[width=0.33\textwidth, trim = 0.0cm 0.0cm 0.0cm 0.0cm]{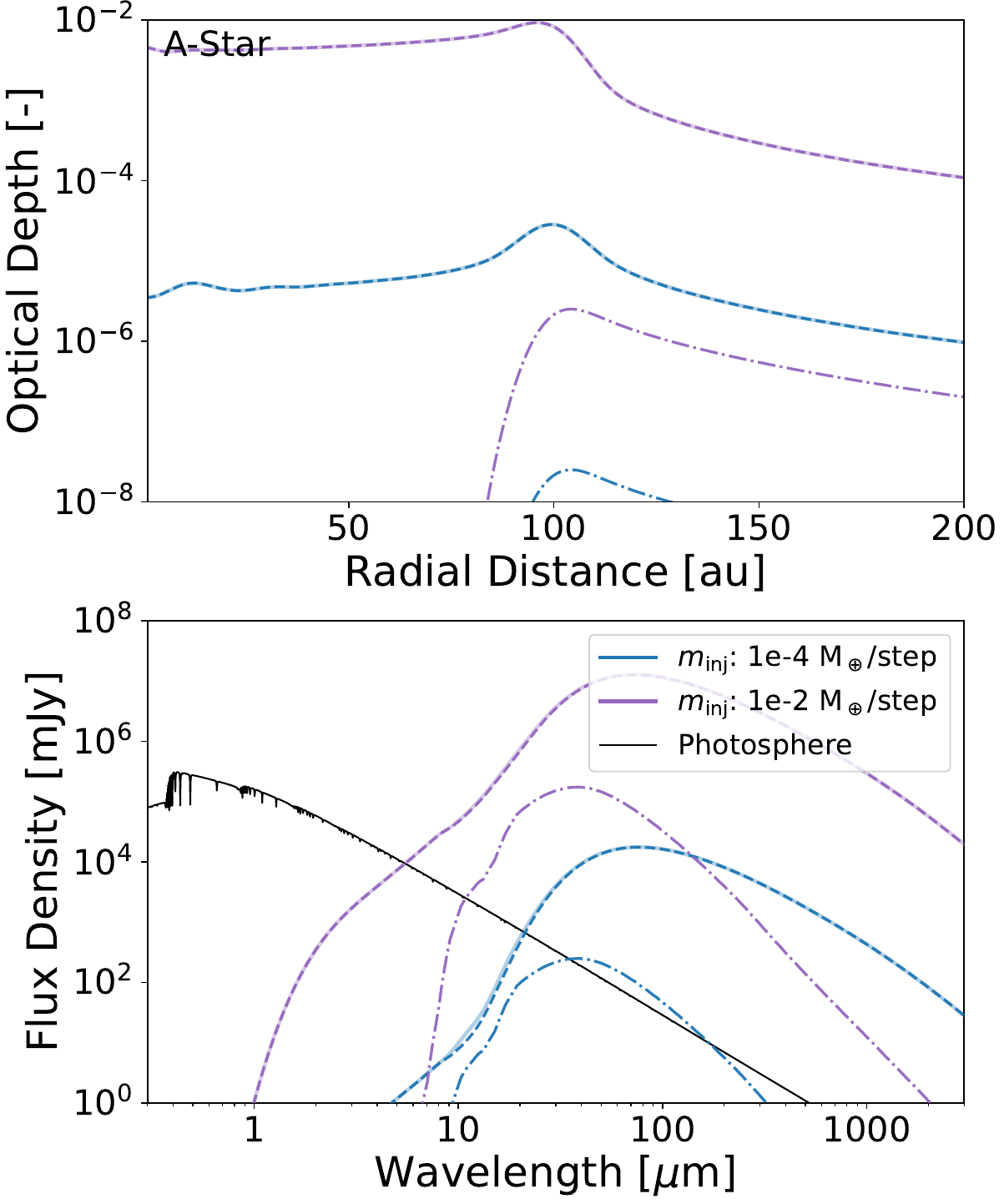}
    \includegraphics[width=0.325\textwidth, trim = 0.0cm 0.0cm 0.0cm 0.0cm]{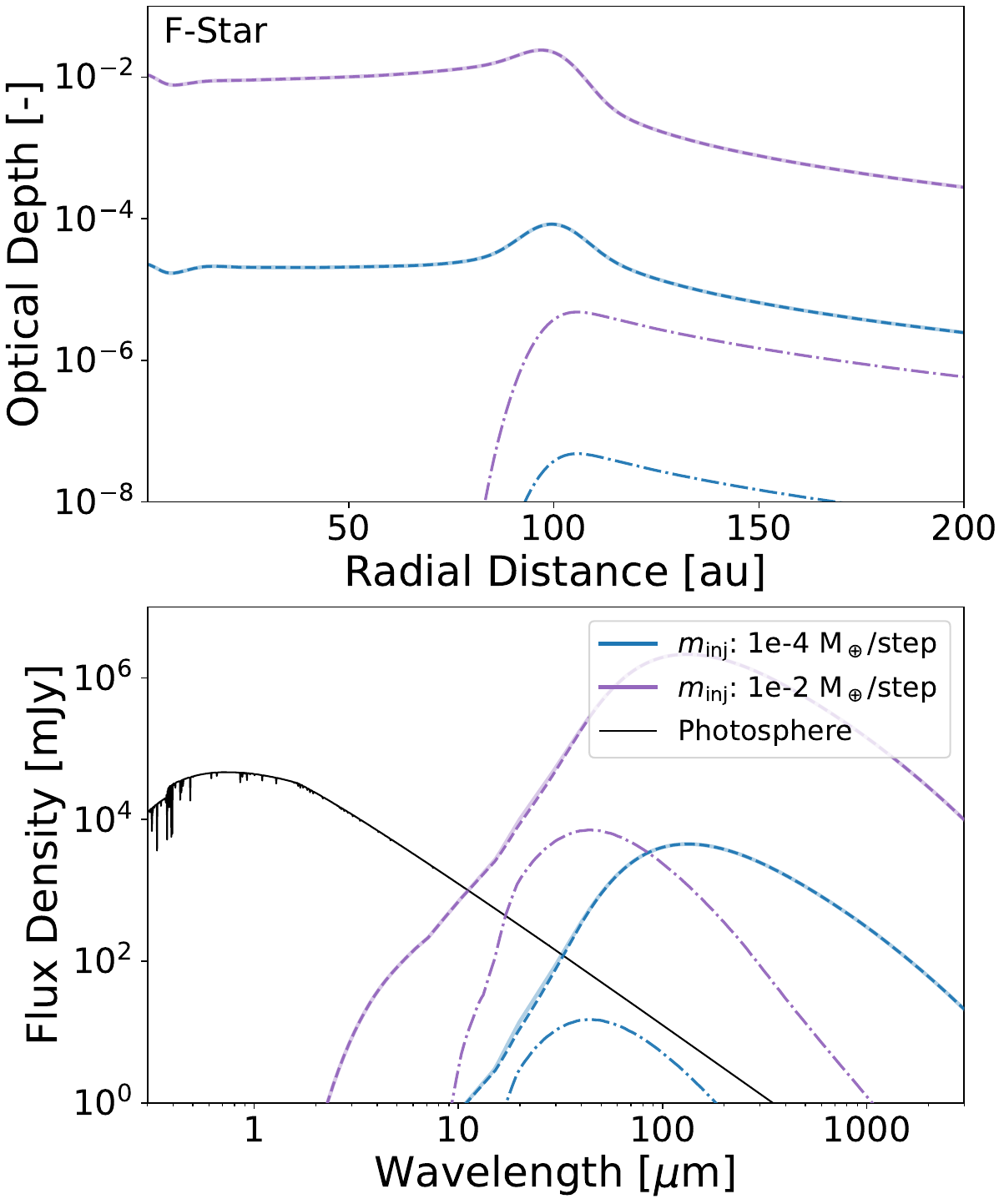}   
    \includegraphics[width=0.32 \textwidth, trim = 0.0cm 0.0cm 0.0cm 0.0cm]{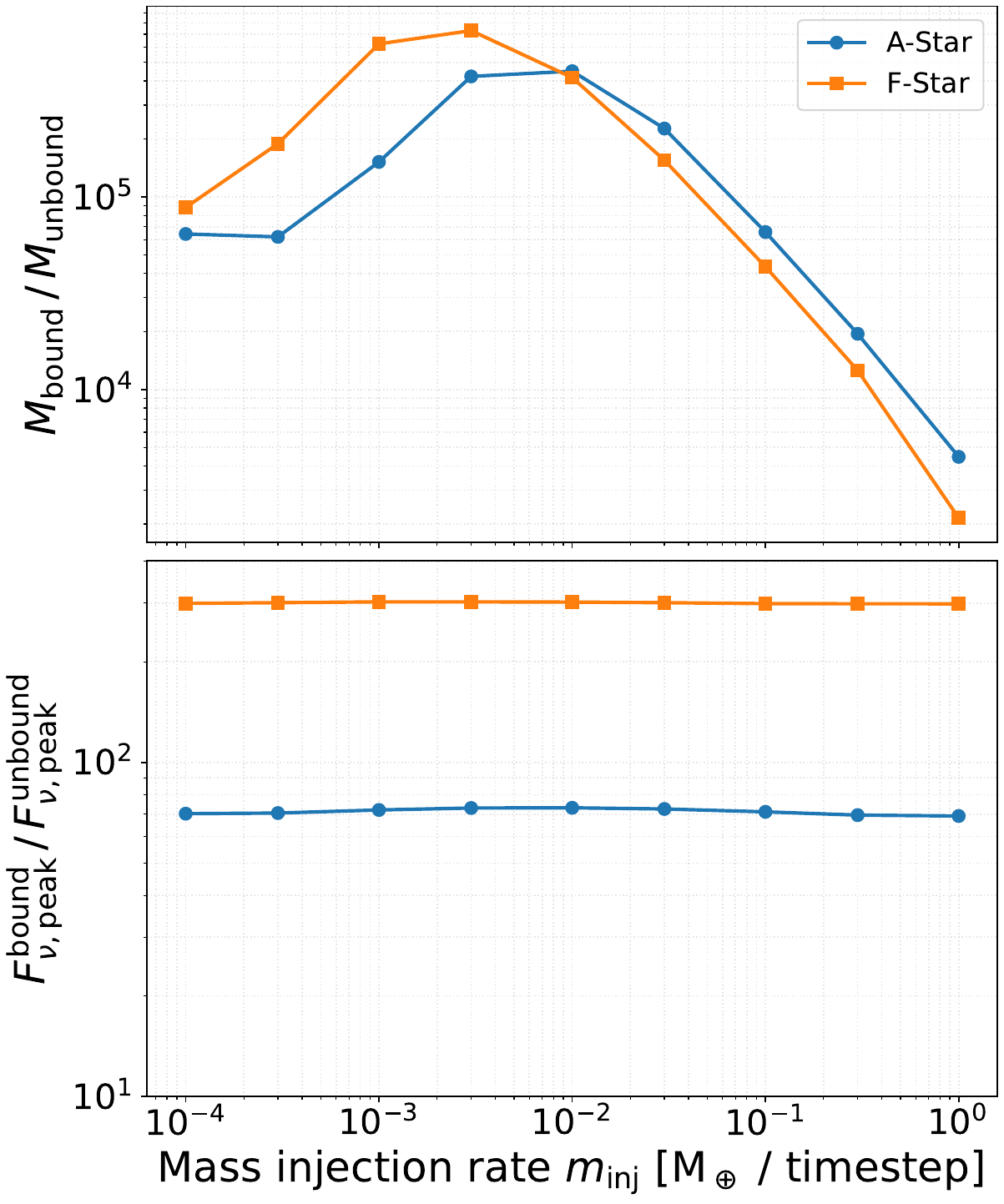} 
    \caption{Dependence on the mass injection rate ($m_{\rm inj}$) for the fiducial $s_{\min} = 0.01~\mu$m, $q = 3.5$, $r_{\rm m} = 100$~au models. Left and middle columns: radial optical depth profiles (top) and SEDs (bottom) for the A- and F-type stars at $m_{\rm inj} = 10^{-4}$ (blue) and $10^{-2}~\mathrm{M}_{\oplus}$ per timestep (cyan). Solid lines show all grains, dashed lines bound grains ($\beta < 0.5$) and dash-dotted lines unbound grains ($\beta \ge 0.5$); the black line is the stellar photosphere. Right column: ratio of retained bound-to-unbound dust mass (top) and of bound-to-unbound  peak flux density (bottom) as a function of $m_{\rm inj}$ for the A (blue) and F (orange) stars.}
\label{fig:minj}
\end{figure*}

The parametric studies above hold the mass injection rate fixed at
$m_{\rm inj} = 10^{-2}~\mathrm{M}_{\oplus}$ per timestep for A- and F-stars. This choice does not affect the dynamics of individual grains, but it does affect the balance between the bound and unbound populations: unbound grains ($\beta \ge 0.5$) are removed by radiation pressure on a dynamical time-scale independent of the dust density, whereas bound grains are removed mainly by collisions at a rate that scales with the optical depth, and hence with $m_{\rm inj}$. To quantify this we repeated the fiducial A- and F-star models ($s_{\min} = 0.01~\mu$m, $q = 3.5$,
$r_{\rm m} = 100$~au) for nine injection rates between $10^{-4}$ and
$1~\mathrm{M}_{\oplus}$ per timestep. Figure~\ref{fig:minj} shows the radial optical depth profiles and SEDs at $m_{\rm inj} = 10^{-4}$ and
$10^{-2}~\mathrm{M}_{\oplus}$ per timestep (left and middle columns), decomposed into all, bound and unbound grains, together with the bound-to-unbound ratios of retained mass and peak flux density across the full sweep (right column).

The unbound population scales linearly with $m_{\rm inj}$ throughout, with its peak wavelength ($\sim$39 and $\sim$44~$\mu$m for the A and F stars) and emission-weighted temperature unchanged at every injection rate. The bound grains do not. Between $10^{-4}$ and $10^{-2}~\mathrm{M}_{\oplus}$ per timestep their optical depth grows by a factor of $\sim$300 for a factor of 100 in $m_{\rm inj}$, so the bound-to-unbound ratios of optical depth and retained mass increase (Figure~\ref{fig:minj}, top right); above $\sim 3\times10^{-2}~\mathrm{M}_{\oplus}$ per timestep collisional removal takes over and the ratios fall steeply. The rising branch at low $m_{\rm inj}$ is a numerical rather than physical feature: the collisional treatment applies a fixed number of iterations per timestep rather than
converging to a strict steady state, which leaves the bound population under-depleted when the optical depth is low. The bound-to-unbound mass ratios below the fiducial rate should therefore be regarded as upper limits.

The SED is far less sensitive than the mass partition. Bound grains dominate the emission at all injection rates, with a bound-to-unbound peak flux ratio of $\approx 70$ (A star) and $\approx 300$ (F star) that is constant to within 5 per cent over four decades in $m_{\rm inj}$ (Figure~\ref{fig:minj}, bottom right). The peak of the total SED, set by the bound grains, shifts by less than 4 per cent (73--78~$\mu$m for the A star, 131--134~$\mu$m for the F-star), and the sub-millimetre slope is unchanged. Only the mid-infrared wing shortward of $\sim$30~$\mu$m, which traces the smallest bound grains, responds appreciably, brightening relative to the peak as $m_{\rm inj}$ increases towards the fiducial value. Changing $m_{\rm inj}$ therefore mainly rescales the total flux while leaving the peak wavelength and sub-millimetre slope
unchanged. The sub-millimetre slope is thus a robust constraint on $q$, independent of the poorly known injection rate; the mid-infrared excess constrains $s_{\min}$ but retains a mild degeneracy with $m_{\rm inj}$. In both cases the shape of the SED is a more reliable discriminant than its absolute flux level.

\subsection{Debris belt architecture}

The spatial structure of a debris discs directly impacts the observed thermal emission and places critical constraints on the dynamical history of the system. We systematically explored variations in three aspects of belt architecture -- location, width, and asymmetric profile -- using the fiducial grain size distribution ($q=3.5$, $s_{\min} = 0.01~\mu$m) while modifying the radial density profile.

\subsubsection{Belt location}

\begin{figure*} 
   \centering
   \includegraphics[width=0.33\textwidth, trim = 0.0cm 2.0cm 0.0cm 0.0cm]{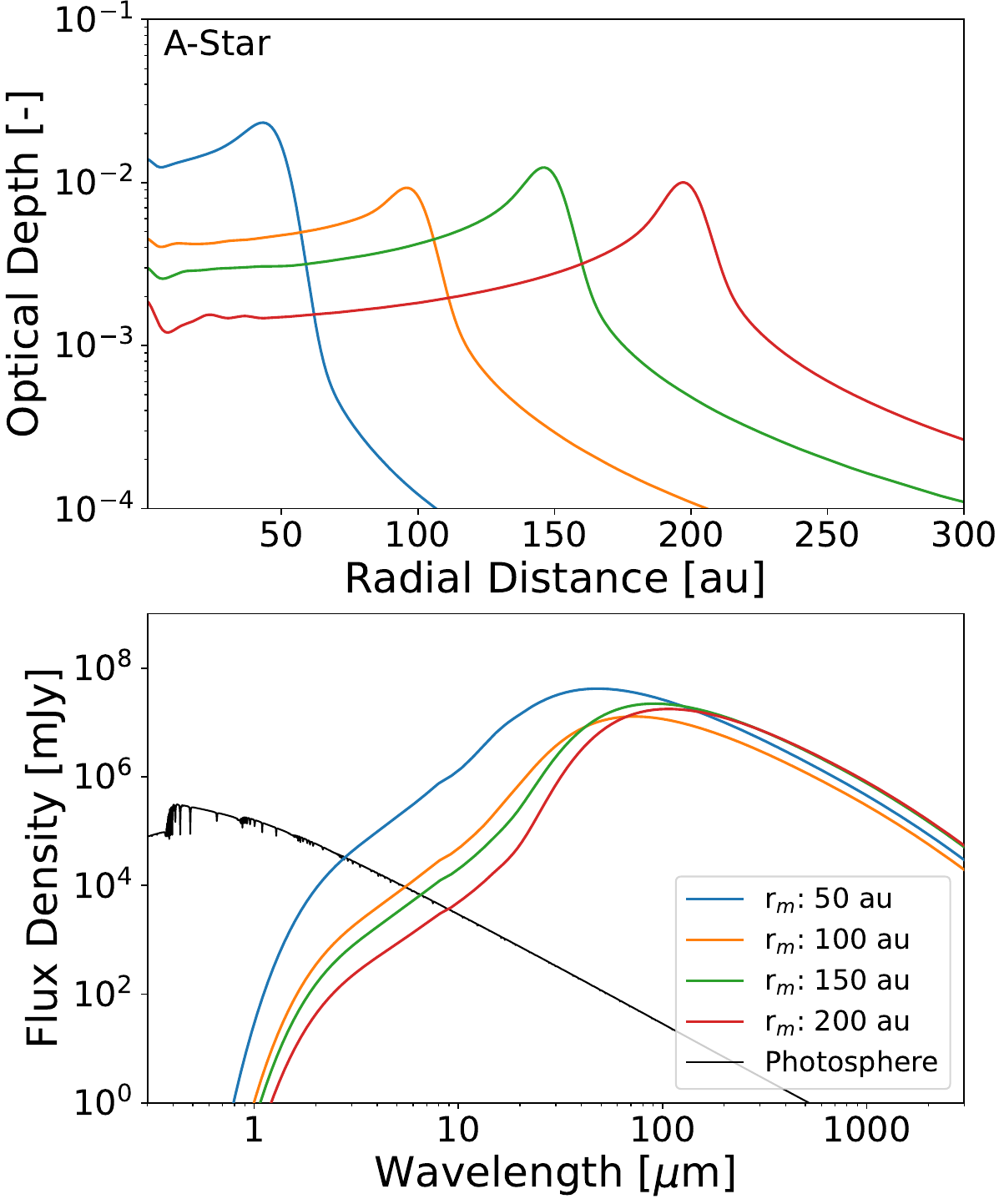}
    \includegraphics[width=0.33\textwidth, trim = 0.0cm 2.0cm 0.0cm 0.0cm]{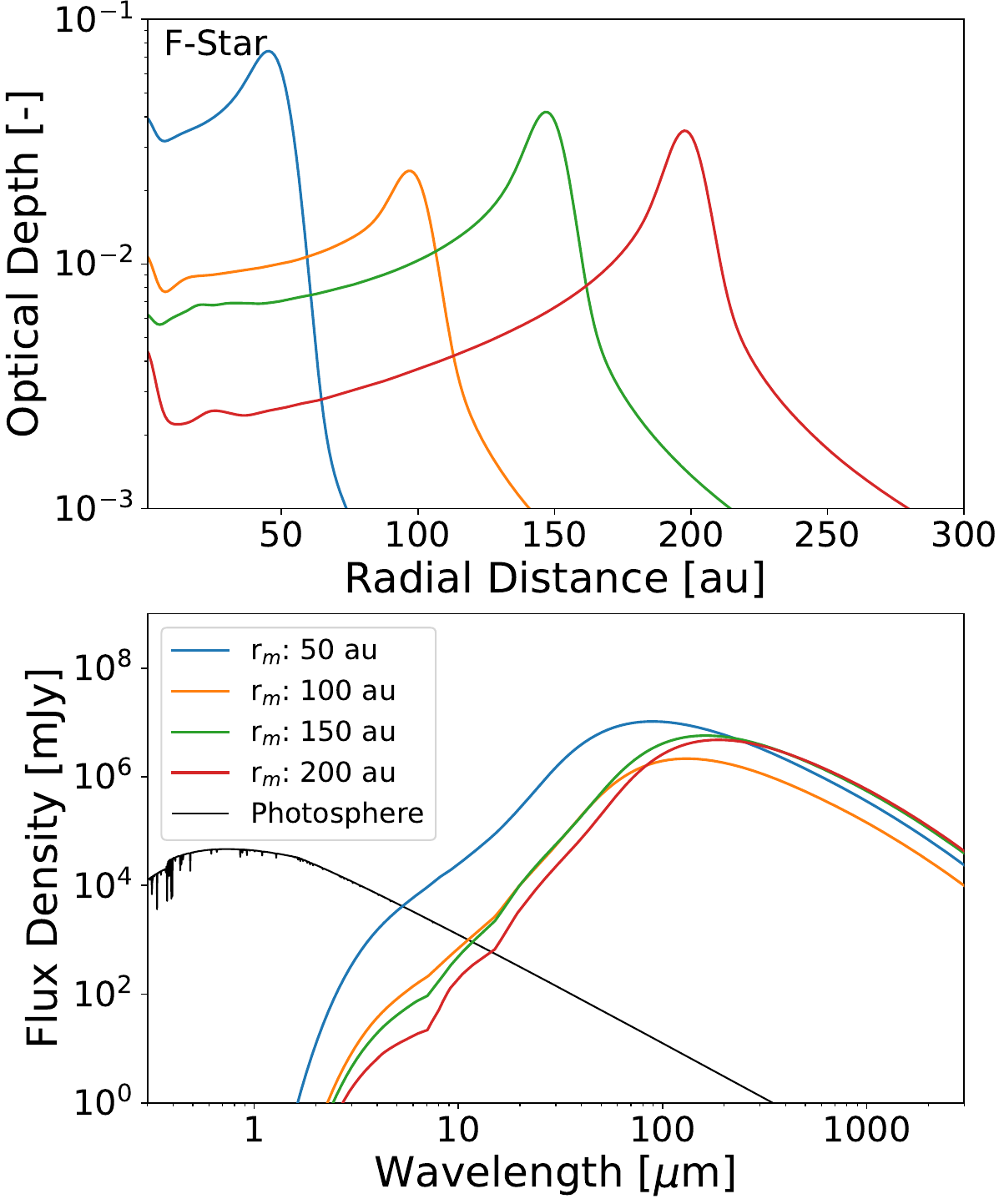}   
    \includegraphics[width=0.33\textwidth, trim = 0.0cm 2.0cm 0.0cm 0.0cm]{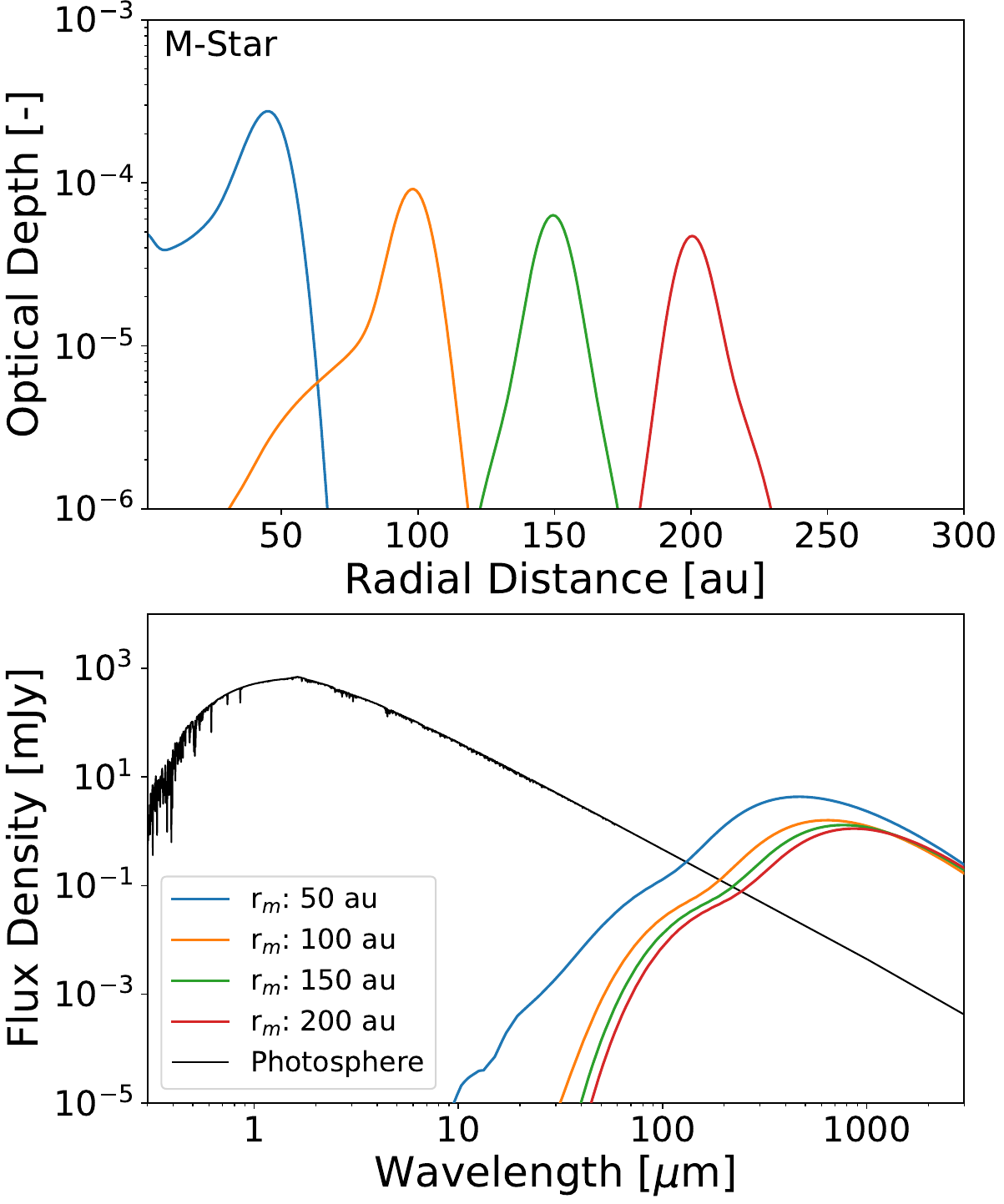}   
   \caption{Dependence of thermal emission on parent belt location. Top panels show the geometric optical depth as a function of radial distance for each belt location scenario; bottom panels display the resulting SEDs. As the belt moves outward, the SED peak systematically shifts towards longer wavelengths while the flux level varies non-monotonically. The consistency of the relative shift in peak wavelength across all stellar types permits independent determination of belt location from moderate-resolution infrared imaging in systems with well-characterized stellar properties.}
    \label{fig:r_m}
\end{figure*}

Figure~\ref{fig:r_m} illustrates the effect of varying the parent belt location $r_m$ while maintaining the belt width fixed at $\Delta r / r_m = 0.1$. As expected from radiative equilibrium, moving the belt to larger stellocentric distances systematically cools the thermal emission, as grains experience lower equilibrium temperatures. The relationship between belt location and SED peak wavelength is approximately represented by a power-law, with the peak shifting by a factor of $\sim 1.5$ per factor of 2 increase in $r_m$ for the A- and F-type stars (approximately $r_m^{0.5\text{--}0.6}$) and $\sim 1.35$ for the M-type star, from $\sim 50$ to $\sim 115~\mu$m for the A-type star, $\sim 90$ to $\sim 200~\mu$m for the F-type star and $\sim 450$ to $\sim 850~\mu$m for the M-type star. This behaviour is consistent in relative terms across stellar types, indicating that far-infrared to submillimetre wavelengths provide powerful independent constraints on debris disc location. Note that this is a distinct relationship from the empirical belt radius--stellar luminosity correlation found across resolved disc samples \citep[$R \propto L_\star^{0.19}$;][]{2018Matra,2025Matra}; here, $r_m$ is a free model parameter varied at fixed stellar luminosity, whereas their relation instead captures how belt radius itself varies with luminosity across different systems. In contrast, the absolute flux level does not decrease monotonically with $r_m$ for the A- and F-type stars, although it does for the M-type star, and depends on both the belt location and the stellar luminosity, resulting in A-stars producing systematically brighter discs at equivalent $r_m$.

\subsubsection{Belt width}

\begin{figure*}
   \centering
   \includegraphics[width=0.33\textwidth, trim = 0.0cm 2.0cm 0.0cm 0.0cm]{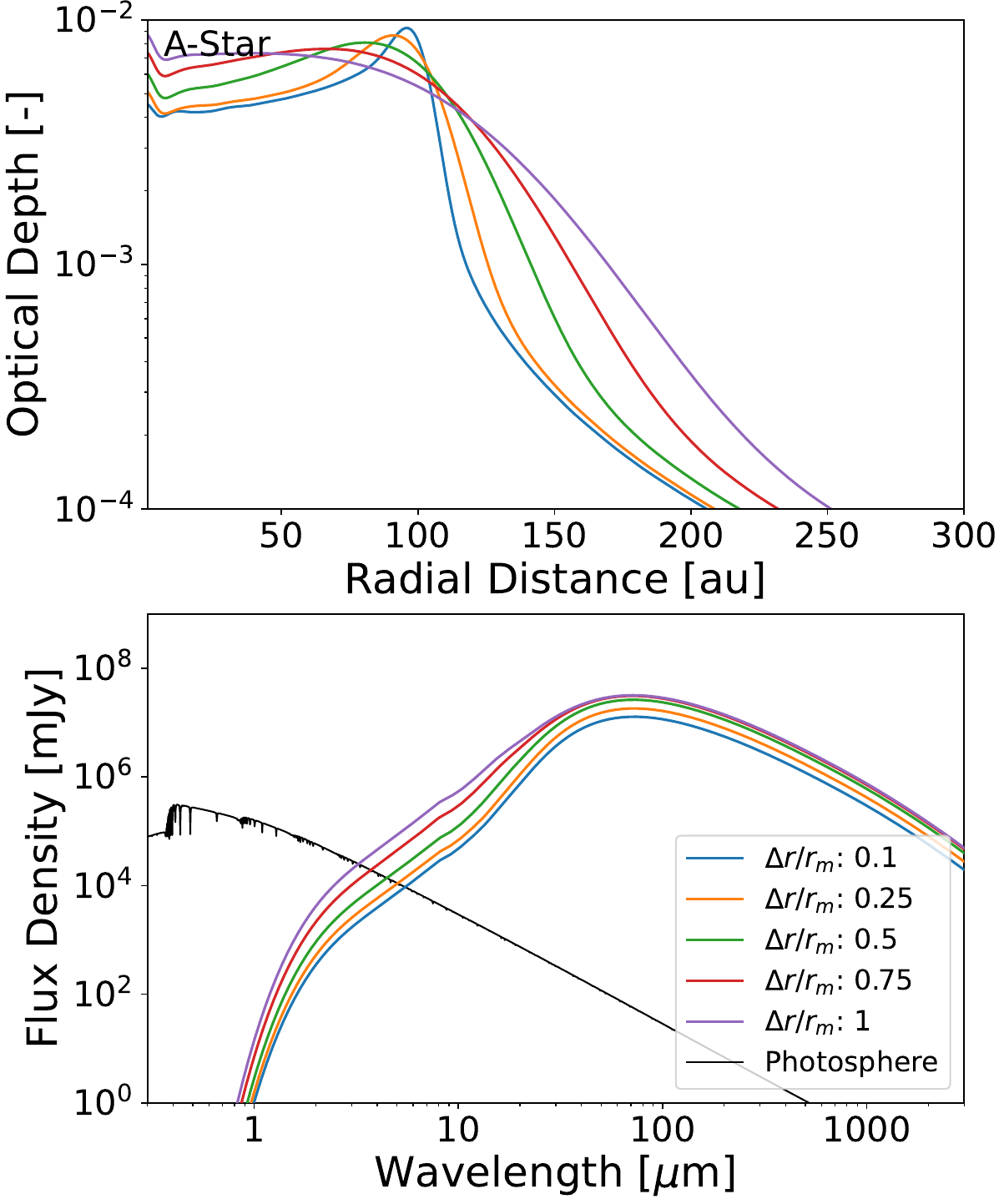}
    \includegraphics[width=0.33\textwidth, trim = 0.0cm 2.0cm 0.0cm 0.0cm]{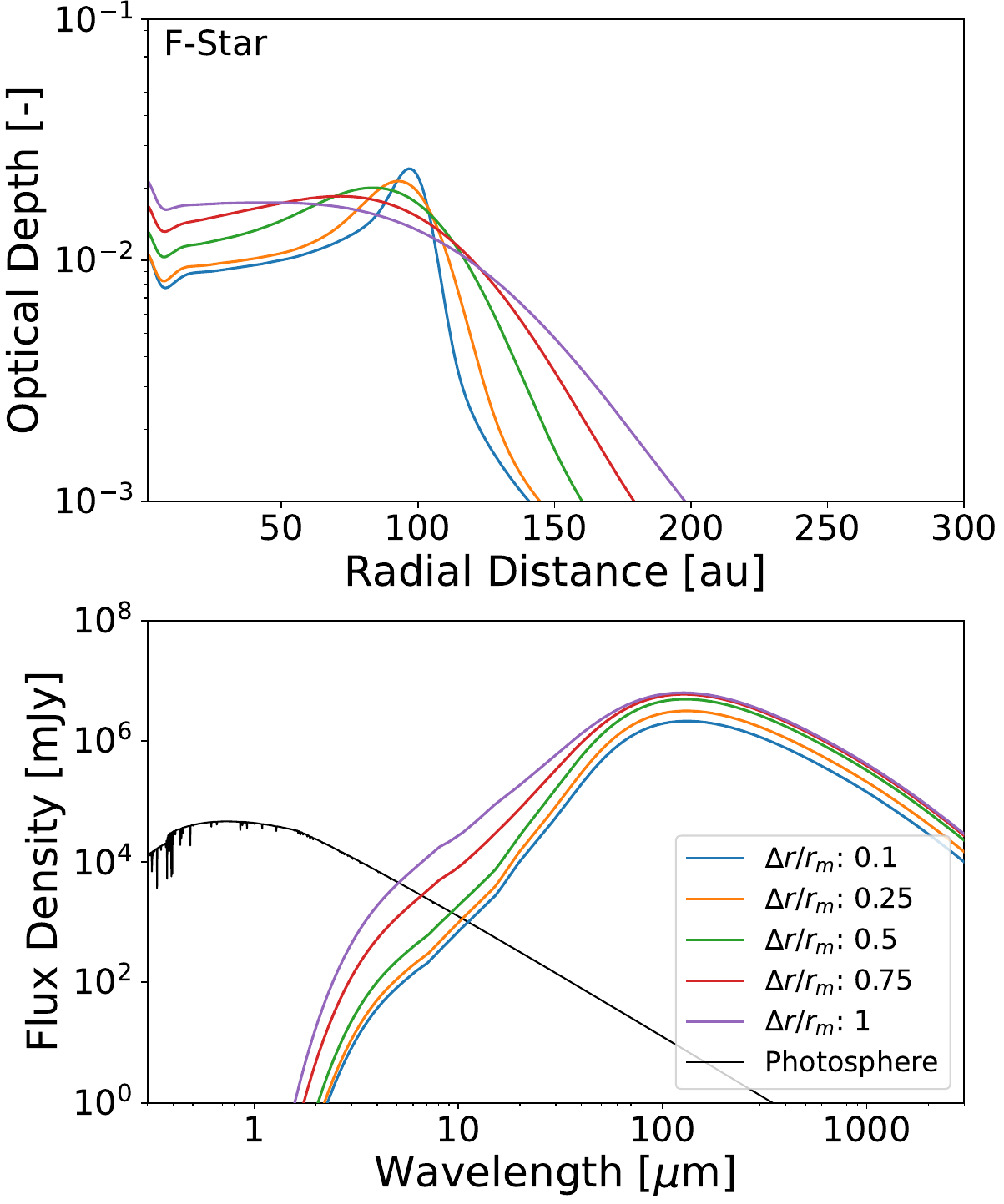}   
    \includegraphics[width=0.33\textwidth, trim = 0.0cm 2.0cm 0.0cm 0.0cm]{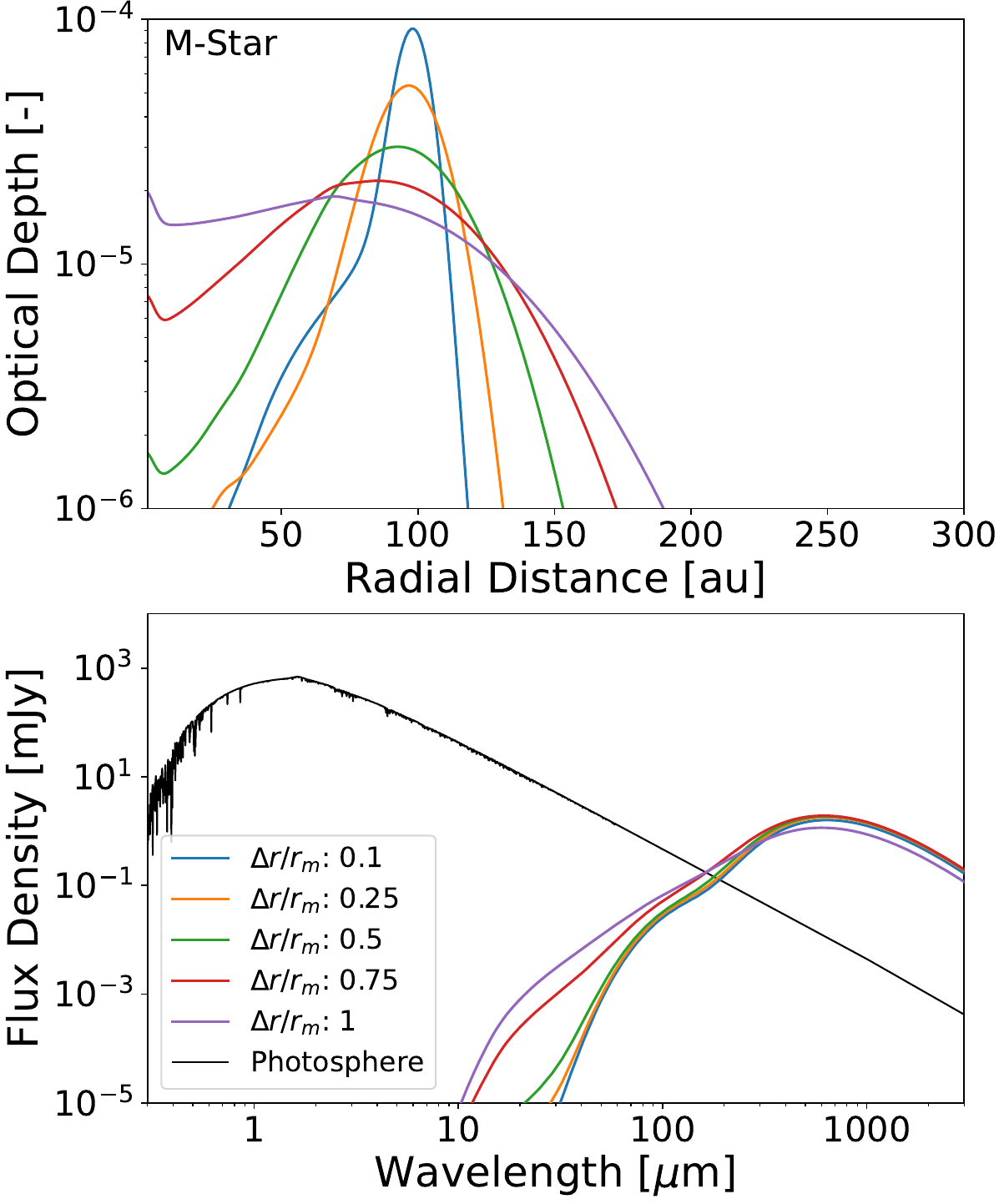}   
   \caption{Effect of symmetric belt broadening on thermal emission. Top panels present the geometric optical depth profiles; bottom panels show the resulting SEDs. Symmetric broadening of the belt raises the far-infrared flux by a factor of $\sim 2.5$--3 for the A- and F-type stars without shifting the SED peak, with larger enhancements at shorter wavelengths from the inner-edge dust component. Unlike belt location, symmetric belt widening does not shift the SED peak.} \label{fig:r_w}
\end{figure*}

In contrast to belt location, variations in belt width leave the SED peak wavelength unchanged but raise its amplitude for the A- and F-type stars. Figure~\ref{fig:r_w} shows that widening the belt from $\Delta r / r_m = 0.1$ to $\Delta r / r_m = 1$ produces increases in flux of a factor of $\sim 2.5$--3 at wavelengths $\lambda > 100~\mu$m for the A- and F-type stars and changes of less than $\sim 30$ per cent for the M-type star, indicating that the cold dust population changes in amplitude but not in the wavelength of its thermal peak. At shorter wavelengths ($\lambda \sim 3--10~\mu$m), a larger flux enhancement emerges for wider belts a factor of $\sim 10$ for the A-type star and $\sim 30$ at $10~\mu$m for the F-type star, and a factor of $\sim 3$ at $50~\mu$m rising to $\sim 10$ at $20~\mu$m for the M-type star, reflecting the larger population of grains residing at smaller radii within the broadened belt and thereby reaching higher equilibrium temperatures. This wavelength-dependent behaviour demonstrates that broad-wavelength spectral information is required to distinguish belt-width variations from other structural modifications, and that submillimetre observations alone cannot separate symmetric belt broadening from a change in dust mass, and for the M-type star barely respond to it.

\subsubsection{Asymmetric profile}

Systems exhibiting radially asymmetric dust distributions, such as those caused by recent planetesimal disruption, eccentric planetary perturbations, or dynamical interactions, may be identified through characteristic observations \citep[e.g.,][]{2018AHughes}. To explore this regime, we adopt a double-Gaussian radial profile in which the inner component remains at a fixed fractional width $\Delta r_{\rm inner} / r_m = 0.01$, while the outer component is progressively broadened to $\Delta r_{\rm outer} / r_m \in \{0.01, 0.5, 1, 10\}$.

\begin{figure*} 
   \centering
   \includegraphics[width=0.33\textwidth, trim = 0.0cm 2.0cm 0.0cm 0.0cm]{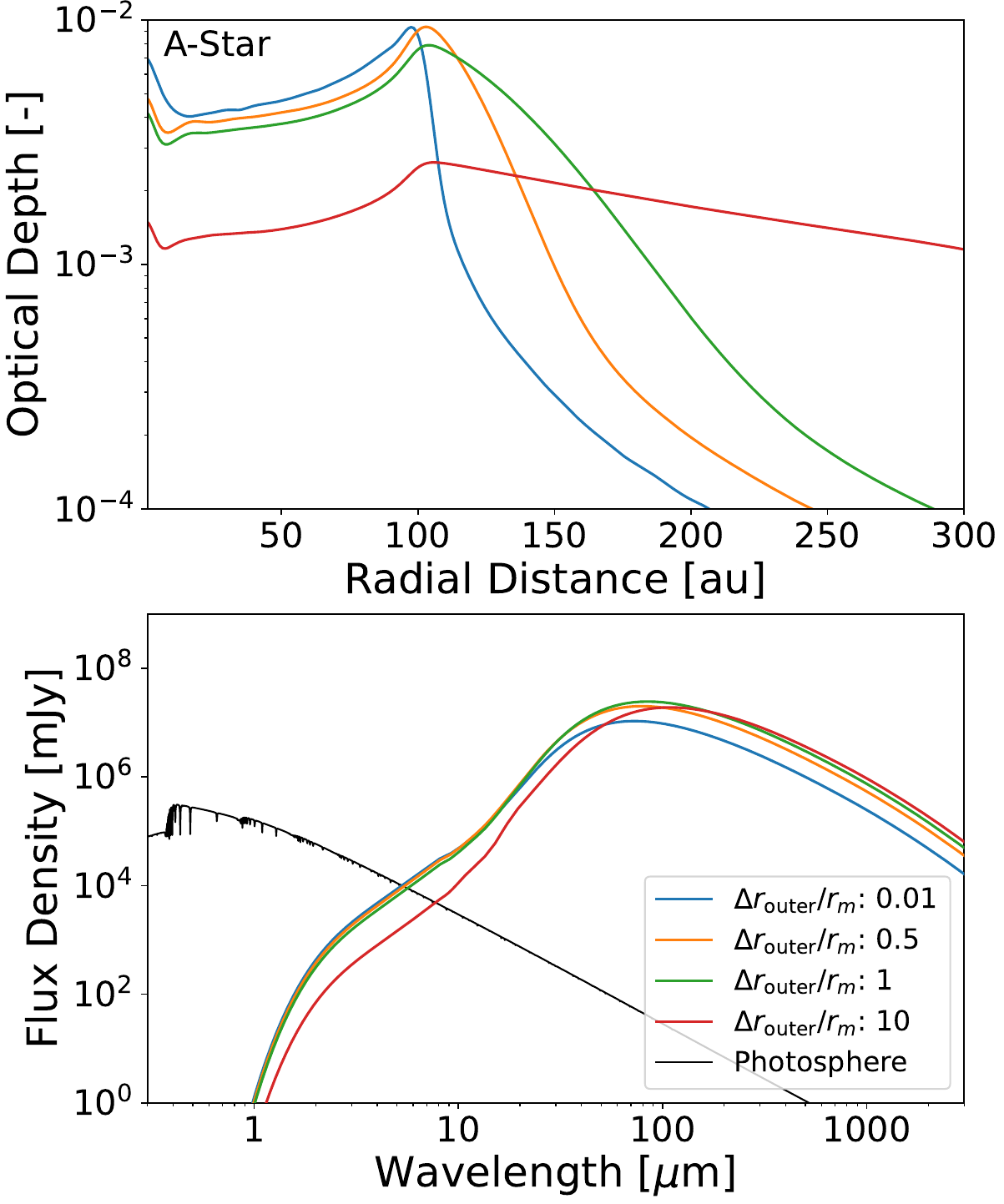}
    \includegraphics[width=0.33\textwidth, trim = 0.0cm 2.0cm 0.0cm 0.0cm]{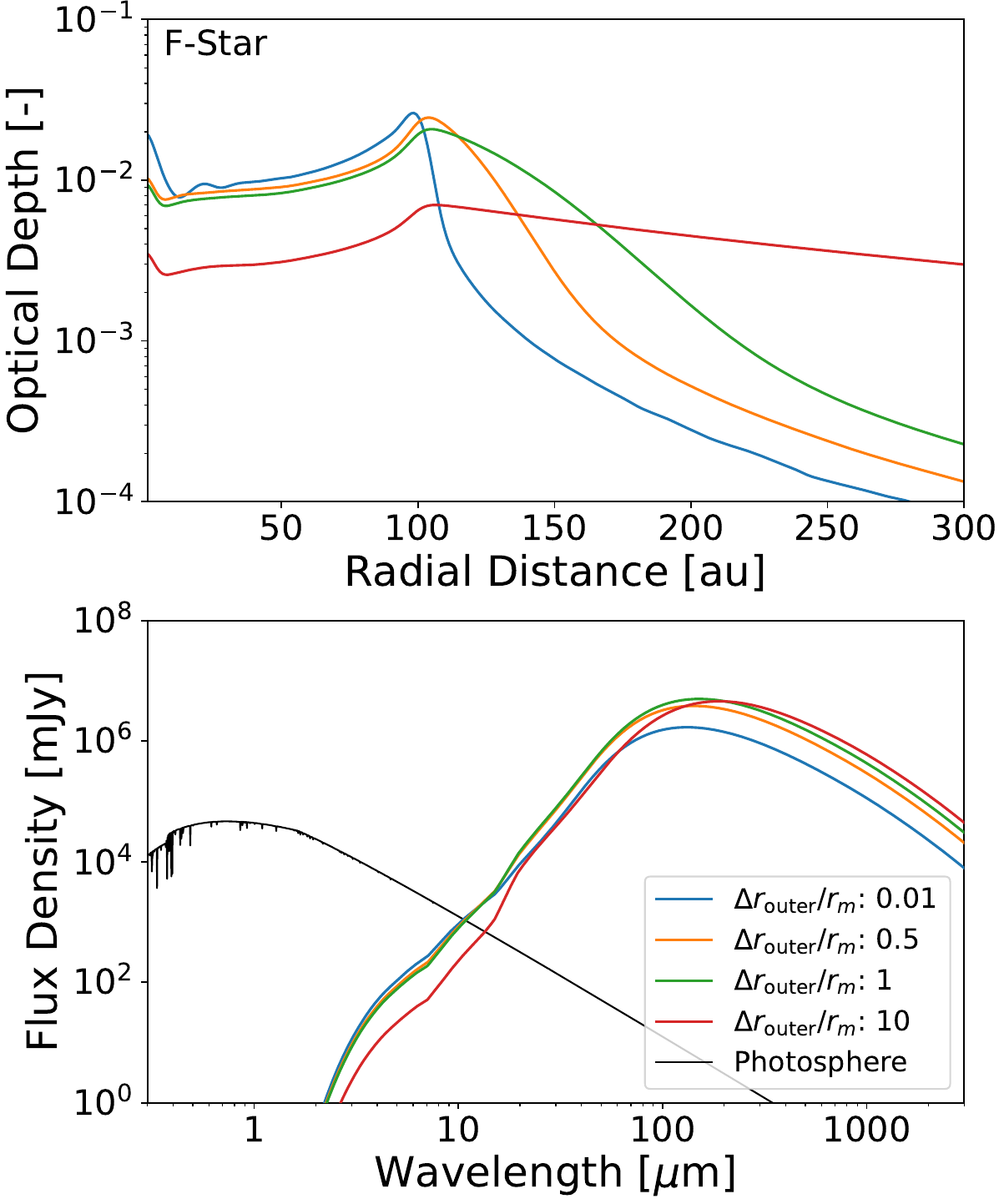}   
    \includegraphics[width=0.33\textwidth, trim = 0.0cm 2.0cm 0.0cm 0.0cm]{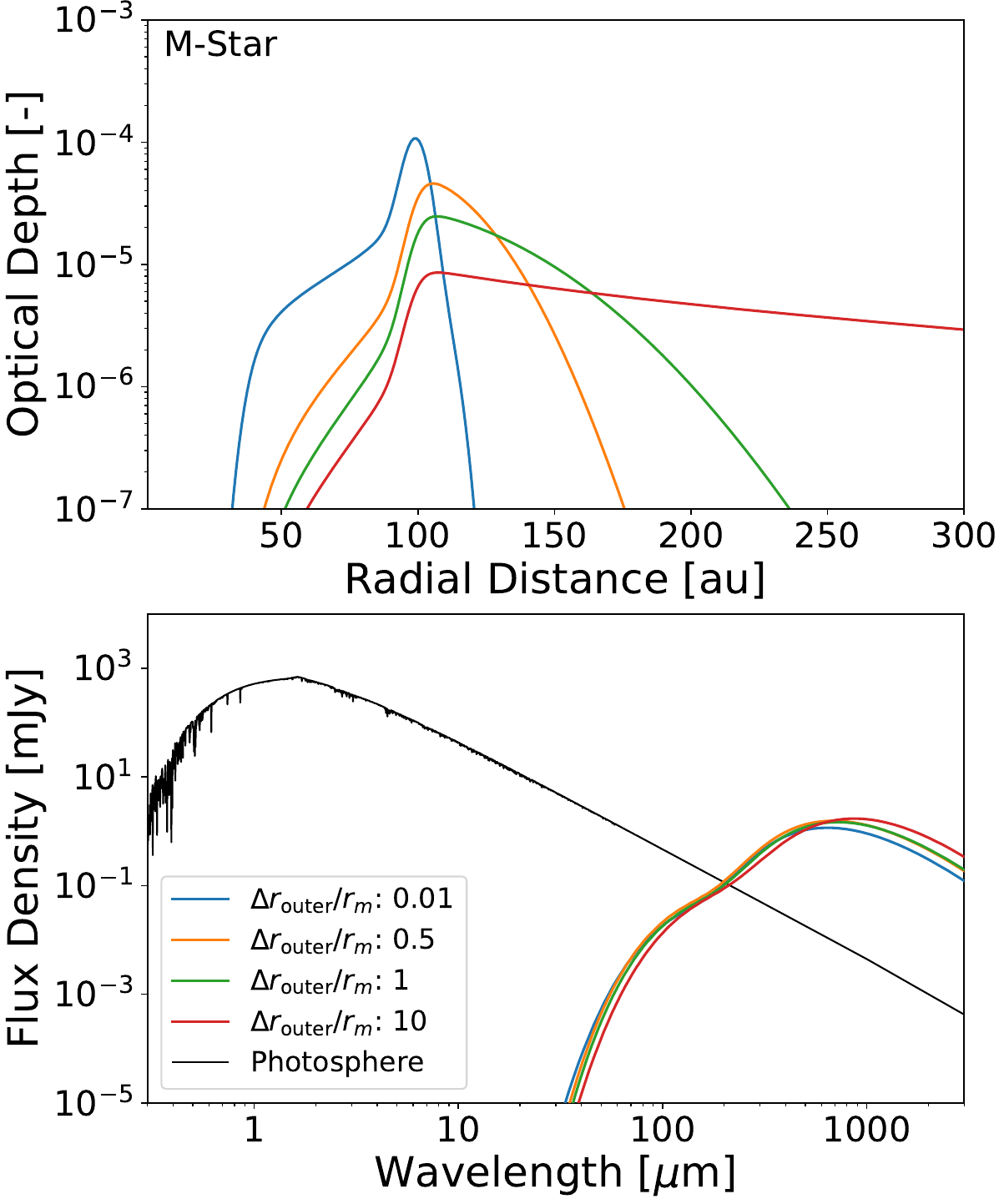}   
    \caption{Impact of asymmetric radial profile on debris disc observables. Top panels show the double-Gaussian radial profiles with fixed inner component and progressively extended outer component; bottom panels display the resulting SEDs. Extending the outer component shifts the SED peak to longer wavelengths and suppresses the mid-infrared flux while enhancing the sub-millimetre emission, demonstrating that belt asymmetry produces more pronounced spectral signatures than symmetric broadening. Discs with anomalously long wavelength peaks may therefore be indicators of radially extended outer components possibly produced by planetary shepherding or recent collisional events distributing material over a wide radial range.}
   \label{fig:r_ag}
\end{figure*}

The results shown in Figure~\ref{fig:r_ag} reveal that asymmetry shifts the SED peak, which symmetric broadening does not. As the outer belt component extends to larger radii, an increasing fraction of the dust population resides at cooler temperatures, progressively shifting the SED peak and reducing the mid-infrared flux. A ten-fold extension of the outer belt relative to the inner edge shifts the SED peak by $\sim 30~\mu$m for the A-type star, $\sim 40$--$50~\mu$m for the F-type star and $\sim 200$--$250~\mu$m for the M-type star and reduces mid-infrared flux by a factor of $\sim 3$--10 at $3$--$10~\mu$m for the A-type star and by $\sim 30$--50 per cent at $30$--$100~\mu$m for the M-type star, while long-wavelength flux increases, by a factor of $\sim 3.5$ at 3~mm for the A-type star, $\sim 5$ for the F-type star and $\sim 3$ for the M-type star. This asymmetric extension naturally explains debris discs with anomalously broad radial extent, such as systems displaying evidence for multiple belts or halo structures.

This behaviour has direct observational implications. Debris discs with an SED slope shifted toward longer far-infrared wavelengths, or a broad outer halo in resolved imaging alongside a comparatively sharp inner edge \citep[e.g.,][]{2012Lohne}, are qualitatively consistent with one-sided or outward radial asymmetry rather than symmetric broadening. Coupling resolved spatial morphology with SED fitting across the far-infrared and submillimetre regime therefore offers a path to constraining the degree of belt asymmetry from photometric and imaging data alone, without recourse to dynamical modelling. Distinguishing between specific physical origins of that asymmetry, such as planetary perturbation \citep[e.g.,][]{2009Mustil} versus recent collisional events \citep[e.g.,][]{2014Meng,2026Roumeliotis}, would require additional information beyond SED shape and resolved morphology, such as imaging at multiple epochs or dynamical modelling. Nonetheless, the sensitivity of the SED to asymmetric versus symmetric extension demonstrated here provides a useful first diagnostic for identifying candidate systems that warrant such follow-up.

\subsection{Grain composition effects}

\begin{figure*} 
   \centering
   \includegraphics[width=0.33\textwidth, trim = 0.0cm 2.0cm 0.0cm 0.0cm]{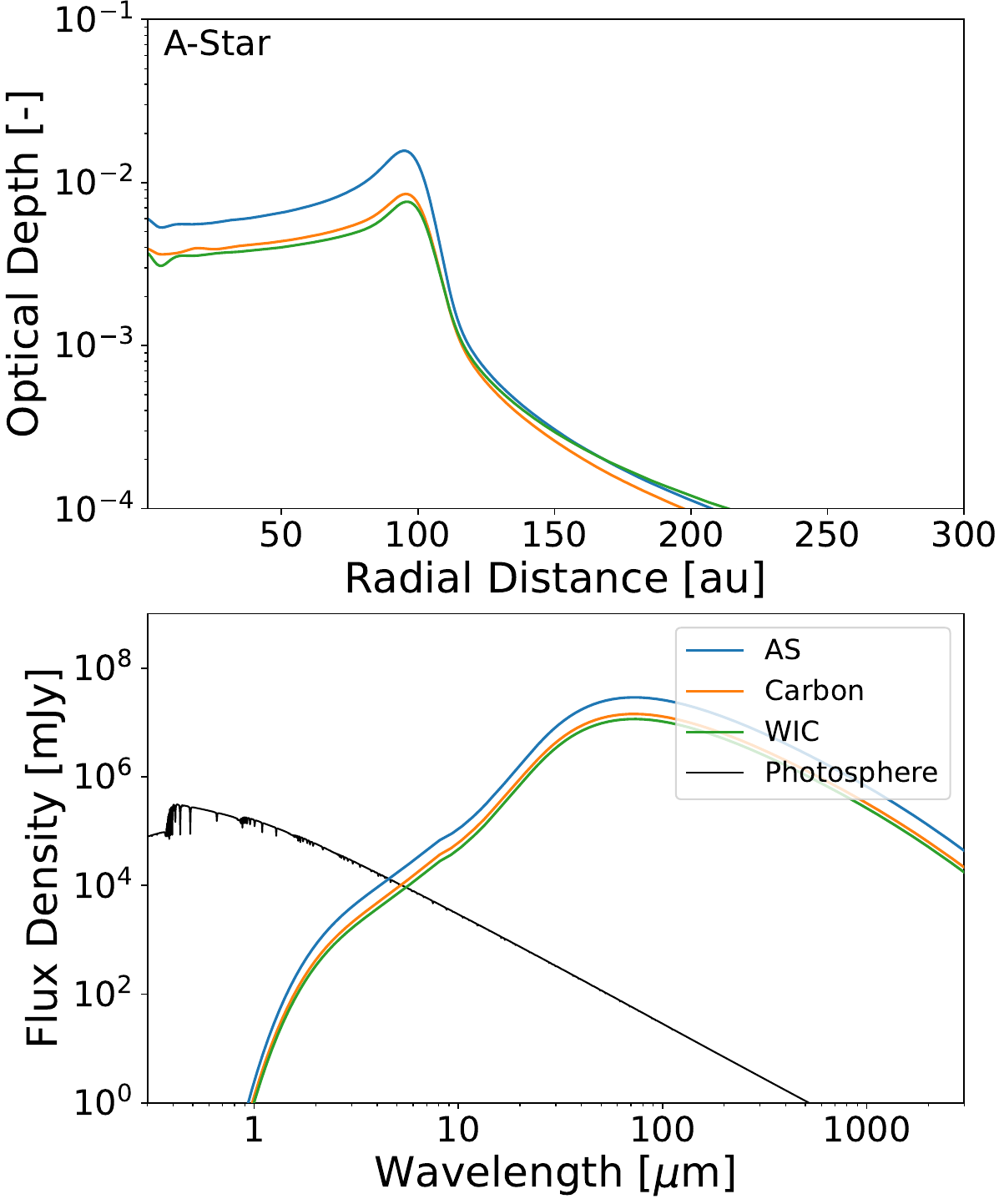}
    \includegraphics[width=0.33\textwidth, trim = 0.0cm 2.0cm 0.0cm 0.0cm]{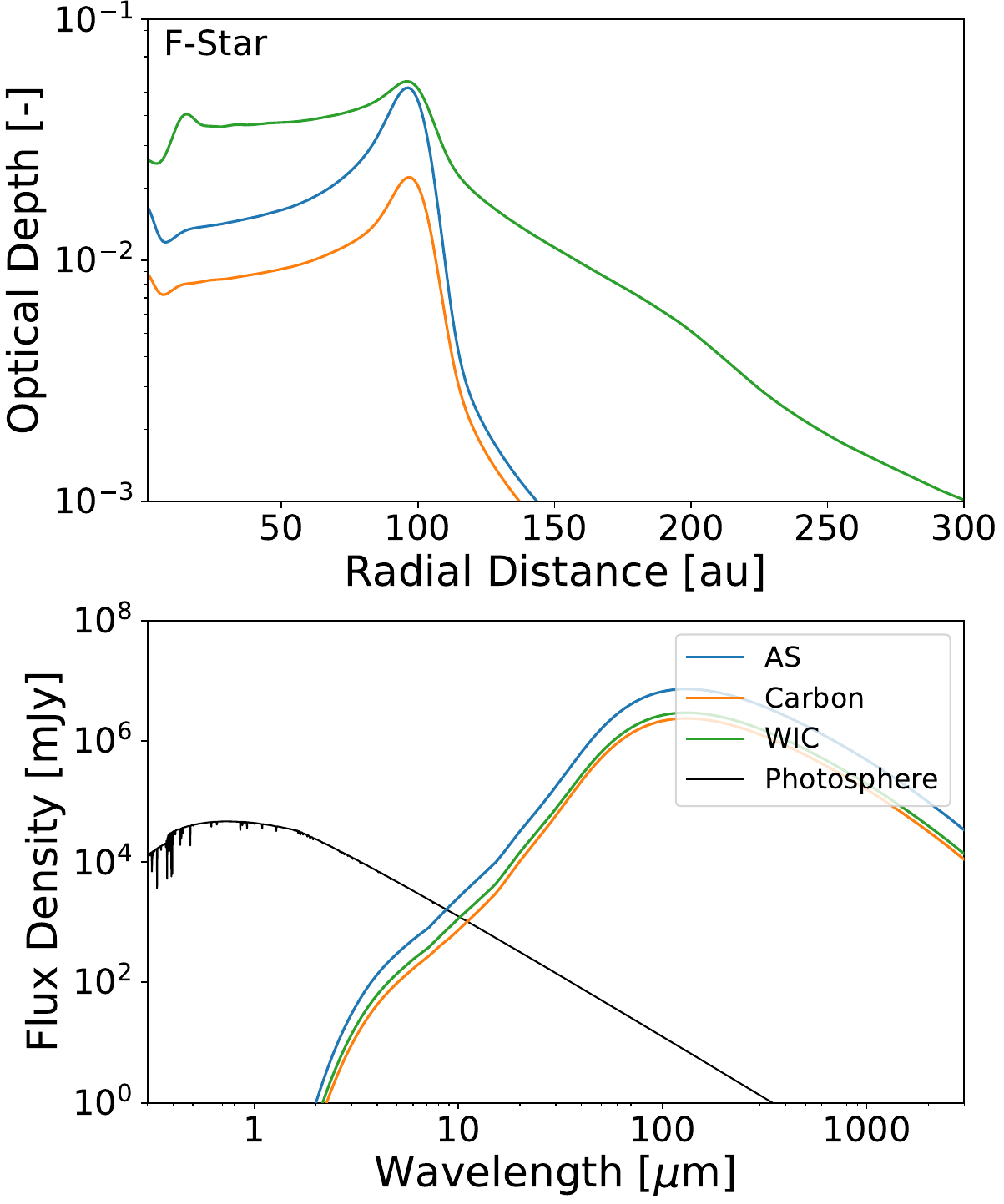}   
    \includegraphics[width=0.33\textwidth, trim = 0.0cm 2.0cm 0.0cm 0.0cm]{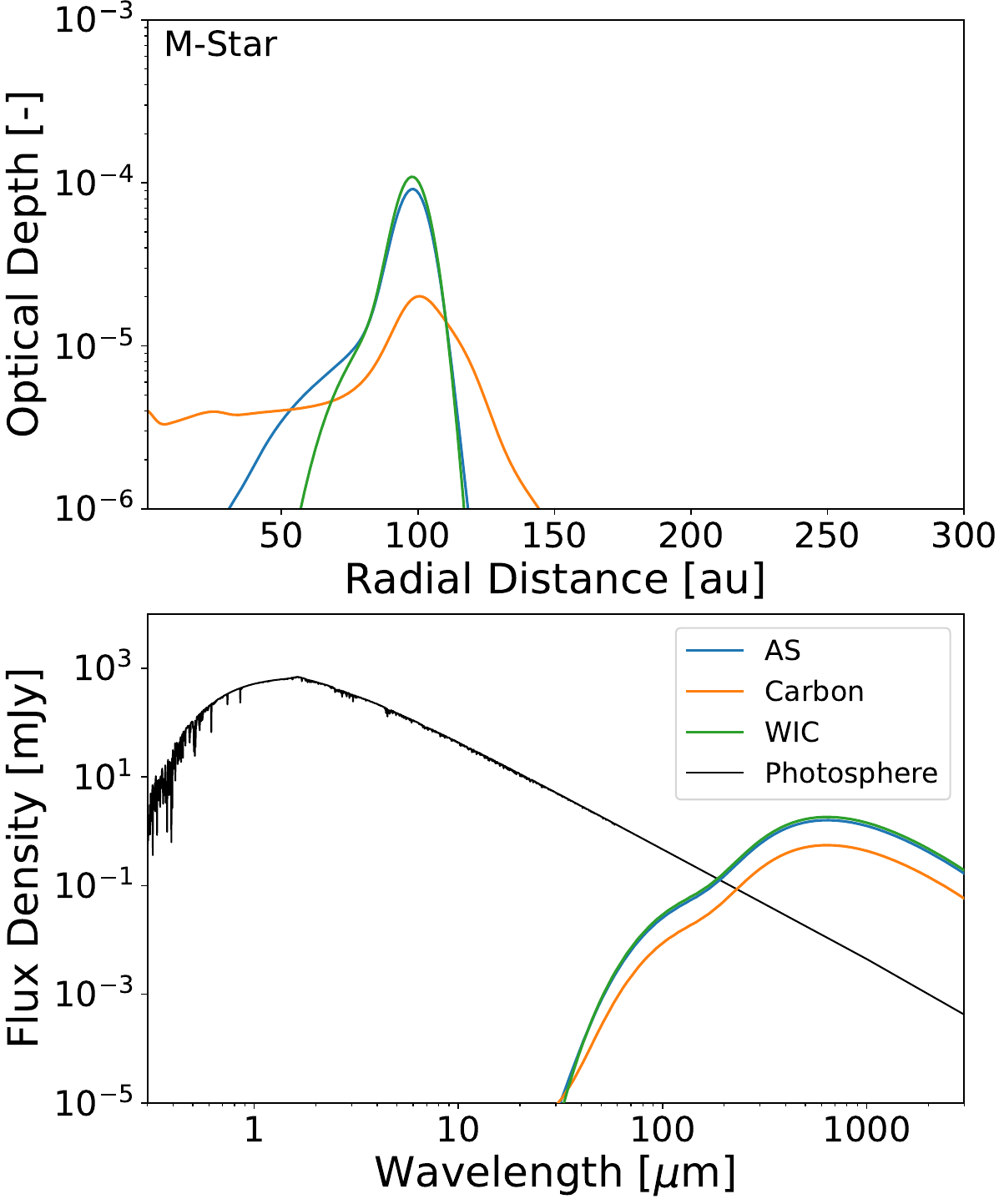}   
   \caption{Impact of grain composition on thermal emission and radial structure. Top panels show the radial dust distribution for each composition scenario (accounting for altered $\beta$-ratios); bottom panels display the resulting SEDs. Astronomical silicate (AS, blue lines) serves as the baseline; orange lines represent 50:50 AS:amorphous carbon mixtures, while green lines show AS:crystalline water ice mixtures. Composition variations produce the most dramatic effects for the F-type host, where the AS:water-ice mixture exhibits a double $\beta=0.5$ crossing that permits a population of small, bound grains to survive blowout, substantially enhancing the retained disc mass and optical depth relative to the other compositions. For the A-type host, all compositions yield blown-out grains and effects on thermal emission remain comparatively modest, suggesting that high-luminosity systems are primarily sensitive to size distribution and belt geometry rather than mineral composition. For the M-type host, radiation pressure is negligible regardless of composition, so no grains are blown out and compositional differences enter only through $Q_\mathrm{abs}$-driven changes to grain equilibrium temperature, with negligible impact on the retained disc mass. Spectral features in water-ice mixtures (particularly around 45~$\mu$m) introduce characteristic SED modulations that could aid composition identification in systems with high-resolution spectroscopy.}
   \label{fig:r_comp}
\end{figure*}

Debris disc grain compositions reflect the mineralogy of their parent planetesimals and evolve through collisional processing and sublimation. While pure astronomical silicate remains the canonical assumption, icy and carbonaceous components are plausible in discs at large stellocentric distances. To explore compositional sensitivity, \textsc{Stardust} evaluates three scenarios for our fiducial belt configuration: pure astronomical silicate \citep[AS; $\rho = 3.3~\mathrm{g\,cm^{-3}}$,][]{2003Draine}; a 50:50 volume mixture of astronomical silicate and amorphous carbon \citep[AS+C; $\rho = 2.55~\mathrm{g\,cm^{-3}}$,][]{1993Preibisch}; and a 50:50 mixture of astronomical silicate and crystalline water ice \citep[AS+WIC; $\rho = 2.65~\mathrm{g\,cm^{-3}}$,][]{2008WarrenBrandt}. Optical constants of mixed compositions are computed using the average dielectric function \citep{1904MaxwellGarnett,1998BohrenHuffman}, and mixed densities are obtained by linear volume averaging. Crucially, each composition independently determines $Q_\mathrm{pr}(\lambda)$ and hence the $\beta$ ratio and blowout grain size.  The composition, therefore, influences both the thermal emission via $Q_\mathrm{abs}$ and the dynamical grain population retained in the disc.  See Figure \ref{fig:r_comp} for corresponding optical depth and SED plots 

The sensitivity to composition is strongly impacted by stellar type. For the A-type host ($L_\star/M_\star \approx 15$), all compositions produce blowout grains.  Where the carbonaceous mixture determined the largest blowout grain size ($s_\mathrm{blow} = 6.95$\,\micron) compared to pure silicate ($5.42$\,\micron) and the water-ice mixture ($6.44\,\micron$). The resulting SEDs and optical depth profiles differ modestly, as the retained disc mass varies by only $\sim$30 per cent across compositions.

The most dramatic compositional effect occurs for the F-type host. Pure silicate and the carbonaceous mixture each yield a single $\beta = 0.5$ crossing ($s_\mathrm{blow} = 1.27$ and $1.76$\,\micron, respectively), consistent with normal blowout behaviour. The water-ice mixture, however, exhibits a \emph{double} $\beta = 0.5$ crossing at $s \approx 0.02$ and $1.38$\,\micron. This creates a window of unbound grains with bound populations on either side. The resulting difference in retained mass is not a direct mass-budget effect, since grains below $s_\mathrm{blow}$ carry only a few per cent of the injected mass for $q_\mathrm{inj} = 3.5$. Instead, the small bound grains that survive in the water-ice case alter the optical depth near the belt and hence the collisional grooming of the larger, mass-carrying population, which drives the compositional differences in retained disc mass and SED shape seen in Figure \ref{fig:r_comp}. This result highlights that water-ice-rich debris around F-type stars can masquerade observationally as a much more massive disc \citep[e.g.,][]{2008Wyatt}.
%This creates a window of unbound grains and bound populations on either side. As a consequence, the water-ice disc retains $\sim$12.6 per cent of the injected grain mass, compared to $\lesssim$ 0.1 per cent for silicate and carbon, producing substantially enhanced geometric optical depth and a distinctly different SED shape. 

For the M-type host, radiation pressure is weak for all compositions and no grains are blown out regardless of mineralogy, but composition still changes the disc. The silicate and water-ice mixtures give nearly identical SEDs and optical depth profiles, whereas the carbonaceous mixture has a belt optical depth lower by a factor of $\sim$4 and an SED lower by a factor of $\sim$3 at the peak, together with a more extended radial profile both interior to the belt and beyond it, suggesting a stronger influence of radiation pressure and drag on the carbonaceous grains. Composition therefore enters through both $Q_\mathrm{abs}$-driven changes to grain equilibrium temperatures and changes to the dynamical grain population. The blowout grain sizes for each stellar type and composition are presented in Table \ref{Tab:StarTypes}.

\subsection{Benchmark - Fomalhaut}

To validate \textsc{Stardust} as a reliable debris disc modelling framework, we benchmark it against Fomalhaut (HD~216956), the nearest and extensively studied debris disc system in the southern sky \citep[e.g.,][]{2012acke, 2017Mac,2023Gaspar,2025Sommer}.  Fomalhaut is an ideal test case because it hosts a bright, geometrically narrow ring with well-characterised multi-wavelength photometry and a spatially resolved mid-infrared surface-brightness profile from\textit{JWST}/MIRI \citep{2023Gaspar}. The stellar properties adopted for the Fomalhaut benchmark are summarised in Table~\ref{tab:fomalhaut_params}. 

\begin{table}
  \centering
  \caption{Stellar and disc parameters adopted for the Fomalhaut benchmark.}
  \label{tab:fomalhaut_params}
  \begin{tabular}{lll}
    \hline\hline
    Parameter & Value & Reference \\
    \hline
    Distance, $d$ (pc) & 7.7 & \citep{2021Lindegren} \\
    Luminosity, $L_\star$ ($L_\odot$) & 16.6 & \citep{2012Mamajek} \\
    Effective temperature, $T_\star$ (K) & 8590 & \citep{2012Mamajek} \\
    Stellar mass, $M_\star$ ($M_\odot$) & 1.92 & \citep{2012Mamajek} \\
    Stellar radius, $R_\star$ ($R_\odot$) & 1.89 & \citep{2025Matra} \\
    System age (Myr) & 440 & \citep{2012Mamajek} \\
    Belt inner edge, $r_\mathrm{in}$ (au) & 119.9 & \citep{2017Mac} \\
    Belt outer edge, $r_\mathrm{out}$ (au) & 152.6 & \citep{2017Mac} \\
    Belt mean radius, $r_m$ (au) & 136.25 & \citep{2017Mac} \\
    Belt FWHM, $\Delta r$ (au) & 35 & This work \\
    \hline
  \end{tabular}
\end{table}

The SED of the system is constructed from archival broadband photometric measurements spanning optical to millimetre wavelengths, see Table \ref{tab:photometry}. We modelled Fomalhaut's stellar photosphere using a BT-NextGen model \citep[AGSS2009,][the same method used for archetypal star systems used in Section \ref{s:results}]{2012Allard}. The total SED, stellar photosphere + disc thermal emission, is fitted against the observed photometric data points using \textsc{Stardust}, yielding the size-dependent radial grain distribution and grain properties that best reproduce the observed emission.

\begin{table}
	\centering
    \caption{Photometry of Fomalhaut used in the radiative transfer modelling. The compiled photometric values were taken from Grant Kennedy's \texttt{sdb} library (\url{http://www.drgmk.com/sdb/}).}
	\label{tab:photometry}
	\begin{tabular}{cccc}
        \hline\hline
        Wavelength & Flux Density & Telescope / & Reference \\
         ($\mu$m)  &    (mJy)     & Instrument / Filter &            \\
        \hline
        0.55   & 1275619~$\pm$~23406  & Johnson $V$ & 1 \\
        1.24   & 595156~$\pm$~127884  & 2MASS $J$ & 2 \\
        1.65   & 443267~$\pm$~104186  & 2MASS $H$ & 2 \\
        2.16   & 277281~$\pm$~72799   & 2MASS $K_{\rm s}$ & 2 \\
        8.9    & 23010~$\pm$~347      & \textit{Akari} IRC9 & 3 \\
        11     & 17763~$\pm$~2184     & \textit{WISE} W3 & 4 \\
        12     & 10760~$\pm$~923      & \textit{IRAS} 12 & 6 \\
        19.2   & 5231~$\pm$~114       & \textit{Spitzer} IRS & 5 \\   
        22     & 3904~$\pm$~212       & \textit{WISE} W4 & 4 \\
        23     & 4521~$\pm$~385       & \textit{IRAS} 25 & 6 \\
        59.4   & 9020~$\pm$~1082      & \textit{IRAS} 60 & 6 \\
        71.2   & 11170~$\pm$~631      & \textit{Herschel} PACS & 7 \\
        71.4   & 9057~$\pm$~821       & \textit{Spitzer} MIPS & 5 \\
        100.3  & 11200~$\pm$~1456     & \textit{IRAS} 100 & 6 \\
        163.6  & 6249~$\pm$~407       & \textit{Herschel} PACS & 7 \\
        349.9  & 950~$\pm$~66         & \textit{Herschel} SPIRE & 7 \\
        447.4  & 475~$\pm$~21         & \textit{JCMT}-SCUBA & 8 \\
        447.4  & 595~$\pm$~35         & \textit{JCMT}-SCUBA-2 & 9 \\
        845.2  & 97.0~$\pm$~5.0       & \textit{JCMT}-SCUBA & 8 \\
        845.2  & 81.0~$\pm$~7.2       & \textit{JCMT}-SCUBA & 10 \\
        845.2  & 91.2~$\pm$~2.5       & \textit{JCMT}-SCUBA-2 & 9 \\
        1292.6 & 21.0~$\pm$~2.5       & ALMA Band 6 & 11 \\
        1332.4 & 24.9~$\pm$~2.5       & ALMA Band 6 & 12 \\
        \hline
    \end{tabular}
    \raggedright
    {\footnotesize References: 1. \cite{2000Hog} 2. \cite{2003Cutri} 3. \cite{2010Ishihara} 4. \cite{2010Wright} 5. \cite{2013Su} 6. \cite{1992Moshir} \\ 7. \cite{2012acke} 8. \cite{2003Holland} 9. \cite{2017Holland} 10. \cite{1998Holland} 11. \cite{2016White} 12. \cite{2017Mac} \\}

\end{table}

To generate a comparable radial profile, \textsc{Stardust} integrates the grain emission over the adopted grain size distribution and disc spatial profile (a Gaussian ring with mean radius $r_m = 136.25$\,au) and sums over the MIRI F2550W filter bandpass.  Since our model is one-dimensional and axisymmetric, we must account for the fact that Fomalhaut's belt is moderately eccentric \citep[$e = 0.12$;][]{2017Mac}, which introduces an additional radial spread in the azimuthally averaged surface brightness profile.  The belt has an intrinsic width of $\Delta r = 13.5 \pm 1.8$\,au \citep{2017Mac}, corresponding to an intrinsic Gaussian standard deviation of $\sigma_{\rm intrinsic} \approx 5.7$\,au.  The orbital eccentricity smears the emission across a total radial extent of $\sim$32.7\,au (from pericentre at $119.9$\,au to apocentre at $152.6$\,au), which we represent as an equivalent Gaussian spread of $\sigma_{\rm ecc} \approx 13.9$\,au.  Combining both contributions in quadrature,

\begin{equation}
    \sigma_{\rm eff} = \sqrt{\sigma_{\rm intrinsic}^2 + \sigma_{\rm ecc}^2}
                     = \sqrt{5.7^2 + 13.9^2} \approx 15\,{\rm au},
    \label{eq:sigma_eff}
\end{equation}
yielding an effective FWHM$_{\rm eff} \approx 35$\,au.  This approach is consistent with that of \cite{2025Sommer}, who similarly approximate the eccentric Fomalhaut belt as a wider axisymmetric ring in their one-dimensional analytical model. 

For this benchmark we adopt a 50:50 mixture by volume of astronomical silicate \citep{2003Draine} and crystalline water ice \citep{2008WarrenBrandt}.  This composition was considered because silicate and ice-rich grains are commonly inferred for cold ($T_\mathrm{bb} \lesssim 50$\,K) debris belts at large stellocentric distances \citep[e.g.][]{2013Lebreton,2014Pawellek}, and water ice is expected to survive beyond the ice-line at $r \gtrsim 130$\,au around an A-type star.  

\textsc{Stardust} employs the affine-invariant ensemble sampler \texttt{emcee} \citep{2013Foreman-Mackey} to derive posterior probability distributions for the key disc model parameters.  The free parameters (and prior bound) explored in the Markov chain Monte Carlo (MCMC) are: the minimum grain size $s_\mathrm{min}$ ($\mu$m, $0.01$ - 20) with a fixed maximum grain size of 10 000 $\mu$m; the mass injection per timestep $m_\mathrm{inj} (M_\oplus, 10^{-5} - 10^{-2})$; the grain size distribution power-law index $q$ (2 - 6); and a logarithmic flux scaling auxiliary parameter $\ln f$ (-10 - 1).  The MCMC is initialised with 80 walkers across 10 000 steps drawn from a broad uniform distribution within physically motivated boundary conditions.

%The MCMC analysis produces a reasonable and physically consistent fit to the Fomalhaut broadband SED, confirming that \textsc{Stardust}'s forward model correctly captures the dominant emission mechanism of a cold, wide belt orbiting an A-type star. 

\begin{figure}
    \centering
    \includegraphics[width=1\linewidth]{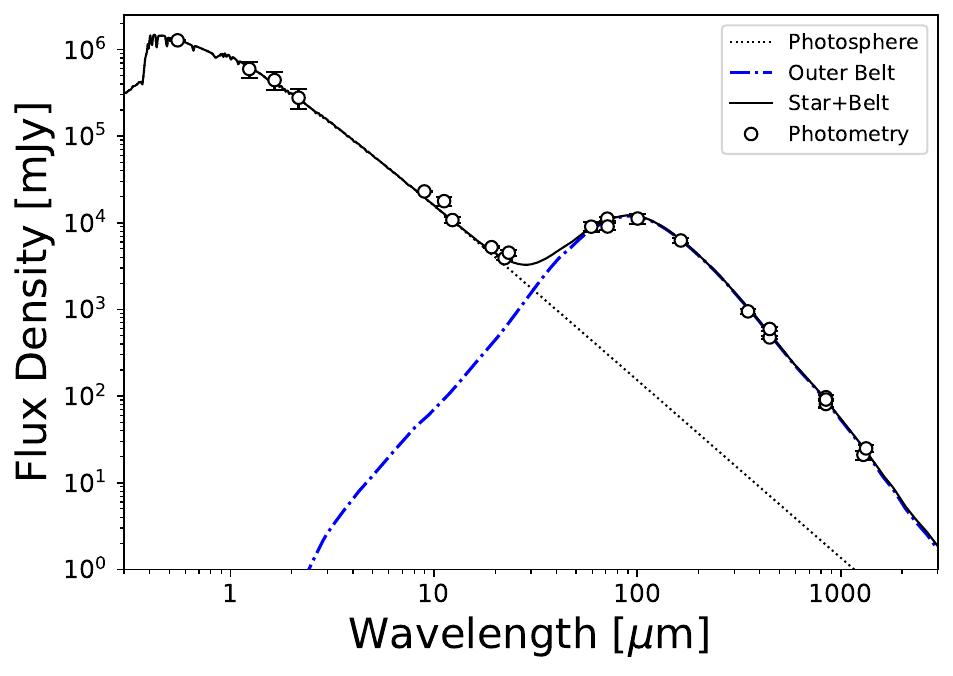}
    \caption{Spectral Energy Distribution of Fomalhaut from the best fitted parameters calculated by \textsc{Stardust} for the scenario where grains subjected to forces of gravity, radiation pressure, and drag induced by the Poynting-Robertson effect alongside collisional grooming.  The outer belt was composed of 50:50 astronomical silicate:water-ice(crystalline). White data points are photometry from the literature. The stellar photosphere model is denoted by the black dotted line, and the total emission by the black solid line. The blue dashed-dot lines denote the cold disc component fitted by \textsc{Stardust}.}
    \label{fig:FomalhautSED}
\end{figure}

\begin{figure}
    \centering
    \includegraphics[width=1\linewidth]{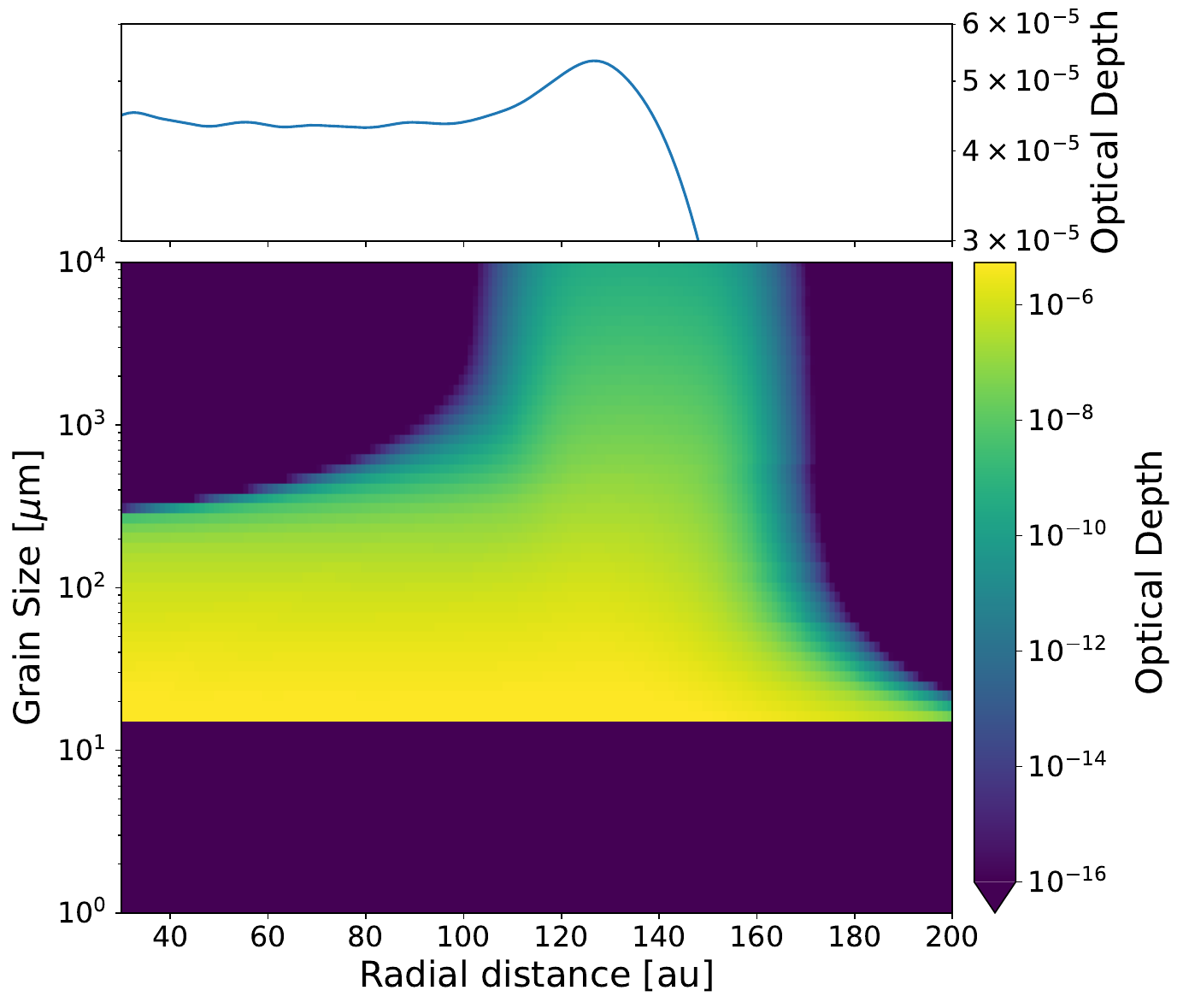}
    \caption{Geometric optical depth profiles of Fomalhaut as fitted by \textsc{Stardust}.  Top: The optical depth summed over all grains as a function of radial distance.  Bottom: Heatmap of optical depth for grains from the minimum grain size to the maximum grain size of 10 000 $\mu$m. This produces a similar shape to the radial profile as seen in Figure 7 of \cite{2025Sommer} but our model here includes radiation pressure affected grains.}
    \label{fig:FomalhautOpticalDepth}
\end{figure}

The MCMC analysis yields an acceptable fit to the Fomalhaut broadband SED ($\chi_{red}^2$ = 3.6), demonstrating that Stardust's forward model can reproduce the far-infrared emission of a cold, wide belt orbiting an A-type star. The best-fitting parameters, however, lie at the edge of the range reported for A-star discs ($s_{\rm min} \approx 4\,s_{\rm blow}$ and $q_{\rm inj} = 4.7$). These two quantities are partly degenerate, as both suppress the mid-infrared wing of the SED, and we therefore treat them as effective parameters of the present set-up rather than as physical determinations. The resultant SED is shown in Figure \ref{fig:FomalhautSED} and the final geometric optical depth plots in Figure \ref{fig:FomalhautOpticalDepth} and MCMC-derived model parameters are found in Table \ref{tab:hd216956_mcmc_params}; noting that the mass injection has been converted from per timestep to per Myr. The radial profile shown in Figure \ref{fig:FomalhautOpticalDepth} is broadly consistent in shape with that derived by \citet[][their Figure 7]{2025Sommer}; however, our model additionally accounts for radiation pressure, whereas \citet{2025Sommer} consider only P-R drag, so the agreement between the two independently-derived profiles is obtained despite this difference in the physical processes included.

\begin{table}
    \centering
    \caption{Fomalhaut values as fitted by \textsc{Stardust} for Astronomical Silicate:Water Ice  Crystalline (50:50) grains. The blow out size was calculated from {Equation~\ref{eq:beta}} when $\beta = 0.5$.  The remaining parameters were MCMC-derived model from a posterior distribution from 800 000 iterations (80 walkers, 10 000 steps). Uncertainties represent the 16th and 84th percentile bounds of the marginalised posterior distributions. The final disc mass $M_\mathrm{s,t}$ is the time-integrated grain mass remaining after collisional attenuation and is fully determined by the converged optical-depth map. The goodness-of-fit statistic $\chi^2 = 54.4$ is noted for completeness and the reduced value ($\chi^2_\nu = 3.62$) is not used as a convergence criterion given the heterogeneous photometric uncertainties across the photometric datasets.}
    \label{tab:hd216956_mcmc_params}
    \renewcommand{\arraystretch}{1.2}
    \begin{tabular}{lc}
        \hline\hline
        Parameter & Value \\
        \hline
        $s_\mathrm{blow}\ [\mu\mathrm{m}]$      & $3.7$ \\
        $s_\mathrm{min}\ [\mu\mathrm{m}]$       & $15.2^{+2.6}_{-2.7}$ \\
        $q_{\rm inj} [-]$                                 & $4.72^{+0.05}_{-0.06}$\\
        $m_\mathrm{inj} [M_\oplus\times10^{-5}]  $ / Myr          & $3.85^{+0.37}_{-0.27}$ \\
        $M_\mathrm{s,t} [M_\oplus\times10^{-3}]$             & $1.89^{+0.37}_{-0.37}$ \\
        \hline
    \end{tabular}
\end{table}

The most stringent test of \textsc{Stardust} is to compare the predicted \textit{spatially resolved} surface brightness profile inferred by the SED against the \textit{JWST}/MIRI F2550W ($\lambda_\mathrm{eff} = 25.5\,\mu$m) observation of Fomalhaut \citep{2023Gaspar}. This dataset provides the mean azimuthal surface brightness profile in units of MJy\,sr$^{-1}$ with an $\pm 1\sigma$ uncertainty band, extracted after PSF (point spread function) subtraction and projection correction.

A common challenge in comparing model and observed disc radial profiles is that absolute flux calibration depends on assumptions about disc mass, fractional luminosity, and dust-to-gas ratio that are degenerate with each other in the SED fit.  To isolate the \emph{shape} comparison, which is the physically meaningful test of the model's spatial grain dynamics, we normalise the \textsc{Stardust} radial profile to the observed total flux integrated over the common radial range.

\begin{figure}
    \centering
    \includegraphics[width=1\linewidth]{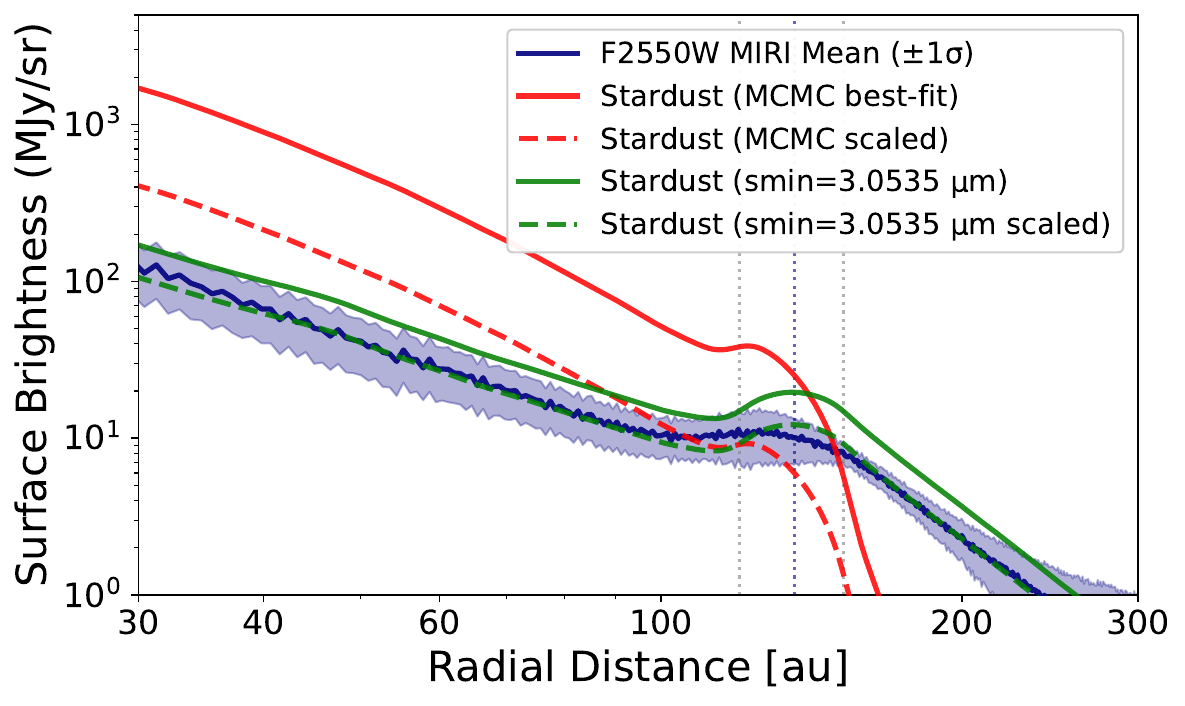}
    \caption{Azimuthally averaged radial surface brightness profile of Fomalhaut's debris belt at
  25.5\,\micron\ (\textit{JWST}/MIRI F2550W), comparing \textit{JWST}/MIRI observations with \textsc{Stardust} model
  predictions. The navy line and shaded region show the observed mean profile and $\pm1\sigma$
  azimuthal brightness variation, respectively. Red lines show the \textsc{Stardust} output
  using MCMC best-fit grain parameters ($s_{\min}$, $f_{\rm disc}$, $q$): solid for the
  raw model flux and dashed for the flux-scaled variant (normalised to the observed integrated
  flux). Green lines show the same two variants for a model with the minimum grain size $s_{\min} = 3.0535$\,\micron\ fixed at the composition-derived minimum. Dotted vertical lines mark the belt pericentre ($r_{\rm in}=119.9$\,au), belt semimajor axis ($r_m = 136.25$\,au), and belt apocenter ($r_{\rm out} = 152.6$\,au).}
    \label{fig:fomalhaut_miri}
\end{figure}

Specifically, the integrated flux is computed for both the model and observed profiles over the radial range where both are defined:
\begin{equation}
  F_\mathrm{total} = \int_{r_\mathrm{min}}^{r_\mathrm{max}} f(r)\, 2\pi r\, \mathrm{d}r,
\end{equation}
and a single multiplicative scaling factor $\mathcal{S} = F_\mathrm{obs} / F_\mathrm{model}$ is applied to the model.
This procedure is justified because the absolute calibration of the model flux depends on the total disc cross-sectional area, which is not independently constrained better than the \textit{JWST}/MIRI observation itself. By contrast, the shape of the radial profile is set entirely by grain dynamics (the orbital distribution as a function of grain size and radiation-pressure $\beta$ parameter), and so is unaffected by the overall flux normalisation, even though it does depend on the assumed disc model. Thus, an equivalent scaling approach is standard practice in disc modelling comparisons \citep[e.g.,][]{2006Strubbe,2019Thebault}. The resulting comparison is shown in Figure~\ref{fig:fomalhaut_miri}, where the scaled and unscaled models are plotted alongside the \textit{JWST}/MIRI observation to make this distinction explicit.

When the MCMC best-fit analysis is used to predict the \textit{JWST}/MIRI F2550W surface brightness profile, however, the radial shape exhibits a discrepancy with the observed profile, particularly in the wings of the belt.  This arises because the SED is primarily sensitive to the integrated emission, whereas the radial profile shape is sensitive to the spatial distribution of emission as a function of grain size.

Grains just above the blow-out limit ($s \gtrsim s_\mathrm{blow}$, $\beta \lesssim 0.5$) remain bound but are placed on highly eccentric orbits by radiation pressure, with apocentres well beyond the parent belt, and these grains dominate the halo. Grains below the blow-out limit ($s < s_\mathrm{blow}$, $\beta \geq 0.5$) are unbound and leave the system on hyperbolic trajectories; they contribute to the halo only transiently, although their contribution can become significant in the outermost regions \citep{2023Thebault}.  When the minimum grain size is reduced below the MCMC best-fit SED value to below the blow-out, around $s_\mathrm{min} \sim 3\,\mu$m, \textsc{Stardust} reproduces the observed radial profile shape significantly better, including the extended emission wing at $r > 150$\,au.  This test targeted the radial profile and no new SED fitting was performed. This demonstrates that the spatial profile is a more sensitive diagnostic of $s_\mathrm{min}$ than broadband photometry alone, and that \textsc{Stardust}'s collisional grain dynamics correctly predict the grain halo behaviour, see Figure~\ref{fig:fomalhaut_miri} for comparison plots.

The validation of \textsc{Stardust} against the Fomalhaut system demonstrates that the framework successfully reproduces the broadband SED of a well-characterised A-star debris disc system using physically motivated grain 
compositions (50:50 astronomical silicate:crystalline water ice) and MCMC-derived parameter posteriors. Furthermore, the framework predicts a spatially resolved \textit{JWST}/MIRI F2550W surface brightness radial profile whose \emph{shape} is consistent with the \textit{JWST}/MIRI observation when the minimum grain size is set slightly below the radiation-pressure blow-out size.

We therefore conclude that \textsc{Stardust} constitutes a validated debris  disc modelling framework, capable of self-consistently predicting both integrated photometric observables and spatially resolved surface brightness profiles.

\section{Discussion} \label{s:discussion}

Here we contextualise the results from our proposed model, and examine the potential impacts on future debris disc observations. \textsc{Stardust} is limited to one dimension, where the grains are already distributed along their orbits for bound grains and trajectories for unbound grains. We assume that the number of smaller grains far exceeds the number of larger grains due to the size distribution created through collisional cascades \citep[e.g.,][]{1969Dohnanyi,2015PawKri,2018AHughes} and omit the outward stellar wind force and any gas drag \citep[e.g.,][]{2006AB,2014Klacka}.

Across all stellar types and parameter variations, the grain-size distribution exponent $q$ emerges as the most influential parameter governing both the SED shape and the inferred disc properties \citep[e.g.,][]{2008Wyatt,2019Pawellek}, since it directly sets the balance between small, high-opacity grains and large, low-opacity grains across the disc. This sensitivity is compounded for hot stars (A- and F-stars) by the minimum grain size $s_\mathrm{min}$, because radiation pressure preferentially removes the smallest grains and so couples $s_\mathrm{min}$ directly to the shape of the surviving size distribution \citep[e.g.,][]{2006Strubbe,2014Thebault}. 

For M-dwarfs, where no grains are unbound, $s_\mathrm{min}$ is not coupled to blow-out, and its effect on the SED is much weaker, a factor of $\sim$1.4 at the submillimetre peak, even though the belt optical depth changes by a factor of $\sim$20. For {M-dwarfs} this coupling is largely absent, as weak radiation pressure leaves the injected size distribution essentially unmodified.

Belt geometry plays a secondary but important role where the parent belt location produces the largest geometric effect on SED peak wavelength, a consequence of the $r^{-1/2}$ scaling of equilibrium grain temperature, while asymmetric broadening generates substantially larger observational signatures than symmetric widening \citep[e.g.,][]{2012ErtelWolfRodmann}.  This implies that unresolved SED fitting alone is poorly suited to detecting symmetric width variations, even though these remain dynamically meaningful. 

This same radiation-pressure coupling also explains the dependence on stellar type. A- and F-type stars exhibit rich sensitivity to grain physics because radiation pressure is strong enough to dynamically redistribute grains, coupling the size distribution to the disc's radial structure \citep[e.g.,][]{2006AB,2014Thebault}.  For M-dwarf hosts, non-gravitational forces still strongly affect the disc. P-R drag carries grains smaller than $\sim$1~$\mu$m well interior to the belt, and collisions lower the belt optical depth and the submillimetre emission by a factor of $\sim$3.

The mass injection rate, by contrast, acts through the balance between bound and unbound grains. Unbound grains are ejected on a dynamical time-scale and scale linearly with $m_{\rm inj}$, whereas bound grains dominate the optical depth and SED peak but are regulated by collisions and respond non-linearly. Because the two populations emit at distinct, fixed wavelengths, their peak flux ratio and the SED peak wavelength remain essentially constant for injection rates between $10^{-4}$ and $1~\mathrm{M}_\oplus$ per timestep for A- and F-type stars; where the injection rate rescales the SED rather than reshaping it, with only the mid-infrared excess from the smallest bound grains showing a mild dependence. The SED shape, rather than its absolute flux, therefore provides the more robust constraint on $q$ and $s_{\min}$.

These results have direct implications for observational strategy. Mid- to far-infrared photometry most efficiently constrains $q$ and $s_\mathrm{min}$ \citep[e.g.,][]{2013Su,2018Sibthorpe}, while resolved sub-millimetre imaging is required to break degeneracies in belt structure \citep[e.g.,][]{2017Mac,2025Matra}, particularly given the broadening/widening asymmetry noted above. A physically complete characterisation of a debris disc system therefore requires both SED and resolved imaging \citep[e.g.,][]{2011Marshall,2020Hengst}.

We validate \textsc{Stardust} against Fomalhaut using two independent datasets: the broadband SED and the spatially resolved \textit{JWST}/MIRI F2550W surface brightness profile \citep[e.g.,][]{2006Strubbe,2019Thebault}. Each is reproduced by the model, but not by a single parameter set. The SED fit yields $s_{\rm min} = 15.2\,\mu$m, whereas the extended emission in the resolved profile is recovered when $s_{\rm min}$ is reduced to near the blow-out limit. The profile therefore validates the grain dynamics (radiation pressure, P-R drag and collisions) in setting the radial extent, while the SED fit validates the thermal emission, and we do not claim that the lower $s_{\rm min}$ also fits the SED. The elevated reduced chi-squared ($\chi^2_\nu = 3.62$) of the SED fit may partly reflect the heterogeneous calibration uncertainties of the compiled archival photometry, spanning seven instruments and four decades \citep{2013Su,2012acke,2017Mac}, but the tension between the two datasets means we cannot rule out a model deficiency. This should be treated as a preliminary benchmark; a dedicated joint SED and imaging analysis of Fomalhaut is deferred to future work.

Our SED fit of Fomalhaut favours a steep injected size distribution ($q_{\rm inj} = 4.72$), steeper than the values of $q \approx 3.5$ inferred from millimetre observations \citep{2015Ricci, 2017Mac} and than the median of resolved debris discs \citep{2026bMarshall}. Taken at face value, this means that \textsc{Stardust} requires a larger population of small grains, relative to large grains, than these studies infer, which would be an interesting result if confirmed. The best-fitting minimum grain size ($s_{\rm min} = 15.2\,\mu$m) lies above the expected blowout size for Fomalhaut, and $s_{\rm min}$ and $q_{\rm inj}$ are partly degenerate in their effect on the SED, so the steep slope should be read as describing grains larger than $s_{\rm min}$ rather than the population near blowout. We regard it as preliminary, however. After collisional grooming, the bound grains in our best-fitting models follow a flatter slope ($q = 4.0 \pm 0.8$) for all grains and the large uncertainties in this calculation reflect structure in the groomed distributions that a single power law would not capture.

Several limitations of fitting an integrated SED are relevant here. Millimetre slopes constrain the largest grains, whereas the mid- to far-infrared emission that dominates our fit is sensitive to smaller grains, and measured exponents are known to steepen towards shorter wavelengths \citep{2026bMarshall}, so the two need not agree. The size distribution is also degenerate with the minimum grain size, the injected mass, the grain composition and porosity, and the radial location of the dust, and broadband photometry breaks these degeneracies only weakly. In addition, Fomalhaut hosts inner warm components whose size distributions may be steeper still \citep{2013Lebreton}, which could bias an SED fit of the outer belt towards steeper slopes, and our model omits stellar wind forces and gas drag. We therefore interpret $q_{\rm inj}$ as an effective exponent over the grain sizes that dominate the SED and not as a measurement of the collisional cascade slope. Constraining the size distribution robustly will require fitting resolved imaging at multiple wavelengths, such as \textit{JWST}/MIRI together with ALMA, which constrains how the grain population varies with radius and not only its integrated emission.

Grain composition also plays a key role in shaping the SED, governing the strength and location of molecular absorption and scattering features \citep[e.g.,][]{2010Henning,2010Juhasz}. While this study explores only a 50:50 mixture with astronomical silicate and crystalline water ice, the sensitivity of $q$ and $s_\mathrm{min}$ demonstrated above suggests compositional assumptions could plausibly propagate into these best-fit parameters; future work should therefore investigate a broader range of compositional ratios (e.g., 90:10), as well as the effects of porosity through the inclusion of vacuum fractions \citep[e.g.,][]{2020Niet}, following the approach demonstrated for Fomalhaut by \citet{2025Marshall}. Optical constants should be applied with caution, as they are best suited to qualitative insight into the absorption and scattering behaviour of dust grains rather than uniquely constrained solutions \citep{2010Henning}; this is particularly important for scattered-light emission, where the assumptions inherent to Mie theory become less valid \citep[e.g.,][]{2010Juhasz,2019Arnold}, and should be carefully considered in future work, especially when predicting emission at optical and near-infrared wavelengths.

Finally, our results highlight the importance of modelling all relevant physical processes simultaneously. By incorporating radiation pressure, P-R drag, and a collisional lifetime prescription within a single framework, our model offers a more physically complete description of debris disc evolution than approaches considering these processes in isolation. 

In the case of our benchmark system, Fomalhaut, this approach extends the early work that considered P-R drag alone \citep{2025Sommer} by explicitly accounting for radiation-pressure-affected and blowout grains \citep[e.g.,][]{1979BurnsLamySoter,2006AB}. This confirms the presence of P-R driven dust while demonstrating that radiation pressure plays a critical role in shaping both the spatial distribution and thermal emission of the disc \citep[e.g.,][]{2005Wyatt,2025Wolf}. We note, however, that the MCMC analysis of the integrated SED does not spontaneously recover a population of halo grains beyond the parent belt, since the broadband photometry is dominated by emission from grains near the parent belt and the tenuous halo contributes negligibly to the integrated flux \citep[e.g.,][]{2005Wyatt,2023Gaspar}. Nevertheless, \textsc{Stardust} can reproduce the extended radial emission seen in the \textit{JWST}/MIRI F2550W profile when the minimum grain size is reduced to around the blow-out limit, indicating that the underlying grain dynamics are captured correctly. A complete model of Fomalhaut's halo would require \textsc{Stardust} to model an eccentric disc geometry, since the belt is known to be moderately eccentric \citep[$e \approx 0.12$;][]{2017Mac} and the halo morphology is asymmetric \citep{2023Gaspar}. The current axisymmetric implementation of \textsc{Stardust} cannot capture this asymmetry; extending the model to eccentric discs is a natural direction for future development and would enable a more rigorous characterisation of Fomalhaut's extended halo through direct comparison with \textit{JWST}/MIRI resolved imaging \citep[e.g.,][]{2023Gaspar,2025Sommer}.

 \section{Future Work} \label{s:futurework}

We will extend the \textsc{Stardust} framework to include additional physical processes and observational diagnostics.

A natural next step is to include the outward pressure exerted by the stellar wind, which acts analogously to (and in addition to) radiation pressure, but is mediated by the momentum of the outflowing corpuscular flux rather than by photons \citep[e.g.,][]{2006AB,2014Klacka}. For the luminous A- and F-type hosts considered here, photon radiation pressure dominates the outward force on small, bound grains. For low-luminosity, magnetically active M~dwarfs, however, the stellar-wind mass-loss rate can rival or exceed the photon momentum flux, so that stellar-wind pressure becomes an additional, and potentially dominant, contributor to grain blow out, orbital perturbation, and drag \citep[e.g.,][]{2011Wyatt}. Since this force scales with mass-loss rate rather than luminosity, including it would let \textsc{Stardust} capture the spectral-type dependence of the effective $\beta$ parameter more self-consistently across the main sequence, a correction we expect to matter most for the low $L_*/M_*$ M-dwarf systems examined in this work. Time-variable winds and stellar activity would further modulate this outward force, adding a temporal dimension to grain blow-out that the current quasi-static treatment does not capture.

We also intend to introduce gas drag as an additional force term. Mature debris discs were traditionally assumed to be gas-poor, but a significant fraction of A-star debris discs are now known to retain detectable gas \citep[e.g.,][]{2018AHughes}, whether released through collisional grinding and sublimation of icy grains or surviving as residual primordial gas in younger systems. This gas reservoir may be sufficient to dynamically couple to the dust \citep[e.g.,][]{2026Weber,2026Olofsson}, retarding the outward flow of $\beta$-grains, concentrating marginally bound grains into rings, and pushing the size distribution away from the pure collisional-cascade expectation. Such coupling can also produce observable spatial offsets between the gas and dust distributions, which resolved gas and continuum observations could help constrain. Adding a gas-drag term would extend \textsc{Stardust} to gas-bearing debris discs and allow these dynamical signatures to be modelled alongside radiation pressure and P-R drag.

Looking further ahead, we intend to model the dynamical influence of planetary perturbations, which can stir disc material and break the axisymmetric geometry assumed throughout this work. This may help reveal signatures of ongoing planet-disc interaction \citep[e.g.,][]{2012ErtelWolfRodmann,2022PearcePlanet}, such as the clumped structures inferred in systems like HR~8799 \citep{2009Su}, the eccentric morphology of the Fomalhaut belt \citep[e.g.,][]{2015Lawler}, and azimuthal brightness asymmetries arising from resonant trapping of grains \citep[e.g.,][]{2018Marino,2025Lagrange,2026Lacquement}. Extending the model to eccentric parent belt geometries is a particularly high priority in this context, as it would allow a more rigorous comparison between \textsc{Stardust} predictions and the resolved asymmetric morphologies of systems such as Fomalhaut, now accessible with \textit{JWST}/MIRI and ALMA.

The most consequential omission in the current implementation, however, is that \textsc{Stardust} is restricted to one spatial dimension. Future versions will incorporate two- and three-dimensional time evolution, which is a prerequisite for capturing planet-driven perturbations, eccentric belt geometries, and other non-axisymmetric structure \citep[e.g.,][]{2009Chiang,2014Faramaz,2016ThilMad}.

With these modifications, \textsc{Stardust} could also be applied beyond debris discs to protoplanetary discs, where gas-grain coupling is significantly more important, and to the dusty environments detected around white dwarfs \citep[e.g.,][]{2003Jura,2024Swan,2025Rogers+,2025MRogersBonsor}, where tidal disruption and sublimation drive grain evolution on much shorter timescales than in main-sequence debris systems.

\section{Conclusions} \label{s:conclusion}

We have presented \textsc{Stardust}, a 1-D dust grain dynamics and radiative transfer model for debris discs. The code integrates size- and composition-dependent grain orbital dynamics, including radiation pressure, Poynting-Robertson drag, and a self-consistent collisional grooming scheme based on fixed-point iteration of the grain survival probability. Under the assumption of an optically thin, axisymmetric disc, \textsc{Stardust} predicts both the spatial grain distribution and the resulting thermal emission from the ultraviolet to the millimetre, and can be fitted directly against observed SEDs to self-consistently recover the underlying spatial structure, grain size distribution, and grain properties of a debris disc.

Benchmarked against Fomalhaut (HD~216956), \textsc{Stardust} reproduces the broadband SED from optical to millimetre wavelengths using a 50:50 astronomical silicate and crystalline water ice grain composition, with MCMC-derived parameters $s_\mathrm{min} = 15.2^{+2.6}_{-2.7}\,\mu$m, $ q_{\rm inj} = 4.72^{+0.05}_{-0.06}$, and a final disc mass of $M_\mathrm{s,t} = (18.86^{+3.67}_{-3.69}) \times 10^{-4}\,M_\oplus$ after collisional attenuation. The spatially resolved \textit{JWST}/MIRI F2550W surface brightness profile is reproduced in shape when the minimum grain size is reduced to near the blow-out limit of $s_\mathrm{min} \sim 3\,\mu$m, demonstrating that the resolved profile provides a more sensitive diagnostic of $s_\mathrm{min}$ than broadband photometry alone. Together, these results confirm that \textsc{Stardust} constitutes a validated framework capable of self-consistently predicting both integrated photometric observables and spatially resolved surface brightness profiles.

Systematic exploration of key disc parameters across A-, F- and M-type stellar archetypes at a common age of 100 Myr demonstrates that the grain size distribution exponent $q$ is the single most influential parameter in our test regime, with the $q = 3.0$ to $q = 4.0$ transition lowering peak and millimetre fluxes for A- and F-type stars by about 100 to 1000, with little change in peak wavelength, while strengthening the far-infrared excess and changing peak flux only modestly for the M-type star. The minimum grain size $s_\mathrm{min}$ is the second most diagnostically important parameter for hot stars, where radiation pressure drives significant grain redistribution beyond the parent belt. For the M-type host no grains are unbound, where collisional grooming preserves injected size distribution and the only non-gravitational signature is the inward migration of small grains under P-R drag. Belt geometry plays a secondary role: parent belt location shifts the SED peak to longer wavelengths by $\sim$30\,$\mu$m per factor of two increase in $r_m$, asymmetric belt broadening produces far larger observational signatures than symmetric widening, and symmetric belt width has only a minor effect. The grain composition affects both the thermal emission and the dynamical grain population through its influence on $Q_\mathrm{pr}$ and the blow-out size.

\textsc{Stardust} is directly applicable to interpreting the growing sample of resolved debris discs from surveys such as REASONS \citep{2025Matra} and ARKS \citep{2026Marino}, where joint fitting of broadband SEDs and spatially resolved profiles can break degeneracies between grain size distribution, composition, and belt geometry that are inaccessible to photometry alone. Such joint constraints can help address open questions in debris discs, including the prevalence of icy versus rocky compositions, the origin of asymmetric belt structures, and the dominant forces shaping individual systems. Disentangling these requires simultaneous modelling of all known forces rather than treating them in isolation, a self-consistent treatment that future development of \textsc{Stardust} can help provide insights into.

\section{Data availability}
\textsc{Stardust} base code can be downloaded here:\\
\url{https://github.com/shanehengst/Stardust}.\\
All scripts and associated input and output files used in the analysis presented in this paper -- including the Stardust 1-D debris disc model, photometry/photosphere inputs, MCMC chain results, and radial profile outputs -- are available in the online repository at \url{https://github.com/shanehengst/Stardust_paper}.\\
The following public domain archives were used in this work:\\
\textit{Herschel Science Archive}:\\http://archives.esac.esa.int/hsa/whsa/\\
% \textit{Hipparcos Input catalogue}:\\ https://www.cosmos.esa.int/web/hipparcos/input-catalogue\\
% \textit{NASA/IPAC Infrared Science Archive}:\\ https://irsa.ipac.caltech.edu/\\
\textit{Gaia Archive}:\\ https://gea.esac.esa.int/archive/\\
\textit{BT-NextGen (AGSS2009)}:\\ \url{http://svo2.cab.inta-csic.es/theory/newov2/index.php}\\
% \textit{Castelli \& Kurucz Atlas}:\\ https://archive.stsci.edu/hlsps/reference-atlases/cdbs/grid/ck04models/\\
\textit{JCMT Science Archive}: \\ https://www.eaobservatory.org/jcmt/science/archive/\\
\textit{ALMA Science Archive}: \\ https://almascience.eso.org/

\section*{Acknowledgements}
%The authors would like to thank the reviewer, Dr ... invaluable feedback, which has improved the quality and the conclusions of this paper. 
This research has made use of the SIMBAD database, operated at CDS, Strasbourg, France.  This research presented here in this paper has made use of the VizieR catalogue access tool, CDS, Strasbourg, France and NASA's Astrophysics Data System. 

JPM acknowledges research support by the National Science and Technology Council of Taiwan under grant NSTC 112-2112-M-001-032-MY3.

TDP was supported for the work by a UKRI Stephen Hawking Fellowship and a Warwick Prize Fellowship, the latter made possible by a generous philanthropic donation. 

The authors thank Prof. Mark Wyatt and Dr. Max Sommer for their helpful discussions and comments that improved the treatment of the dynamical modelling in this work.

The authors wish to thank the anonymous reviewer for their informative and constructive feedback, which strengthened the results presented in this paper.

%\textit{Facilities:} \textit{Herschel}, JCMT, SMA, \textit{Spitzer}.

% \textit{Software:} {\sc Seduce} \citep{2010Muller}, {\sc Hyperion} \citep{2011Robitaille}, 
This research made use of \textit{matplotlib} \citep{2007Hunter} {\sc{emcee}} \citep{2013Foreman-Mackey}, \textit{corner} \citep{2016Foreman-Mackey}, \textit{NumPy} \citep{2020Numpy}, \textit{SciPy} \citep{2020SciPy}, and \textit{AstroPy} \citep{2018Astropy}. Github Copilot (Claude, Anthropic) was used as a coding assistant during software development. All generated code and suggestions were subject to human review, testing, and validation, with the authors retaining full responsibility for the final code and scientific analysis.

%\newpage
%----------------------------------------------------------------------
%	BIBLIOGRAPHY
%----------------------------------------------------------------------

%\renewcommand{\refname}{\spacedlowsmallcaps{References}} % For modifying the bibliography heading
\addcontentsline{toc}{section}{References}
\bibliographystyle{mnras}
\bibliography{papers} % The file containing the bibliography
\bsp

\end{document}